\documentclass[aps,prd,twocolumn,superscriptaddress,nofootinbib,longbibliography,floatfix]{revtex4-2}
\usepackage{amsmath,amsfonts,amssymb,bm,mathtools,mathrsfs}
\usepackage{amsthm}
\usepackage{graphicx}
\usepackage{multirow,booktabs,array}
\usepackage{orcidlink}
\hypersetup{colorlinks=true,linkcolor=blue,citecolor=blue,urlcolor=blue}

\newcommand{\dd}{\mathrm{d}}
\newcommand{\ii}{\mathrm{i}}
\newcommand{\Ei}{\mathrm{Ei}}
\newcommand{\Res}{\mathrm{Res}}
\DeclareMathOperator{\Log}{Log}
\newcommand{\uu}{\hat{u}}
\newcommand{\vv}{\hat{v}}
\newcommand{\nn}{\hat{n}}
\newcommand{\ww}{\hat{w}}

\usepackage{enumitem}

\theoremstyle{plain}
\newtheorem{lemma}{Lemma}
\newtheorem{proposition}{Proposition}

\theoremstyle{definition}
\newtheorem{definition}{Definition}

\makeatletter
\newenvironment{widefigure}
 {\par\onecolumngrid\par\addvspace{6pt}\noindent
  \begin{minipage}{\textwidth}\def\@captype{figure}\centering}
 {\end{minipage}\par\addvspace{6pt}\twocolumngrid}
\newenvironment{columnfigure}
 {\par\addvspace{5pt}\noindent\begin{minipage}{\columnwidth}
  \def\@captype{figure}\centering}
 {\end{minipage}\par\addvspace{5pt}}
\newenvironment{columntable}
 {\par\addvspace{6pt}\noindent\begin{minipage}{\columnwidth}\def\@captype{table}\centering}
 {\end{minipage}\par\addvspace{6pt}}
\makeatother

\begin{document}

\title{Distance scaling and scalar interference in pulsar timing correlations from a massive stochastic gravitational-wave background}

\author{Kun Zhou~\orcidlink{0009-0001-1099-8623}}
\affiliation{College of Physics, Chongqing University, Chongqing 401331, China}
\affiliation{Department of Physics and Chongqing Key Laboratory for Strongly Coupled Physics, Chongqing University, Chongqing 401331, China}

\author{Jin Li~\orcidlink{0000-0001-8538-3714}}
\email{cqujinli1983@cqu.edu.cn}
\affiliation{College of Physics, Chongqing University, Chongqing 401331, China}
\affiliation{Department of Physics and Chongqing Key Laboratory for Strongly Coupled Physics, Chongqing University, Chongqing 401331, China}

\date{December 3, 2026}

\begin{abstract}
We derive the overlap reduction functions for an isotropic stochastic gravitational-wave background in pulsar timing arrays, retaining the Earth and pulsar terms for tensor, vector, breathing, and longitudinal polarizations. At arbitrary pulsar distances and angular separation, the sky integral reduces to closed-form terms and one-dimensional integrals. For parallel or antiparallel lines of sight, the response admits a closed form for any pair of distances. For aligned, equal-distance pulsars the large-distance scaling depends on the propagation parameter $\mu=ck/\omega$. For $0<\mu<1$ all four diagonal responses saturate. At $\mu=1$ the tensor and breathing responses remain finite, while the vector and longitudinal responses grow logarithmically and linearly, respectively. For $\mu>1$ the resonance lies in the interior of the angular integration interval and all four responses grow linearly. This branch corresponds to a subluminal phase velocity outside the standard positive-mass dispersion relation. We also obtain the two ordered breathing--longitudinal cross responses. At fixed nonzero angular separation and large distances, the logarithm of the distance parameter belongs to the pulsar carrying the longitudinal projection. At a right angle its coefficient remains nonzero in both cross responses and vanishes in the longitudinal diagonal response. For a scalar source with a specified breathing-to-longitudinal amplitude relation, interference can cancel the resonant denominator.
\end{abstract}

\maketitle

\section{Introduction}
\label{sec:intro}

The angular correlation between pulsars records how a gravitational wave perturbs their timing signals at the Earth and at emission~\cite{sazhin1978,detweiler1979,romani1983,hellings1983,foster1990}. For distinct pulsars in an isotropic tensor background, general relativity gives the Hellings--Downs curve in the short-wavelength limit~\cite{hellings1983,mingarelli2018short}. Following evidence for a common-spectrum process~\cite{antoniadis2022ipta}, several pulsar timing arrays (PTAs) reported evidence for a nanohertz background~\cite{agazie2023hd,antoniadis2023epta,reardon2023ppta,xu2023cpta}. Its angular correlations can test both the dispersion and the polarization of gravitational waves~\cite{afzal2023,cannizzaro2024}. When the physical separation of two pulsars is small compared with the reduced gravitational wavelength $1/k$, their pulsar terms remain coherent under sky averaging. The correlation then depends on the two distances as well as on polarization. The additional correlations of spatially close pairs were studied by Mingarelli and Sidery~\cite{mingarelli2014close}.

Metric theories admit tensor, vector, breathing, and longitudinal responses~\cite{lee2008,nishizawa2009,callister2017}. Overlap reduction functions (ORFs) connect these responses to timing statistics~\cite{anholm2009,chamberlin2012}. Analytic series and closed-form results retaining the pulsar terms are available for luminal isotropic backgrounds~\cite{boitier2021,hu2022,hu2026}. Anisotropic PTA responses have also been developed~\cite{mingarelli2013}; Zhou and Li obtained fully analytic multipole responses with both pulsar-distance phases~\cite{zhou2026btr}, and subsequently extended the calculation to the full-Stokes covariance of a tensor background in general relativity~\cite{zhou2026stokes}. Harmonic methods also give efficient tensor and vector ORFs for polarized, anisotropic backgrounds~\cite{kumar2024orf}. At millihertz frequencies, studies of background anisotropy with TianQin use the ORFs of its time-delay interferometry channels to resolve angular modes~\cite{zhou2023tianqin}.

Timing observations have been used to test alternative polarizations in backgrounds and individual binaries~\cite{arzoumanian2021st,agazie2024st,chen2024nontensor,obeirne2019,hu2025opt}. Dispersion supplies an independent test of gravity~\cite{derham2017,abbott2016tests,finn2002}. PTA analyses have constrained the graviton mass and propagation speed~\cite{lee2010,wang2024,wu2023,wu2024,bernardo2024,bernardo2023,bi2024}. The relative fit of massive-gravity correlations has also been studied~\cite{choi2025}. The parameter entering the timing response is $\mu=ck/\omega=c/v_{\rm ph}$. It also equals $v_g/c$ for standard massive dispersion; the relation to group velocity in other models follows from their dispersion relation.

Earlier calculations treat subluminal group velocities in timing and astrometry~\cite{qin2021,inomata2024}, massive spin-2 correlations in the Earth-term approximation~\cite{liang2021}, and finite-distance responses for different polarizations in harmonic space~\cite{bernardo2023phenom}. For subluminal phase velocities, the resonant enhancement of pulsar timing residuals was identified in Ref.~\cite{baskaran2008}. Subsequent work examined its finite-distance regulation and the tensor auto- and cross-correlations~in Refs.~\cite{liang2023test,liang2024freq,domenech2024,cordes2025}. Related work considers realistic waveforms and forecasts for dispersion tests~\cite{huliang2024,gree2026}. Choi \textit{et al.} retain finite-distance pulsar terms in a massive spin-2 model and study the suppression of its physical scalar response~\cite{choi2026finite}. We compute the breathing and longitudinal responses and their two ordered cross kernels separately. Their contraction with a specified scalar source spectrum can then be performed after the sky integration.

We calculate the four diagonal and two ordered scalar kernels for arbitrary pulsar distances and angular separation. Section~\ref{sec:methods} derives them from the same sky covariance. Section~\ref{sec:results} compares the exact collinear responses with fixed-angle limits, then resolves the angular signatures of the individual polarizations and scalar interference. After treating the propagation threshold and the $\mu>1$ extension, we examine how frequency and distance averaging affect these signatures. Section~\ref{ssec:speed} gives the computational benchmarks.

\section{Timing response and evaluation of the six kernels}
\label{sec:methods}

\subsection{The massive SGWB}
\label{ssec:response}

The metric perturbation corresponding to the SGWB can be written as a superposition of plane waves over frequency and propagation direction~\cite{anholm2009,chamberlin2012}
\begin{equation}
\begin{aligned}
h_{ab}(\bm{x},t)={}&\int_{-\infty}^{\infty}\!\dd f\int\!\dd\Omega_{\nn}\,
 e^{2\pi\ii f\,(t-\mu\,\nn\cdot\bm{x}/c)}\\
&\times\sum_{p}\tilde{h}_{p}(f,\nn)\,e^{p}_{ab}(\nn),
\end{aligned}
\label{eq:h-exp}
\end{equation}
where $\tilde h_p$ and $e^p_{ab}$ are the amplitude and polarization tensor of component $p$, and $\nn$ is the propagation direction. We specify the dispersion relation for $f>0$ and extend $\mu$ evenly in frequency, with $\tilde h_p(-f,\nn)=\tilde h_p(f,\nn)^*$ for the real metric perturbation. The spatial perturbation is written in the synchronous detector frame, with minimally coupled light and freely falling endpoints~\cite{qin2021}. For a general coordinate-frame metric, the redshift must also account for the perturbed emitter and receiver motion, as emphasized in the corrected treatment of Ref.~\cite{liang2021}. We use the six geometric polarization tensors $p\in\{+,\times,X,Y,B,L\}$~\cite{lee2008,nishizawa2009}: two tensor, two vector, and the breathing and longitudinal scalar components. In terms of the spherical-coordinate basis vectors associated with the propagation direction $\nn$,
\begin{equation}
\begin{aligned}
\nn&=(\sin\theta\cos\phi,\;\sin\theta\sin\phi,\;\cos\theta),\\
\hat{\bm{\theta}}&=(\cos\theta\cos\phi,\;\cos\theta\sin\phi,\;-\sin\theta),\\
\hat{\bm{\phi}}&=(-\sin\phi,\;\cos\phi,\;0),
\end{aligned}
\label{eq:nbasis}
\end{equation}
the six polarization tensors read explicitly~\cite{lee2008,nishizawa2009,hu2022}
\begin{equation}
\begin{aligned}
e^{+}_{ab}&=\hat{\theta}_a\hat{\theta}_b-\hat{\phi}_a\hat{\phi}_b, &
e^{\times}_{ab}&=\hat{\theta}_a\hat{\phi}_b+\hat{\phi}_a\hat{\theta}_b,\\
e^{X}_{ab}&=\hat{\theta}_a \nn_b+\nn_a\hat{\theta}_b, &
e^{Y}_{ab}&=\hat{\phi}_a \nn_b+\nn_a\hat{\phi}_b,\\
e^{B}_{ab}&=\hat{\theta}_a\hat{\theta}_b+\hat{\phi}_a\hat{\phi}_b, &
e^{L}_{ab}&=\sqrt{2}\,\nn_a \nn_b .
\end{aligned}
\label{eq:pol-tensors}
\end{equation}
For a graviton mass $m_g$, we first consider the standard quadratic massive dispersion relation~\cite{derham2017,lee2010}
\begin{equation}
\omega^2=k^2c^2+\frac{m_g^2c^4}{\hbar^2},
\label{eq:dispersion}
\end{equation}
Here $\omega=2\pi f$ and $k$ is the wave number. Writing $v_{\rm ph}=\omega/k$, the propagation parameter for Eq.~\eqref{eq:dispersion} is
\begin{equation}
\mu\equiv\frac{ck}{\omega}=\frac{c}{v_{\mathrm{ph}}}=\sqrt{1-\left(\frac{m_g c^2}{\hbar\omega}\right)^2}\in(0,1],
\label{eq:mu-def}
\end{equation}
For this dispersion relation $v_g=\dd\omega/\dd k=c\mu$ and the propagating branch starts above $\omega_g=m_gc^2/\hbar$. Each geometric response approaches its luminal value as $\mu\to1$; the tensor response then recovers that of general relativity. The $\mu>1$ extension corresponds to subluminal phase velocity, with the group velocity set by the chosen dispersion relation.

The six geometric components form four diagonal groups: $T=\{+,\times\}$, $V=\{X,Y\}$, $B$ and $L$. The breathing and longitudinal projections may also share a source. We keep their cross spectrum for a common wave vector; the mode content, spectra and dispersion must be supplied by the gravity theory.

\subsection{Cross-correlation of the signals}
\label{ssec:crosscorr}

For a stationary, homogeneous and isotropic background with unpolarized tensor and vector sectors, write the positive-frequency covariance as~\cite{anholm2009,chamberlin2012,hu2022}
\begin{equation}
\begin{aligned}
&\bigl\langle \tilde{h}_p(f,\nn)\,\tilde{h}^{*}_{p'}(f',\nn')\bigr\rangle\\
&\quad=\frac{1}{8\pi}\,S_{h,\mathrm{mode}}^{pp'}(f)\,\delta(f-f')\,\delta^2(\nn,\nn'),
\end{aligned}
\label{eq:hh-corr}
\end{equation}
The diagonal entries are the one-sided strain spectra of the individual components. In the tensor and vector groups the two polarization components have equal diagonal spectra and vanishing mutual coherence. We retain as off-diagonal entries only the scalar pair $BL,LB$. In the normalization used for the response, the scalar block is
\begin{equation}
\begin{aligned}
 \boldsymbol S_h(f)&=\begin{pmatrix}S_h^{BB}&C_{BL}\\C_{BL}^*&S_h^{LL}\end{pmatrix},\\
 C_{BL}&=C_R+\ii C_I,\\
 S_h^{PQ}&=\tfrac12S_{h,\mathrm{mode}}^{PQ},\qquad P,Q\in\{B,L\}.
\end{aligned}
\label{eq:blphys-P}
\end{equation}

The scalar block of Eq.~\eqref{eq:hh-corr} consequently carries the prefactor $S_h^{PQ}/(4\pi)$. Here $C_{BL}=S_h^{BL}$ and $S_h^{LB}=C_{BL}^*$. Reality gives $\boldsymbol S_h(-f)=\boldsymbol S_h(f)^*$, so $C_R$ is even and $C_I$ is odd. The admissible cross spectra satisfy
\begin{equation}
 \boldsymbol S_h\succeq0\quad\Longleftrightarrow\quad
 \begin{cases}S_h^{BB},S_h^{LL}\ge0,\\|C_{BL}|^2\le S_h^{BB}S_h^{LL}.\end{cases}
 \label{eq:blphys-psd}
\end{equation}

The frequency-domain fractional-frequency-shift signal of pulsar $a$ reads
\begin{equation}
\tilde{z}_a(f)=\int\!\dd\Omega_{\nn}\sum_p R_u^p(f,\nn)\,\tilde{h}_p(f,\nn),
\label{eq:resp-timing}
\end{equation}
where the dimensionless single-pulsar (Doppler) response function to polarization component $p$, given by the integral of the metric perturbation along the line of sight~\cite{detweiler1979,anholm2009,lee2010,qin2021,liang2021}, is
\begin{equation}
R_u^p(f,\nn)=\frac{1}{2}\,\frac{\xi^p(\nn,\uu)}{1+\mu\,\nn\cdot\uu}\,
\Bigl[1-e^{-\ii a_u(1+\mu\,\nn\cdot\uu)}\Bigr],
\label{eq:resp-single}
\end{equation}
with $\uu$ the unit vector along the pulsar direction and
\begin{equation}
\xi^p(\nn,\uu)\equiv \uu^a \uu^b e^p_{ab}(\nn)
\label{eq:xi-def}
\end{equation}
the antenna projection of polarization component $p$ onto the pulsar direction; $a_u=2\pi fL_u/c$ is the dimensionless distance parameter ($f$ is the gravitational-wave frequency and $L_u$ the pulsar distance). Taking reception at $(t,\bm 0)$ and emission at $(t-L_u/c,L_u\uu)$ gives the relative phase $e^{-\ii a_u(1+\mu n_u)}$, where $n_u=\nn\cdot\uu$. The two terms in square brackets are the Earth and pulsar contributions, respectively. The response $R_v^p$ of pulsar $b$ is obtained by the replacement $(\uu,a_u)\to(\vv,a_v)$, with $a_v=2\pi fL_v/c$.

Defining the timing residual by $\dot r_a=z_a$, the $e^{2\pi\ii ft}$ convention of Eq.~\eqref{eq:h-exp} gives $\tilde r_a=\tilde z_a/(2\pi\ii f)$ for $f\ne0$. Reversing the sign convention for redshift reverses this overall sign but leaves the covariance and the dimensionless ORF unchanged.

From Eqs.~\eqref{eq:resp-timing} and~\eqref{eq:hh-corr}, the cross-correlation of the fractional-frequency-shift signals of two pulsars is
\begin{equation}
\bigl\langle \tilde{z}_a(f)\,\tilde{z}_b^{*}(f')\bigr\rangle
=\delta(f-f')\sum_{A\in\mathcal K} S_h^A(f)\,\Gamma^{A,(\mu)}(a_u,a_v,\gamma),
\label{eq:zz-corr}
\end{equation}
Here $A$ runs over the six entries $\mathcal K=\{T,V,B,L,BL,LB\}$; the weights of the last two are $C_{BL}$ and $C_{BL}^*$, respectively. Inserting the two single-pulsar responses gives a common sky integral for every entry,
\begin{equation}
\Gamma^{A,(\mu)}=\frac{1}{8\pi}\int_{-1}^{1}\!\dd x\int_{0}^{2\pi}\!\dd\phi\,
\frac{F^A(\nn)\,\Phi(\nn)}{(1+\mu n_u)(1+\mu n_v)},
\label{eq:orf-def}
\end{equation}

where $n_u\equiv\nn\cdot\uu$ and $n_v\equiv\nn\cdot\vv$ are the projections of the propagation direction onto the two pulsar directions.

The ORF integrand depends on the propagation direction $\nn$ only through $n_u$ and $n_v$, and the sky measure is rotationally invariant, so $\Gamma^{A,(\mu)}$ depends only on the angular separation $\gamma$ and the distance parameters $a_u$, $a_v$ (and $\mu$); for explicit calculations we may without loss of generality choose the frame with $\uu$ along the polar axis and $\vv$ in the $x$--$z$ plane (the \textbf{simplified PTA configuration} hereafter), in which
\begin{gather}
n_u=x\equiv\cos\theta,\qquad w\equiv\sqrt{1-x^2},\nonumber\\
n_v=w\sin\gamma\cos\phi+x\cos\gamma.
\label{eq:pta-simple}
\end{gather}
Here $n_u$ is independent of the azimuthal angle $\phi$---the key property behind the closed-form inner integrals of Sec.~\ref{ssec:semi-analytic}.

\begin{table*}[!t]
\centering
\caption{Numerator functions $F^A(\nn)$ in the common ORF definition~\eqref{eq:orf-def}. The general column uses $n_u,n_v,\gamma$; the simplified PTA column uses Eq.~\eqref{eq:pta-simple}, with $y\equiv n_v=ws_\gamma\cos\phi+xc_\gamma$, $s_\gamma=\sin\gamma$, and $c_\gamma=\cos\gamma$. In $BL$ and $LB$, the first and second letters specify the projections on the $u$ and $v$ arms, respectively; these are ordered cross kernels.}
\label{tab:pol}
\small
\begin{ruledtabular}
\begin{tabular}{cccc}
Channel & Content & $F^A(\nn)$ (general case) & Simplified PTA case \\
\colrule
$T$ & tensor & $\frac{1}{4}\bigl[2(\cos\gamma-n_u n_v)^2-(1-n_u^2)(1-n_v^2)\bigr]$ & $\frac{1}{4}\bigl[(2c_\gamma^2-1+x^2)+(1+x^2)y^2-4xc_\gamma\,y\bigr]$ \\[4pt]
$V$ & vector & $2n_u n_v(\cos\gamma-n_u n_v)$ & $2xy\,(\cos\gamma-xy)$ \\[4pt]
$B$ & scalar breathing & $\frac{1}{2}(1-n_u^2)(1-n_v^2)$ & $\frac{1}{2}(1-x^2)(1-y^2)$ \\[4pt]
$L$ & scalar longitudinal & $n_u^2 n_v^2$ & $x^2 y^2$ \\[4pt]
$BL$ & scalar cross & $\frac{1}{\sqrt2}(1-n_u^2)n_v^2$ & $\frac{1}{\sqrt2}(1-x^2)y^2$ \\[4pt]
$LB$ & scalar cross & $\frac{1}{\sqrt2}n_u^2(1-n_v^2)$ & $\frac{1}{\sqrt2}x^2(1-y^2)$ \\
\end{tabular}
\end{ruledtabular}
\end{table*}

The antenna-pattern functions in Table~\ref{tab:pol} use the convention
\begin{equation*}
\begin{aligned}
F^A(\nn)&=w_A\sum_{p\in A}\xi^p(\nn,\uu)\,\xi^p(\nn,\vv),\\
w_T&=\tfrac14,\qquad w_V=w_B=w_L=\tfrac12.
\end{aligned}
\end{equation*}
For $P,Q\in\{B,L\}$ the corresponding numerator is $F^{PQ}=\xi^P(\nn,\uu)\xi^Q(\nn,\vv)/2$. The conjugated response belongs to pulsar $v$, fixing the order of the two projections in Table~\ref{tab:pol}. We use
\begin{equation}
\begin{aligned}
 \Gamma_{uv}^{PQ,(\mu)}&\equiv\Gamma^{PQ,(\mu)}(a_u,a_v,\gamma),\\
 \Gamma^{BB,(\mu)}&=\Gamma^{B,(\mu)},\qquad\Gamma^{LL,(\mu)}=\Gamma^{L,(\mu)}.
\end{aligned}
 \label{eq:blphys-gamma}
\end{equation}

The two factors of $1/2$ in Eq.~\eqref{eq:resp-single} give $S_h^A=S_{h,\mathrm{mode}}^{pp}/(4w_A)$ for $p\in A$ in a diagonal group. The two cross weights use $S_h^{PQ}=S_{h,\mathrm{mode}}^{PQ}/2$ in the same convention. Every numerator multiplies the same transmission factor
\begin{equation}
\Phi(\nn)=\bigl[1-e^{-\ii a_u(1+\mu n_u)}\bigr]\bigl[1-e^{\ii a_v(1+\mu n_v)}\bigr]
\label{eq:trans}
\end{equation}
which retains both endpoint phases. At $\mu=1$, the four diagonal kernels recover the massless isotropic results~\cite{hu2022,hu2026}, corresponding to the monopole of Ref.~\cite{zhou2026btr} in our normalization. Equation~\eqref{blone:result-compressed} gives the luminal ordered scalar kernel.

For clarity, the coefficient of $\delta(f-f')$ in Eq.~\eqref{eq:zz-corr} is the two-sided Fourier covariance density $\mathcal C_{z,uv}$. The one-sided spectra of the fractional frequency shift and timing residual, defined at $f>0$, are
\begin{equation}
\begin{aligned}
 \mathcal C_{z,uv}&=\sum_{A\in\mathcal K} S_h^A\Gamma^{A,(\mu)},\\
 P_{z,uv}&=2\mathcal C_{z,uv},\qquad
 P_{r,uv}=\frac{2\mathcal C_{z,uv}}{(2\pi f)^2}.
\end{aligned}
\label{eq:one-sided-residual-spectrum}
\end{equation}
Writing $S_{z,uv}\equiv\mathcal C_{z,uv}$, its four scalar terms are
\begin{align}
 S_{z,uv}^{\rm scalar}&=S_h^{BB}\Gamma_{uv}^{BB}+S_h^{LL}\Gamma_{uv}^{LL}\nonumber\\
 &\quad+C_{BL}\Gamma_{uv}^{BL}+C_{BL}^*\Gamma_{uv}^{LB},\nonumber\\
 S_{z,uv}^{\rm coh}&=C_R\Gamma_{R,uv}+C_I\Gamma_{I,uv},\nonumber\\
 \Gamma_R&=\Gamma^{BL}+\Gamma^{LB},\nonumber\\
 \Gamma_I&=\ii(\Gamma^{BL}-\Gamma^{LB}).\label{eq:blphys-CRCI}
\end{align}
Exchanging the two pulsars conjugates the response product and interchanges its polarization indices. Isotropy then gives
\begin{equation}
\begin{aligned}
 \Gamma^{LB,(\mu)}(a_u,a_v,\gamma)&=\Gamma^{BL,(\mu)}(a_v,a_u,\gamma)^*,\\
 S_{z,vu}&=S_{z,uv}^*.
\end{aligned}
 \label{blgen:hermitian}
\end{equation}

\subsection{Four-term decomposition and symmetry relations among the sub-integrals}
\label{ssec:symmetry}
Let $F^{\bar A}(n_u,n_v)=F^A(n_v,n_u)$. The four diagonal numerators are invariant under this exchange, while $\overline{BL}=LB$. Expanding the common transmission factor~\eqref{eq:trans} gives Earth--Earth (EE), pulsar--Earth (PE), Earth--pulsar (EP), and pulsar--pulsar (PP) terms:
\begin{equation}
\Gamma_{\mathrm{PTA}}^{A,(\mu)}=\frac{1}{4\pi}\Bigl[I_{EE}^A-e^{-\ii a_u}I_{PE}^A-e^{\ii a_v}I_{EP}^A+e^{\ii(a_v-a_u)}I_{PP}^A\Bigr],
\label{eq:four-term}
\end{equation}
where the letters of $\chi=EE,PE,EP,PP$ label the endpoints of the $u$ and $v$ arms in order, and
\begin{align}
I_\chi^A&\equiv\int_{-1}^{1}J_\chi^A(x)\,e^{\alpha_\chi x}\,\dd x,\nonumber\\
\alpha_\chi&=\bigl\{0,\;-\ii a_u\mu,\;\ii a_v\mu,\;-\ii\mu a_w\bigr\}.
\label{eq:I-chi}
\end{align}
The two axial inner kernels are
\begin{equation}
\begin{aligned}
J_i^A(x)&\equiv\frac{1}{2}\int_{0}^{2\pi}\frac{F^A(\nn)}{(1+\mu n_u)(1+\mu n_v)}\,\dd\phi,\\
&\hspace{1.5em}n_i=x,\qquad i\in\{u,v\}.
\end{aligned}
\label{eq:inner-def}
\end{equation}
We use $J_{EE}^A=J_{PE}^A=J_u^A$ and $J_{EP}^A=J_v^A$. The EE outer integral can equally use the $v$ axis, although $J_u^A$ and $J_v^A$ need not coincide. The PP inner kernel $J_{PP}^A\equiv\tilde J_{PP}^A$ uses the separation axis $\ww$ defined below.

\textbf{(i) Axial reduction of the PE and EP terms.} Choosing $n_u=x$ removes the PE phase from the azimuthal integral; EP instead uses $n_v=x$. Exchanging the two axes transposes the numerator, so $J_v^A(x)=J_u^{\bar A}(x)$ and
\begin{align}
J_{PE}^A(x)&=J_{EE}^A(x),\label{eq:epa-ee}\\
I_{EP}^A(a_v,\uu,\vv)&=I_{PE}^{\bar A}(-a_v,\uu,\vv).\label{eq:epb-sym}
\end{align}
For $T,V,B,L$, $\bar A=A$ and $J_u^A=J_v^A$. For $BL$ and $LB$ the exchange relates distinct axial kernels, with both axial integrals taken over the same $x$ interval.

\textbf{(ii) The $\ww$ coordinate system for the PP term and the reality of the equal-arm ORF.} For $a_w\ne0$, the PP phase separates by choosing the pulsar--pulsar separation direction as the polar axis:
\begin{gather}
a_w=\bigl|a_u\uu-a_v\vv\bigr|=\sqrt{a_u^2+a_v^2-2a_ua_v\cos\gamma},\nonumber\\
\ww=\frac{a_u\uu-a_v\vv}{a_w}
\label{eq:w-def}
\end{gather}
The phase becomes $e^{\ii(a_v-a_u)}e^{-\ii\mu a_w x}$ and factors out of the azimuthal integration. The projections in this frame [Eq.~\eqref{eq:w-params}, Appendix~\ref{app:pp}] determine the PP inner integral for every numerator row. When $a_w=0$, the PP phase is constant and no separation axis is needed. At equal arms, exchanging $\uu\leftrightarrow\vv$ maps the complete diagonal-sector integral to its complex conjugate, so the ORF is real. Unequal arms generally allow an imaginary part; an ordered $BL$ kernel need not be real even at equal distances.

\subsection{Evaluation of the six kernels}
\label{ssec:semi-analytic}

The diagonal and ordered scalar numerators $F^A(\nn)$ in Table~\ref{tab:pol} are polynomials in $n_u$, $n_v$, and $\cos\gamma$. The axial reduction of Sec.~\ref{ssec:symmetry} therefore applies to all six rows with the same geometric normalization~\eqref{eq:orf-def}.

Contour integration with $z=e^{\ii\phi}$ and the residue theorem (Appendices~\ref{app:ee} and~\ref{app:pp}) gives the common decomposition
\begin{equation}
J_i^{A}(x)=P_{A,i}(x)+\frac{Q_{A,i}(x)}{(1+\mu x)\sqrt{\Delta_\mu(x)}},
\label{eq:appd-decomp}
\end{equation}
Here $P_{A,i}$ is rational and $Q_{A,i}$ polynomial; EE and PE use $i=u$, whereas EP uses $i=v$. The rational outer integrals reduce to elementary functions and $\Ei$; the square-root kernels are smooth for fixed $0<\mu<1$ and use the common boundary-value prescription of Sec.~\ref{ssec:mu-gt-1} for $\mu>1$. Each ORF is the sum of closed terms and a single-layer remainder,
\begin{equation}
\Gamma^{A,(\mu)}=\Gamma^{A}_{\mathrm{elem}}+\Gamma^{A}_{\mathrm{int}},
\label{eq:orf-split}
\end{equation}
where $\Gamma_{\rm elem}^A$ uses the four phases of Eq.~\eqref{eq:four-term} with each $I_\chi^A$ replaced by its closed rational-part integral. The remaining two integrals are
\begin{widetext}
{\small
\begin{equation}
\begin{aligned}
\Gamma^{A}_{\mathrm{int}}={}&\frac{1}{4\pi}\int_{-1}^{1}
\frac{Q_{A,u}(x)\bigl[1-e^{-\ii a_u(1+\mu x)}\bigr]-Q_{A,v}(x)e^{\ii a_v(1+\mu x)}}{(1+\mu x)\sqrt{\Delta_\mu(x)}}\,\dd x\\
&+\frac{e^{\ii(a_v-a_u)}}{4\pi}\int_{-1}^{1}\Biggl[\frac{R_u^A(x)}{\sqrt{\Delta_u(x)}}+\frac{R_v^A(x)}{\sqrt{\Delta_v(x)}}\Biggr]e^{-\ii\mu a_w x}\,\dd x.
\end{aligned}
\label{eq:orf-int}
\end{equation}
}
\end{widetext}
The closed terms use Eqs.~\eqref{eq:appd-i1}--\eqref{eq:appd-i4}, with axial coefficients in Table~\ref{tab:PA} and PP coefficients in Table~\ref{tab:PPP}. The polynomials $Q_{A,i}$ are given in Eqs.~\eqref{eq:appd-q-t}--\eqref{eq:appd-q-bl}, the functions $R_{u,v}^A$ in Appendix~\ref{app:pp}, and the discriminants in Eqs.~\eqref{eq:delta-mu} and~\eqref{eq:appb-deltas}. For $T,V,B,L$, $P_{A,u}=P_{A,v}=P_A$ and $Q_{A,u}=Q_{A,v}=Q_A$, recovering the common-inner-kernel formula. For $BL,LB$, the $u/v$ coefficient rows are interchanged. The EE square-root remainder is also elementary [Eq.~\eqref{eq:ee-full}]; it can be evaluated in closed form, leaving numerical quadrature only for PE/EP and PP.

\section{Polarization and propagation in finite-distance timing correlations}
\label{sec:results}

\subsection{Exact parallel and antiparallel responses}
\label{ssec:limits}

At $\gamma=0$ and $\gamma=\pi$ the two sight lines share an axis. The azimuthal integration is then trivial and all four sub-integrals have closed forms for arbitrary distances.

With $\sigma\equiv\cos\gamma=\pm1$ unifying the two endpoints, $n_v=\sigma x$ is independent of $\phi$. Define the denominator product
\begin{equation}
D_\sigma(x)\equiv(1+\mu x)(1+\sigma\mu x),
\label{eq:delta-sigma}
\end{equation}
which is distinct from the discriminant in Eq.~\eqref{eq:delta-mu}. The inner integral becomes $J_{EE}^A(x)=\pi F^A(x^2)/D_\sigma(x)$. Both endpoints share $F^T=(1-x^2)^2/4$, $F^V=2x^2(1-x^2)$, $F^B=(1-x^2)^2/2=2F^T$, $F^L=x^4$, and $F^{BL}=F^{LB}=x^2(1-x^2)/\sqrt2$. The outer integrals reduce to
\begin{equation}
I_\sigma^A(\alpha)\equiv\pi\int_{-1}^{1}\frac{F^A(x^2)\,e^{\alpha x}}{(1+\mu x)(1+\sigma\mu x)}\,\dd x,
\label{eq:Isig-def}
\end{equation}
and the four-term decomposition~\eqref{eq:four-term} becomes the unified master formula
\begin{align}
\Gamma^{A,(\mu)}&(a_u,a_v,\sigma)=\frac{1}{4\pi}\Bigl[I_\sigma^A(0)-e^{-\ii a_u}I_\sigma^A(-\ii a_u\mu)\nonumber\\
&-e^{\ii a_v}I_\sigma^A(\ii \sigma a_v\mu)+e^{\ii(a_v-a_u)}I_\sigma^A\bigl(-\ii\mu(a_u-\sigma a_v)\bigr)\Bigr],
\label{eq:unified-master}
\end{align}
For $0<\mu<1$ the kernel integrals are ordinary integrals; for $\mu>1$, their separated expressions are defined by a common boundary-value prescription and combined before taking the real-parameter limit. The complete finite-distance kernel remains regular. The kernel integrals $I_\sigma^A$ can be completed in strict closed form; explicit results and derivation details are collected in Appendix~\ref{app:coll} (with the basic lemmas in Appendix~\ref{app:elem}).

At $\alpha=0$, $I_{EE}^A=I_\sigma^A(0)$. For $0<\mu<1$, integrating the propagation denominators gives the characteristic logarithm $\zeta\equiv\ln[(1+\mu)/(1-\mu)]$. For example, the collinear $T$ mode ($\sigma=+1$) gives
\begin{equation}
I_{EE}^{T}=\frac{\pi\left[-4\mu^3+6\mu-3(1-\mu^2)\,\zeta\right]}{3\mu^5}.
\label{eq:I1-coll-t}
\end{equation}

The collinear $I_{EE}^{L}$ diverges through $1/(\mu^2-1)$ as $\mu\to1$ [Eq.~\eqref{eq:I1-coll-l}], whereas its antiparallel counterpart is only logarithmically enhanced [Eq.~\eqref{eq:I1-anti-l}]. The complete finite-distance response regulates these singularities~\cite{domenech2024}.

\textbf{The fully analytic ORF at the collinear point.} For $\sigma=+1$, set $K^A(b)\equiv e^{-\ii b}I_+^A(-\ii b\mu)$ (Appendix~\ref{app:coll}), with $K^A(0)=I_{EE}^A$. Absorbing the phase prefactors in Eq.~\eqref{eq:unified-master} yields
\begin{align}
\Gamma^{A,(\mu)}&(a_u,a_v,\gamma=0)=\frac{1}{4\pi}\Bigl[K^A(0)-K^A(a_u)\nonumber\\
&\qquad-K^A(-a_v)+K^A(a_u-a_v)\Bigr].
\label{eq:coll-master}
\end{align}
In Eq.~\eqref{eq:coll-master}, the $1/(1-\mu)$ and $\ln(1-\mu)$ terms in the separate $K^L$ components cancel with signs $1,-1,-1,+1$, leaving a finite luminal limit of the combined pulsar factors in Eq.~\eqref{eq:orf-def}. The closed form also agrees continuously with the original sky integral as $\gamma\to0$.

\textbf{Equal-arm limit.} Set $a_u=a_v=a$ and define $E^A(b)=[K^A(b)+K^A(-b)]/2$ and $O^A(b)=[K^A(b)-K^A(-b)]/(2\ii)$. For $0<\mu<1$ these are real even and odd functions, respectively; their continued individual boundary values need not be real. The full autocorrelation is real and obeys
\begin{equation}
\Gamma_{\mathrm{eq}}^A(a,0)\equiv\Gamma^{A,(\mu)}(a,a,\gamma=0)=\frac{2I_{EE}^A-2E^A(a)}{4\pi}.
\label{eq:coll-auto}
\end{equation}
For $\sigma=-1$, define two auxiliary functions, real for real $b$ and $0<\mu<1$,
\begin{equation}
C^A(b)\equiv I_-^A(\ii b\mu),\qquad D^A(b)\equiv I_-^A(2\ii b\mu)
\label{eq:anti-aux}
\end{equation}
giving the equal-arm closed form
\begin{equation}
\Gamma_{\mathrm{eq}}^A(a,\pi)=\frac{1}{4\pi}\Bigl[I_{EE}^A-2\cos a\;C^A(a)+D^A(a)\Bigr].
\label{eq:eq-anti}
\end{equation}
Equations~\eqref{eq:coll-auto} and~\eqref{eq:eq-anti} are continued as complete combinations when individual terms require a prescription. At the collinear equal-distance point, PP$=$EE holds exactly, but the full ORF still contains PE and EP. In particular, its regular finite-distance form is
\begin{equation}
 \Gamma^A(a,a,0)=\frac12\int_{-1}^{1}F^A(x^2)
 \frac{1-\cos[a(1+\mu x)]}{(1+\mu x)^2}\,\dd x,
 \label{eq:autocorrelation-exact-corrected}
\end{equation}
with the continuous value at $1+\mu x=0$. At small $a$ the leading term is $(a^2/4)\int_{-1}^1 F^A(x^2)\,\dd x$ for every $\mu$. The position of the zero of $1+\mu x$ relative to $[-1,1]$ controls the large-$a$ behavior, as examined in Sec.~\ref{ssec:small-angle-pairs}.

\textbf{Near-equal-arm expansion.} For $(a_u,a_v)=(a+\delta/2,a-\delta/2)$, exchange symmetry makes the real correction start at $\delta^2$ and the imaginary part at $\delta$. Appendix~\ref{app:coll} gives the closed coefficients. For parallel lines of sight the large-$a$ slope of the imaginary part is $-M^A/(4\pi)$. As $\mu\to1^-$, $M^V\to4\pi/3$, whereas $M^L$ diverges logarithmically. The finite-distance kernel remains regular.

\subsection{Two-pulsar correlations at large distances}
\label{ssec:large-a}

Let $0<\mu<1$ and $0<\gamma<\pi$ be fixed. As the distance parameters $a_u,a_v\to\infty$, the three sub-integrals carrying rapidly oscillating phase factors vanish:
\begin{equation}
\lim_{a_u\to\infty}I_{PE}^A=0,\quad
\lim_{a_v\to\infty}I_{EP}^A=0,\quad
\lim_{a_u,a_v\to\infty}I_{PP}^A=0,
\label{eq:rl-vanish}
\end{equation}
and the ORF in the large-$a$ limit is determined by the EE term alone:
\begin{equation}
\Gamma_{a\to\infty}^{A,(\mu)}=\frac{1}{4\pi}I_{EE}^A=\frac{1}{4\pi}\int_{-1}^{1}J_{EE}^A(x)\,\dd x.
\label{eq:large-a}
\end{equation}

For fixed $0<\mu<1$, both propagation denominators are bounded below by $1-\mu>0$, so the spherical oscillatory integrals have smooth amplitudes. Their wave numbers are $\mu a_u$, $\mu a_v$, and $\mu a_w$, respectively. Choosing the polar axis along each phase vector reduces the decay to the Riemann--Lebesgue argument; the smooth-amplitude bounds are uniform in the direction of that vector. Moreover,
\[
 a_w^2=(a_u-a_v)^2+2a_ua_v(1-\cos\gamma)\longrightarrow\infty
\]
for fixed $0<\gamma<\pi$. All three oscillatory terms therefore vanish. A statement allowing $\gamma=0$ must require $a_w=|a_u-a_v|\to\infty$ explicitly. This proof does not cover $\mu=1$ or the coherent equal-distance collinear configuration.

Let $a_u=a_v=a$, fix $0<\gamma<\pi$, and assume
$\mu>0$, $\mu\ne1$, and $\mu\cos(\gamma/2)\ne1$.
Write $s_u=1+\mu n_u$, $s_v=1+\mu n_v$, and
$g_a(s)=(1-e^{-\ii as})/s$, with $g_a(0)=\ii a$.
For each real, exchange-symmetric polarization kernel $F^A$ in
Table~\ref{tab:pol}, the complete equal-distance ORF satisfies
\begin{equation}
\Gamma^{A,(\mu)}(a,a,\gamma)
=\Gamma^A_\infty(\gamma,\mu)+o(1),\qquad a\to\infty.
\label{eq:large-a-o1}
\end{equation}
The common limiting expression is
\begin{equation}
\begin{aligned}
\Gamma^A_\infty(\gamma,\mu)
=\frac{1}{8\pi}\biggl[&
\left\langle\mathrm{PV}\frac1{s_u}
\mathrm{PV}\frac1{s_v},F^A\right\rangle_{S^2}\\
&+\pi^2\!\sum_{(x_0,\phi_*)\in\mathcal{X}}
\frac{F^A(x_0,\phi_*)}{|J|}\biggr],
\end{aligned}
\label{eq:appf-large-a}
\end{equation}
where the pairing includes the spherical area measure and
$\mathcal{X}=\{s_u=s_v=0\}$. At a transverse intersection the
principal-value product is defined in the independent local coordinates
$(s_u,s_v)$; elsewhere it reduces to an ordinary one-variable principal
value. For $\mu>1$, in the coordinates of Eq.~\eqref{eq:pta-simple},
\begin{equation}
\begin{aligned}
x_0&=-\frac1\mu,\qquad
\cos\phi_*=-\frac{\tan(\gamma/2)}{\sqrt{\mu^2-1}},\\
|J|&=\left|\frac{\partial(s_u,s_v)}{\partial(x,\phi)}\right|
=\mu^2\sqrt{1-x_0^2}\,s_\gamma|\sin\phi_*|.
\end{aligned}
\label{eq:appf-cross}
\end{equation}
For $\mu>1$, under the stated exclusion of tangency, there are exactly two intersections
if and only if
\begin{equation}
\begin{aligned}
\mu\cos\frac\gamma2>1
&\iff\tan\frac\gamma2<\sqrt{\mu^2-1}\\
&\iff x_0\in\operatorname{int}\mathcal{B}_\mu.
\end{aligned}
\label{eq:appf-crit}
\end{equation}
Otherwise $\mathcal{X}$ is empty. For $0<\mu<1$, both denominators
are positive and Eq.~\eqref{eq:appf-large-a} reduces to the ordinary
Earth-term integral~\eqref{eq:large-a}.
The derivation in Appendix~\ref{app:mu-gt-1-large-a} takes the limit at fixed parameters. Near $\mu=0,1$, collinearity, or cone tangency the error need not be uniform. At equal distances and $\gamma=0$ the PP term remains coherent; Section~\ref{ssec:limits} treats this endpoint directly.

\subsection{Angular correlations for each polarization}
\label{ssec:numerical}

Figures~\ref{fig:T}--\ref{fig:L} compare $\mu=0.70,0.80,0.90,0.999$. The equal-distance panels also show the $\mu=1.2,1.5$ branches at $a=10$ and $100$. At $a=100$ the colored dotted curves show the fixed-angle limits away from cone tangency.

Frequencies $f=1$--$100\,{\rm nHz}$ and distances $L=100$--$3000\,{\rm pc}$ give
\begin{gather}
a=\frac{2\pi fL}{c}\in\bigl[65,\;1.9\times10^{5}\bigr],\nonumber\\
a_{\mathrm{typ}}\approx6.5\times10^{3}\ (f=10\,\mathrm{nHz},\ L=1\,\mathrm{kpc}).
\label{eq:a-range}
\end{gather}
The equal-distance diagonal kernels are real. Unequal pulsar phases generally give an imaginary part.

\begin{widefigure}
\centering
\resizebox{0.375\textwidth}{!}{\includegraphics[trim=0 34.5bp 0 0,clip]{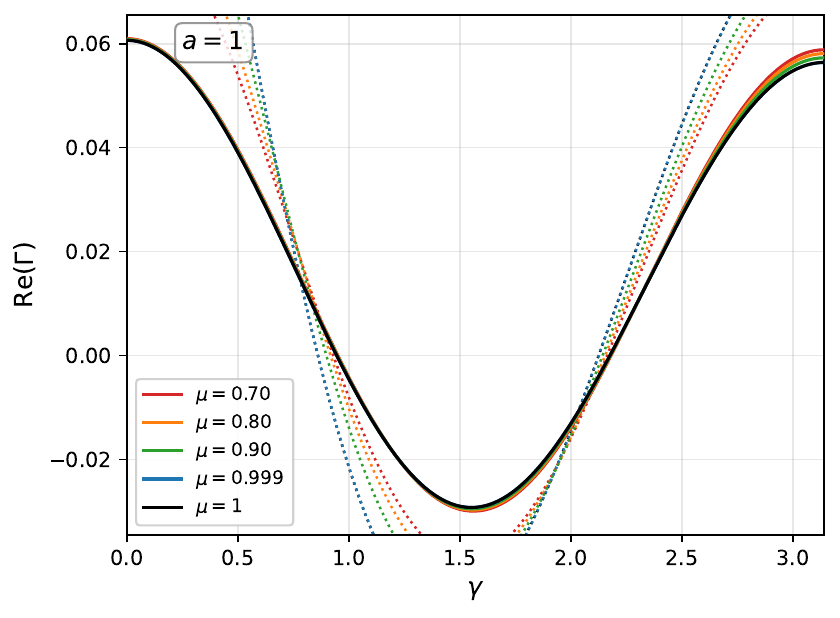}}\hspace{1.5em}
\resizebox{0.375\textwidth}{!}{\includegraphics[trim=0 34.5bp 0 0,clip]{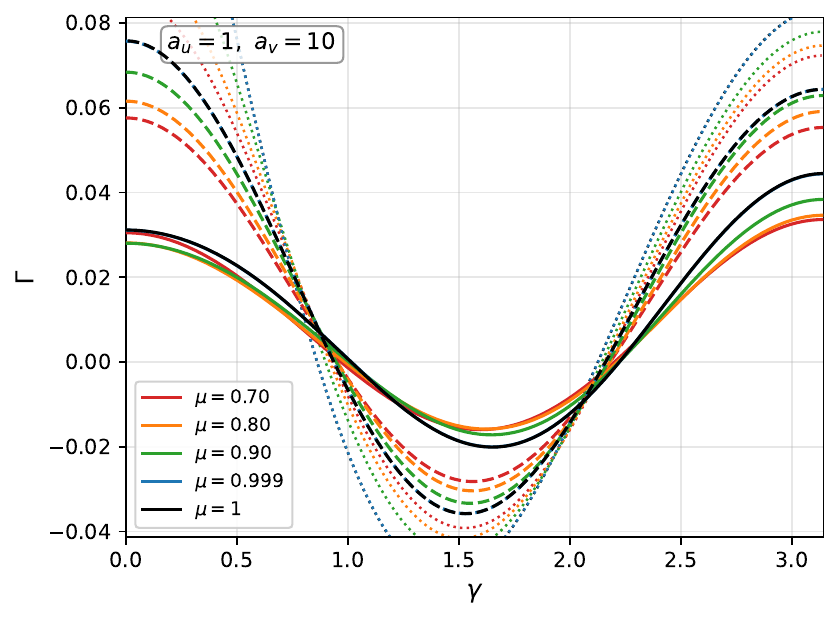}}\\[2pt]
\resizebox{0.375\textwidth}{!}{\includegraphics[trim=0 34.5bp 0 0,clip]{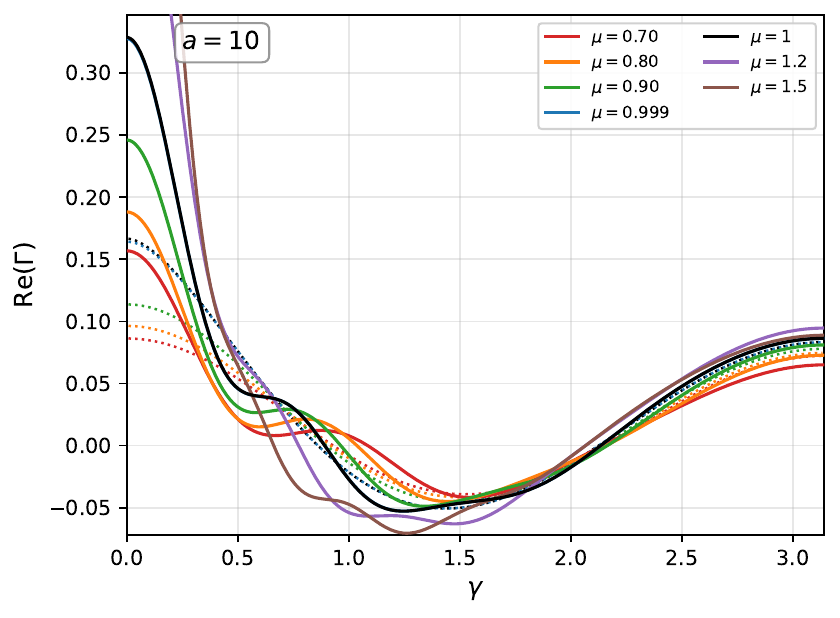}}\hspace{1.5em}
\resizebox{0.375\textwidth}{!}{\includegraphics[trim=0 34.5bp 0 0,clip]{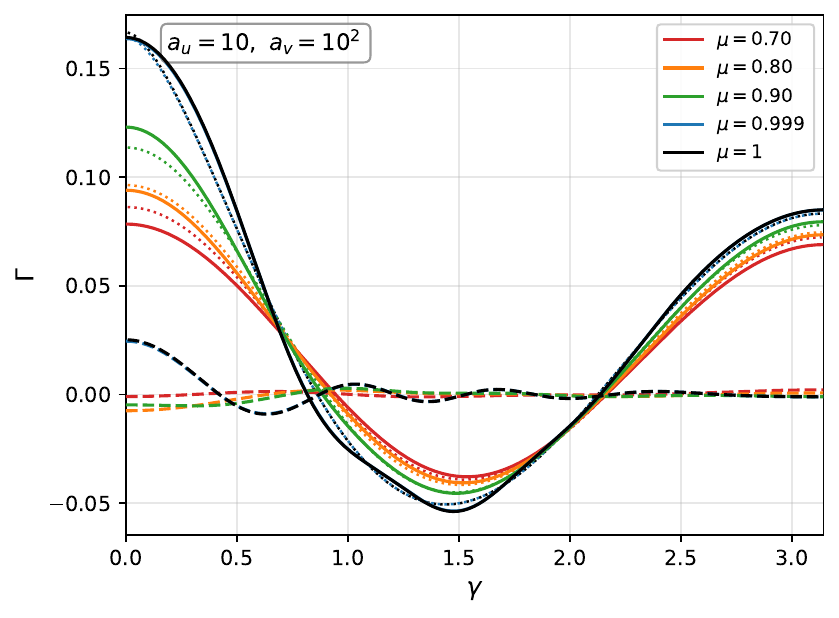}}\\[2pt]
\resizebox{0.375\textwidth}{!}{\includegraphics{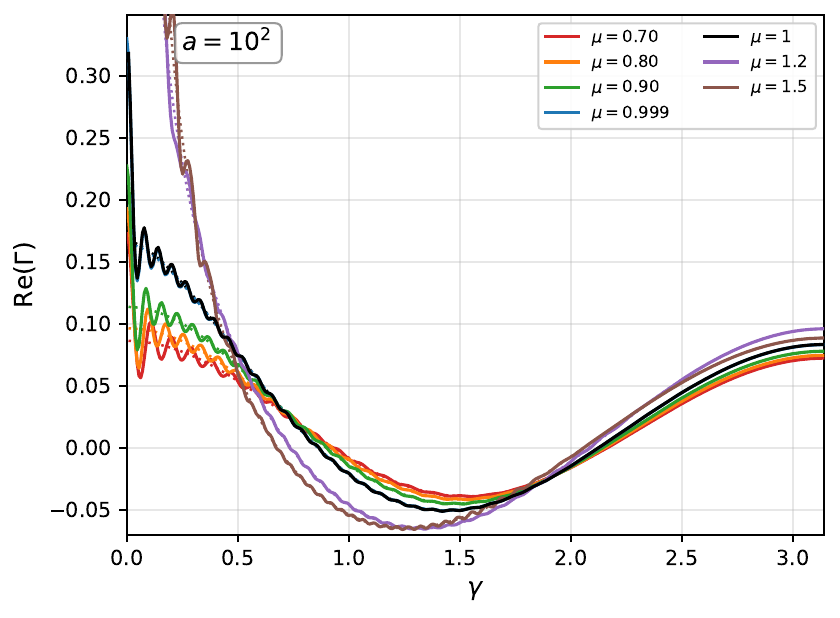}}\hspace{1.5em}
\resizebox{0.375\textwidth}{!}{\includegraphics{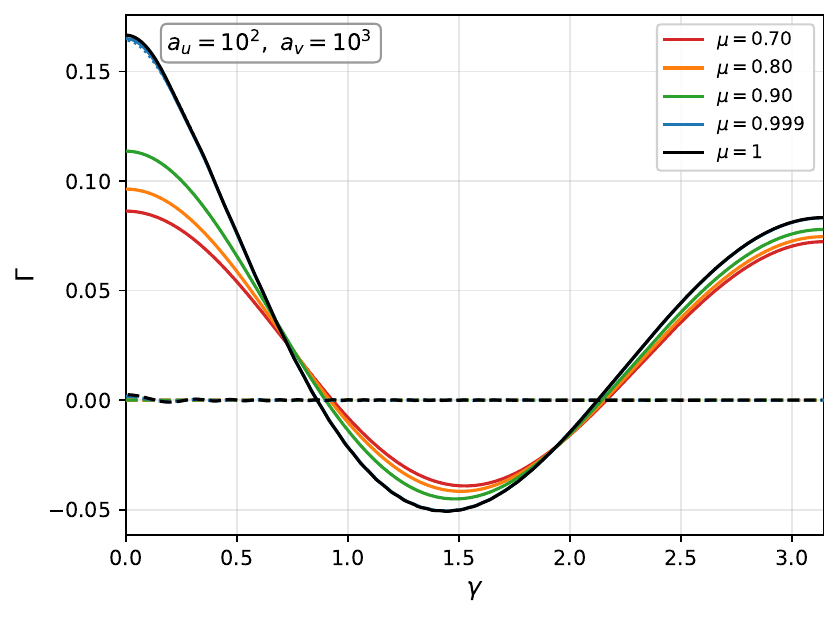}}
\caption{Tensor ORF versus $\gamma$. In Figs.~\ref{fig:T}--\ref{fig:L}, $a_u=1,10,100$ from top to bottom; $a_v=a_u$ (left) or $10a_u$ (right). Solid and dashed curves give real and imaginary parts. Solid black gives the exact $\mu=1$ solution~\cite{zhou2026btr}. Black dotted curves show fixed-angle luminal large-distance expressions. For $T$ this gives one third of the Hellings--Downs curve. For $L$ the expression retains a distance-dependent logarithm [Eq.~\eqref{eq:luminal-L-real-reference}]. Colored dotted curves give Eqs.~\eqref{eq:large-a} and~\eqref{eq:appf-large-a}.}
\label{fig:T}
\end{widefigure}

For equal distances and fixed $\mu$, the leading transfer-factor term at $a\to0$ cancels both denominators. The spherical moments of the four diagonal rows of Table~\ref{tab:pol} give, with $c_\gamma=\cos\gamma$,
\begin{align}
 \Gamma^T&=\frac{a^2}{30}(3c_\gamma^2-1)+O(a^4),\nonumber\\
 \Gamma^V&=\frac{a^2}{15}(3c_\gamma^2-1)+O(a^4),\nonumber\\
 \Gamma^B&=\frac{a^2}{30}(3+c_\gamma^2)+O(a^4),\nonumber\\
 \Gamma^L&=\frac{a^2}{30}(1+2c_\gamma^2)+O(a^4).
 \label{eq:small-a-mode-shapes}
\end{align}
Exchange symmetry removes the integrated cubic term. All four leading responses lie in the span of $1$ and $c_\gamma^2$. At this order $\Gamma^V=2\Gamma^T$ and $2\Gamma^L=\Gamma^T+\Gamma^B$, so the angular dependence alone determines at most two combinations of the four amplitudes.

\subsubsection{$T$ mode (tensor)}
\label{ssec:t}

At fixed $0<\mu<1$ the tensor curves approach the corresponding Earth term at intermediate angles (Fig.~\ref{fig:T}). Near alignment the PP phase remains coherent for $\mu a_w\lesssim1$. The equal-distance endpoint then approaches twice the Earth-term value, tending to $1/3$ when the large-distance limit is followed by $\mu\to1^-$.

At small $a$ the tensor curve instead has the quadrupolar shape $3\cos^2\gamma-1$ [Eq.~\eqref{eq:small-a-mode-shapes}]. It changes sign between alignment and a right angle. The Hellings--Downs shape emerges at finite nonzero angle in the luminal short-wavelength limit. The factor of two confined to the equal-distance forward endpoint has a different origin: the two pulsar terms sample the same wave phase there. For distinct distances $a_w\ge |a_u-a_v|$, so a small angular separation alone does not ensure that coherence.

\begin{widefigure}
\centering
\resizebox{0.375\textwidth}{!}{\includegraphics[trim=0 34.5bp 0 0,clip]{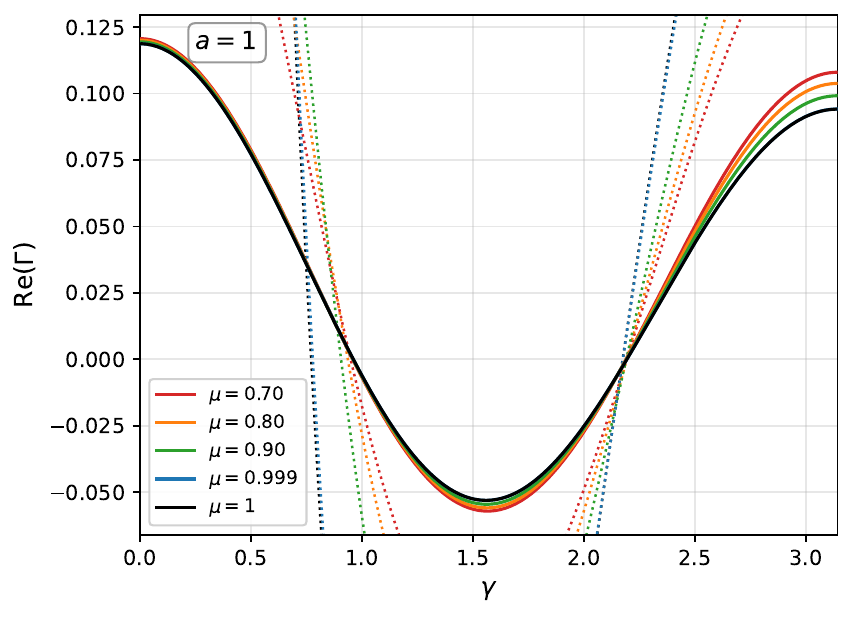}}\hspace{1.5em}
\resizebox{0.375\textwidth}{!}{\includegraphics[trim=0 34.5bp 0 0,clip]{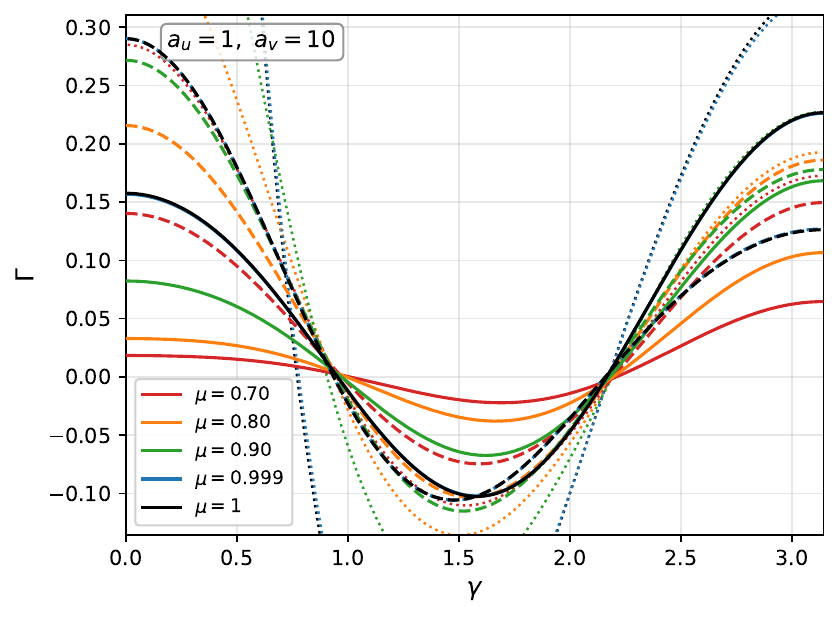}}\\[2pt]
\resizebox{0.375\textwidth}{!}{\includegraphics[trim=0 34.5bp 0 0,clip]{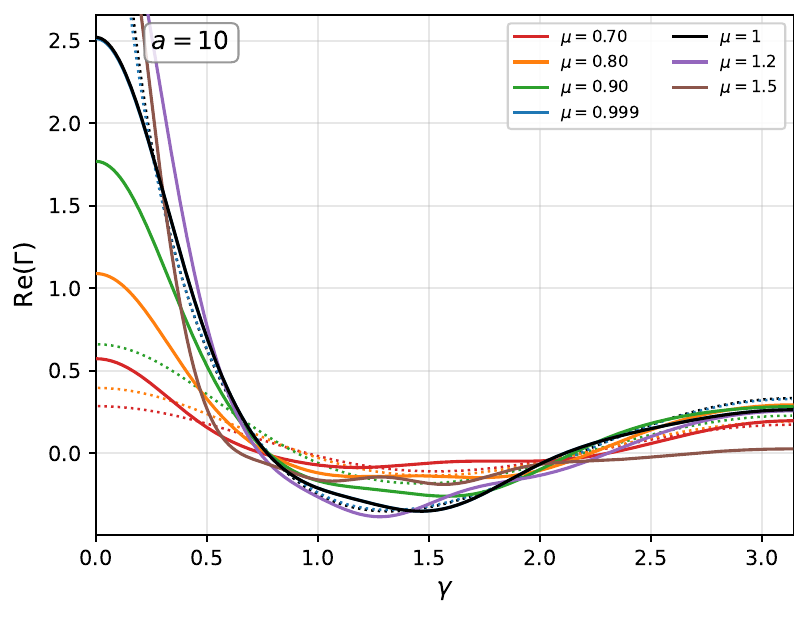}}\hspace{1.5em}
\resizebox{0.375\textwidth}{!}{\includegraphics[trim=0 34.5bp 0 0,clip]{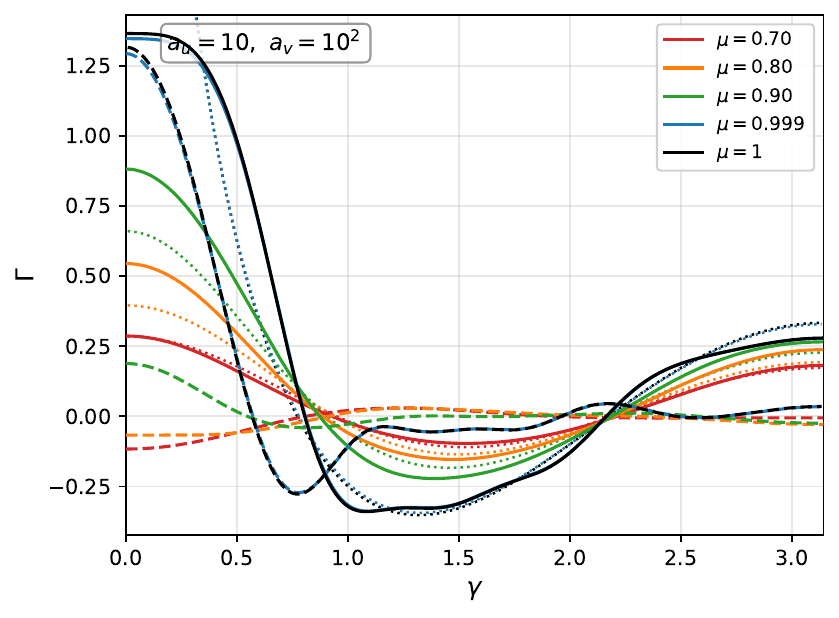}}\\[2pt]
\resizebox{0.375\textwidth}{!}{\includegraphics{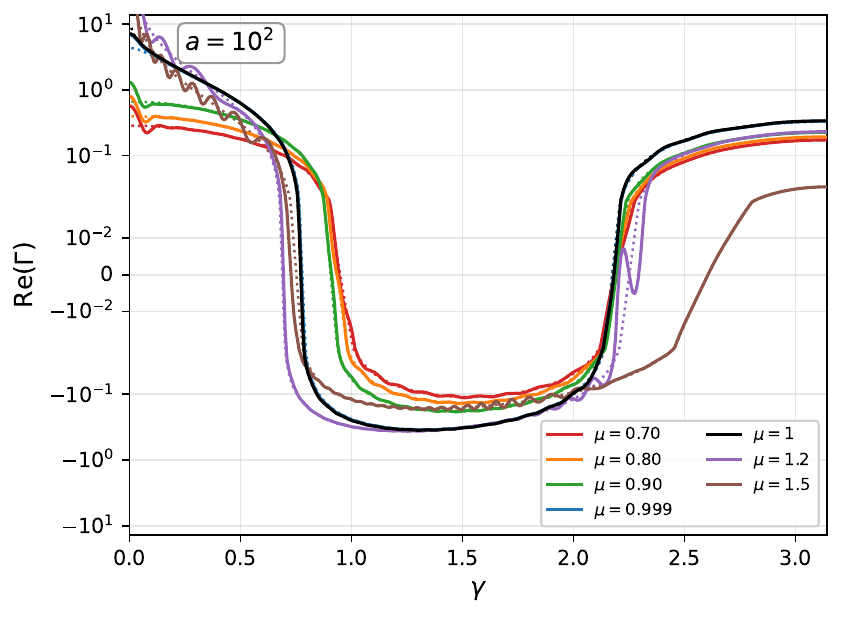}}\hspace{1.5em}
\resizebox{0.375\textwidth}{!}{\includegraphics{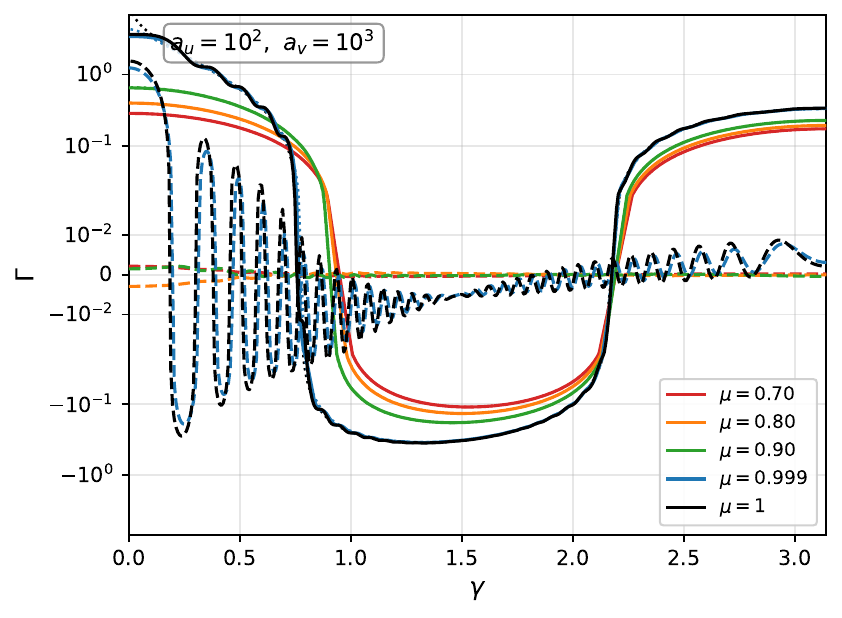}}
\caption{Vector ORF. The bottom row uses a symmetric logarithmic scale.}
\label{fig:V}
\end{widefigure}

\subsubsection{$V$ mode (vector)}
\label{ssec:v}

At $\mu=1$ the vector numerator vanishes linearly in $1+x$ near the collinear resonance. With $t=1+x$, the aligned numerator is $4t+O(t^2)$, giving $2\ln a+O(1)$. For $\mu=0.999$ it reaches about $7$ at $a=10^2$ and $9$ at $a=10^3$ before eventual saturation (Figs.~\ref{fig:V} and~\ref{fig:zoom}).

In the small-$a$ limit the vector curve has the same angular zeros as the tensor curve and twice its amplitude in our normalization. Their angular shapes separate as $a$ increases. At alignment the vector numerator removes only one power of the luminal denominator, leaving appreciable contributions from a range of directions about the pulsar axis. The finite pulsar phase cuts off the resulting logarithm. This gives a peak stronger than the bounded tensor peak, but much weaker than the linear longitudinal growth.

\begin{widefigure}
\centering
\resizebox{0.375\textwidth}{!}{\includegraphics[trim=0 34.5bp 0 0,clip]{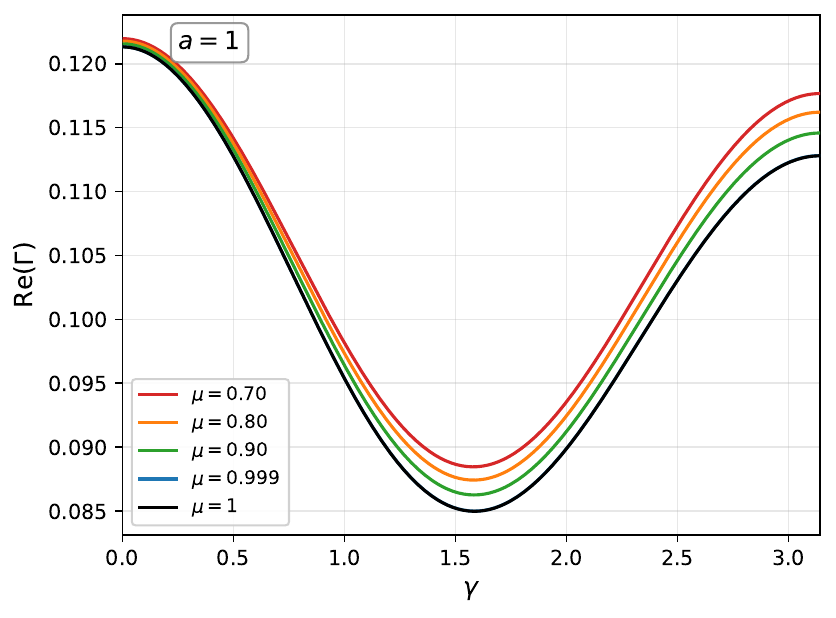}}\hspace{1.5em}
\resizebox{0.375\textwidth}{!}{\includegraphics[trim=0 34.5bp 0 0,clip]{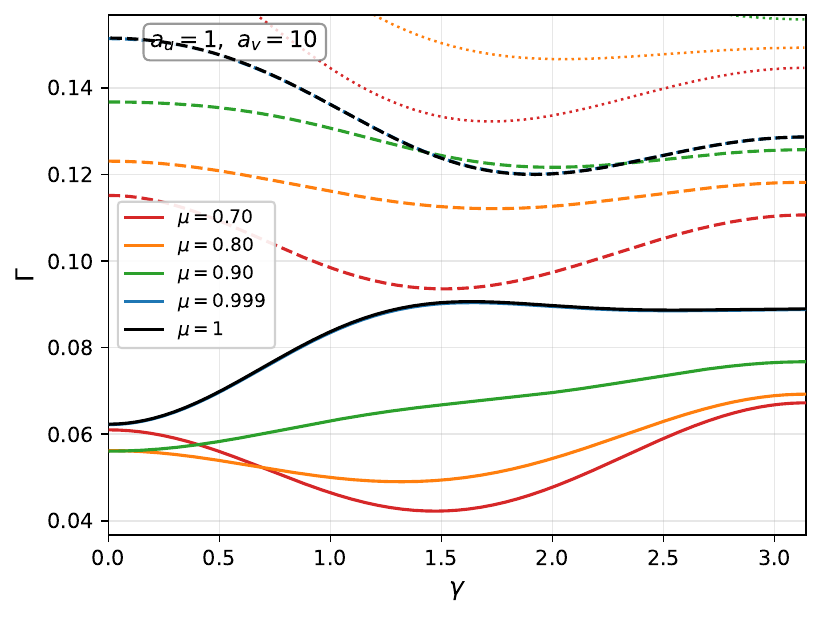}}\\[2pt]
\resizebox{0.375\textwidth}{!}{\includegraphics[trim=0 34.5bp 0 0,clip]{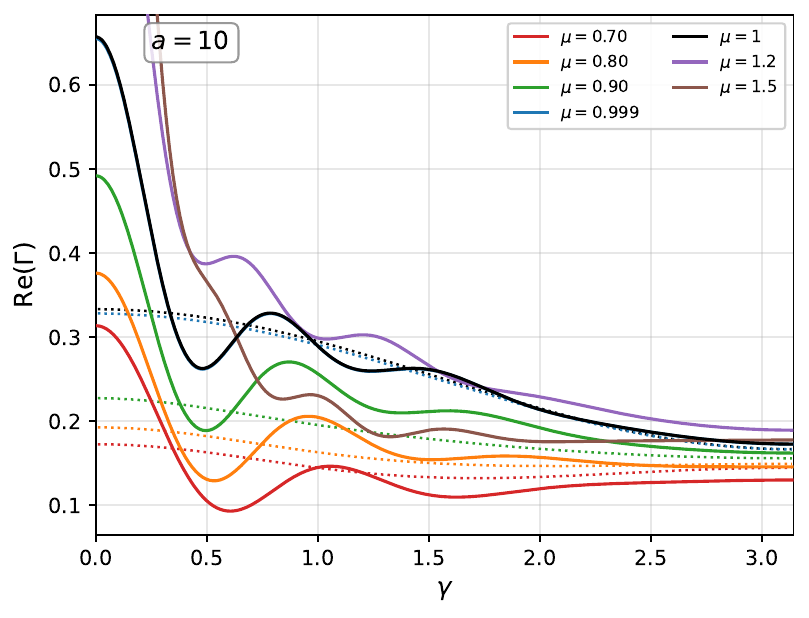}}\hspace{1.5em}
\resizebox{0.375\textwidth}{!}{\includegraphics[trim=0 34.5bp 0 0,clip]{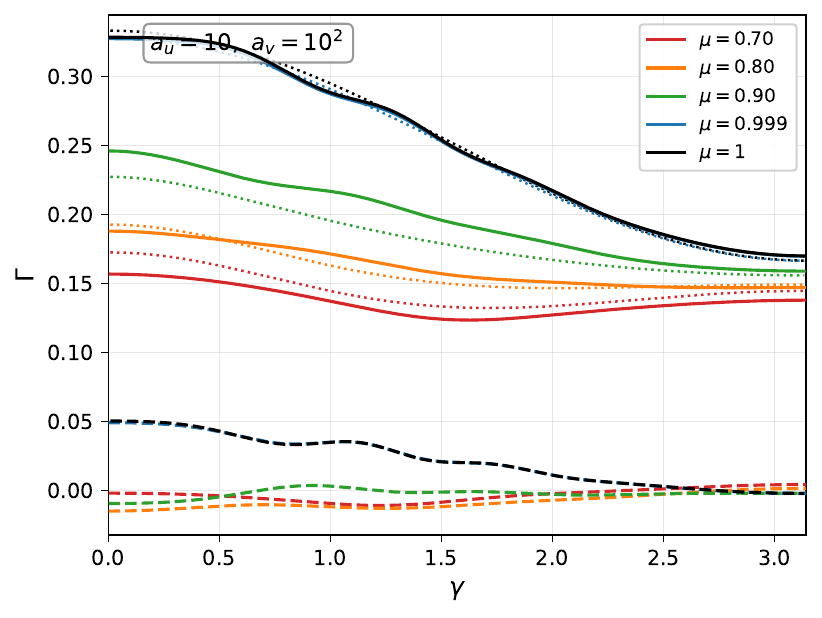}}\\[2pt]
\resizebox{0.375\textwidth}{!}{\includegraphics{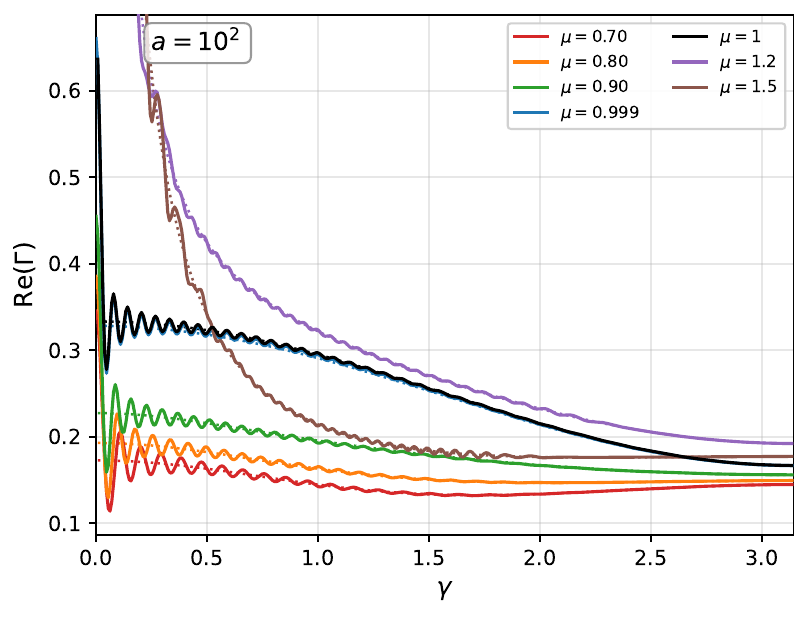}}\hspace{1.5em}
\resizebox{0.375\textwidth}{!}{\includegraphics{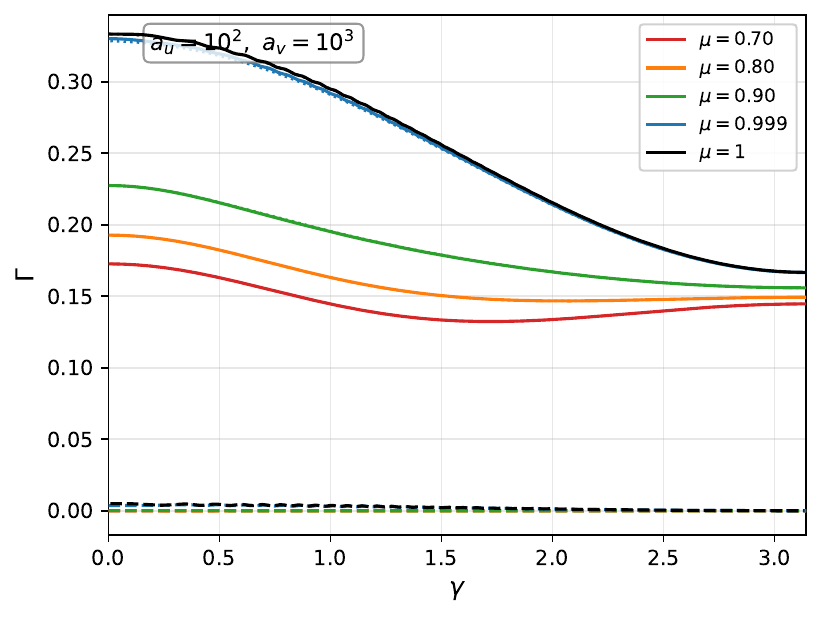}}
\caption{Breathing ORF.}
\label{fig:B}
\end{widefigure}

\subsubsection{$B$ mode (scalar breathing)}
\label{ssec:b}

The breathing numerator vanishes on either pulsar axis. At both collinear endpoints it equals twice the tensor numerator, so $\Gamma^B=2\Gamma^T$ even for unequal distances. The near-luminal equal-distance peak tends to $2/3$ as $a\to\infty$ and then $\mu\to1^-$, while the limiting Earth-term curve $\tfrac14+\tfrac1{12}\cos\gamma$ reaches $1/3$ at alignment (Fig.~\ref{fig:B}).

At $\mu=1$ both aligned numerators vanish quadratically in $1+x$, giving limiting responses of $2/3$ for $B$ and $1/3$ for $T$. Away from the endpoints the two responses are readily distinguished. At short distances the breathing factor $3+\cos^2\gamma$ stays positive where the tensor curve crosses zero. At large distances its luminal Earth term varies smoothly with angle. The narrow excess near alignment measures the phase correlation of the two pulsar terms on top of this smooth response. A finite forward peak can therefore occur for a transverse scalar polarization even though its antenna projection vanishes on the pulsar axis.

\begin{widefigure}
\centering
\resizebox{0.375\textwidth}{!}{\includegraphics[trim=0 34.5bp 0 0,clip]{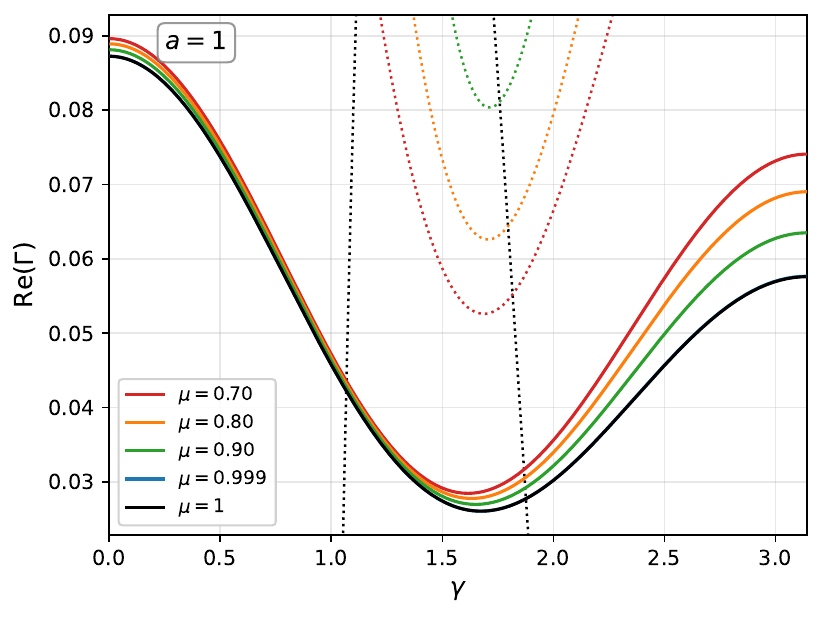}}\hspace{1.5em}
\resizebox{0.375\textwidth}{!}{\includegraphics[trim=0 34.5bp 0 0,clip]{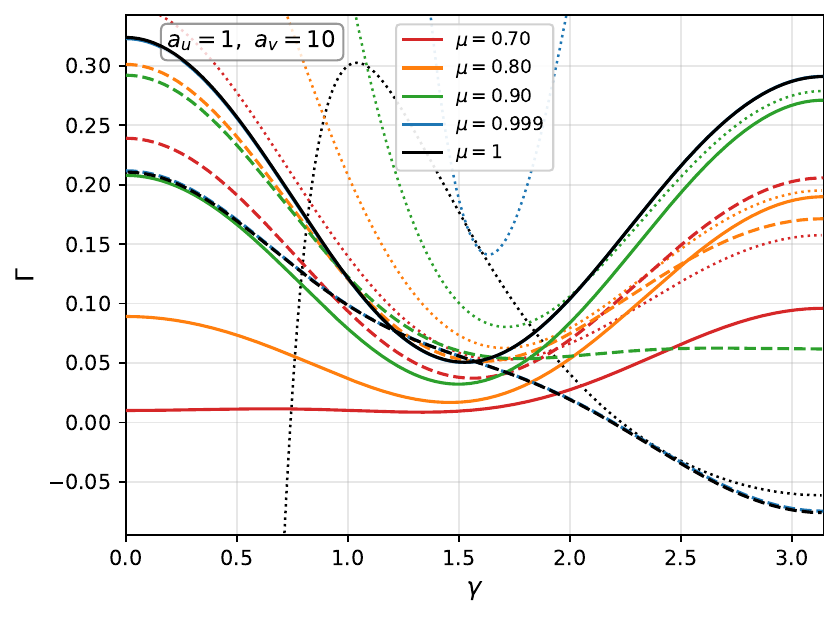}}\\[2pt]
\resizebox{0.375\textwidth}{!}{\includegraphics[trim=0 34.5bp 0 0,clip]{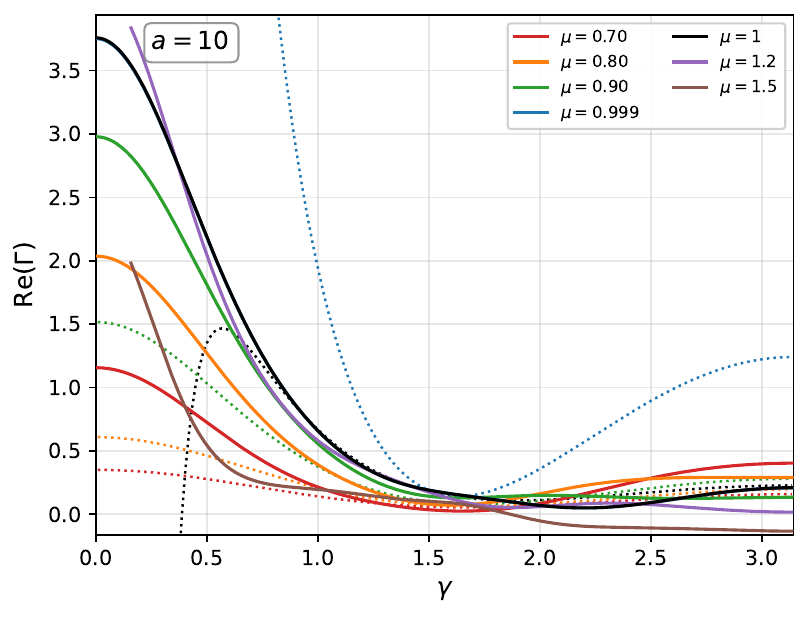}}\hspace{1.5em}
\resizebox{0.375\textwidth}{!}{\includegraphics[trim=0 34.5bp 0 0,clip]{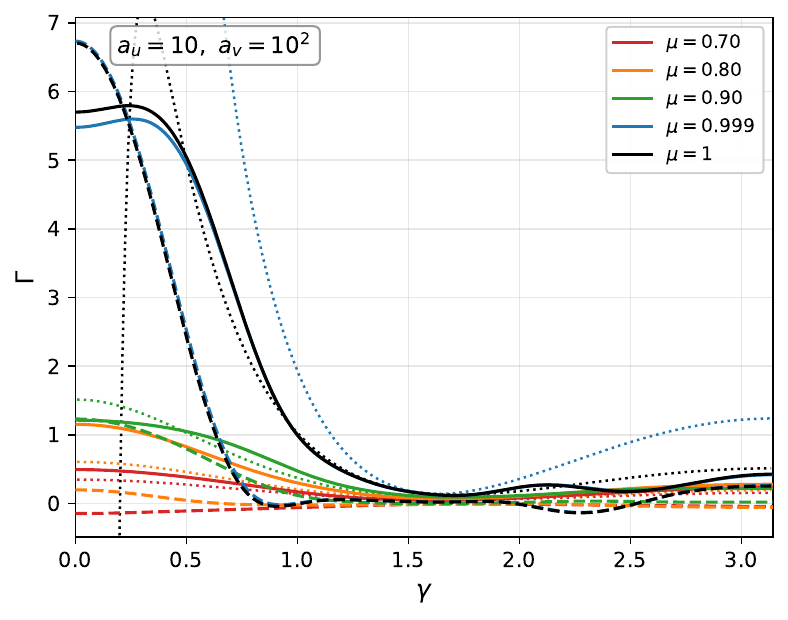}}\\[2pt]
\resizebox{0.375\textwidth}{!}{\includegraphics{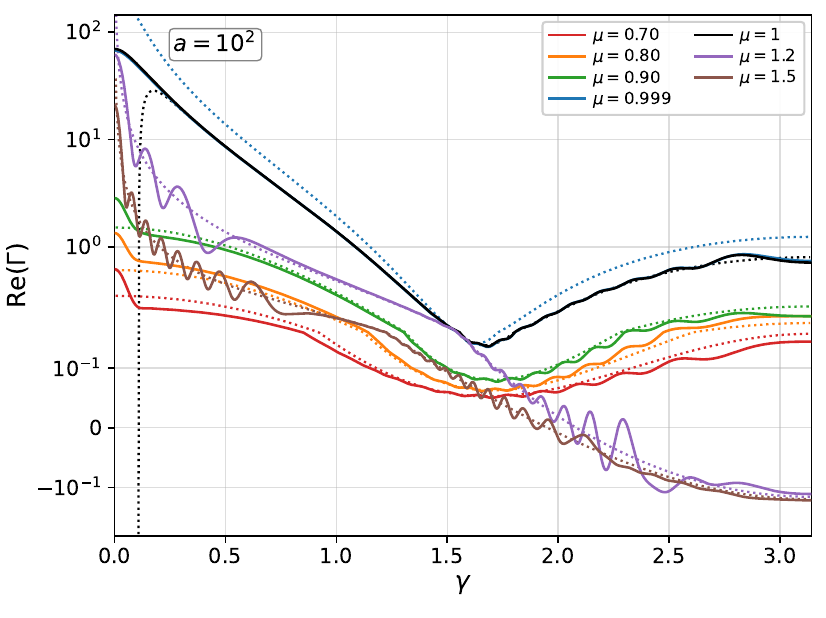}}\hspace{1.5em}
\resizebox{0.375\textwidth}{!}{\includegraphics{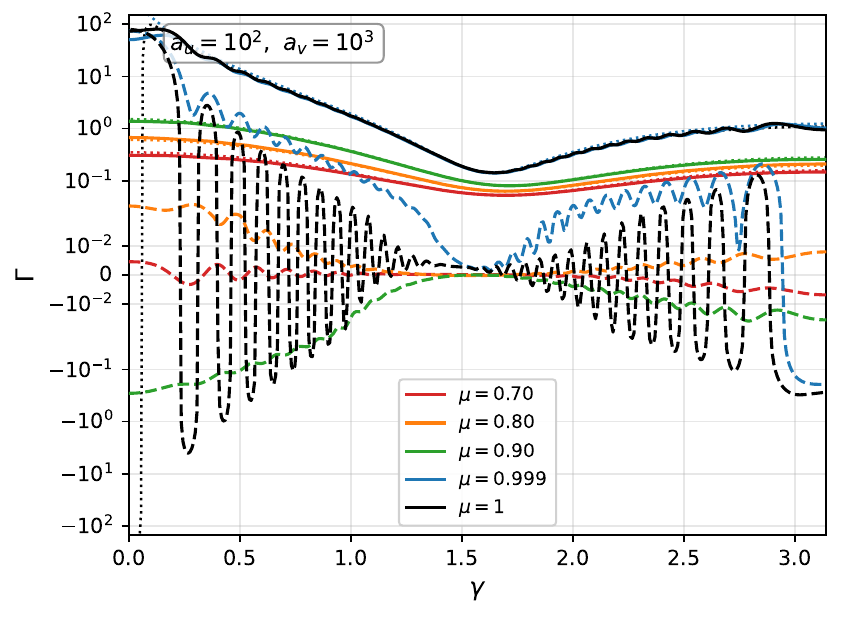}}
\caption{Longitudinal ORF. Both bottom panels use a symmetric logarithmic vertical scale to display the sign of the correlation. At $a_u=a_v=100$ and $\gamma=\pi$, the finite-distance response is $-0.11123$ for $\mu=1.2$ and $-0.12180$ for $\mu=1.5$.}
\label{fig:L}
\end{widefigure}

\subsubsection{$L$ mode (scalar longitudinal)}
\label{ssec:l}

The longitudinal numerator $n_u^2n_v^2$ stays finite on the common pulsar axis, giving the strongest small-angle enhancement (Fig.~\ref{fig:L}). At $\mu=0.999$ the peak reaches about $68$ at $a=10^2$ and $5\times10^2$ at $a=10^3$. The complete pulsar factor regulates the divergent Earth term at alignment. For $\mu$ just below unity, $a(1-\mu)\sim1$ marks the crossover from near-luminal growth toward a plateau.

At $\mu=1$, $F^L(x^2)=x^4$ equals one at $x=-1$. The identity $\int_0^\infty(1-\cos u)\,\dd u/u^2=\pi/2$ in Eq.~\eqref{eq:autocorrelation-exact-corrected} yields the aligned growth $\pi a/4$. For unequal distances the coherent peak also has an imaginary part. Swapping unequal distances conjugates the diagonal kernel and reverses the sign of its imaginary part. Its angular width and height depend on the pulsar distances. A mass measurement from such a feature would require the signal spectrum, noise and angular sampling of an array.

\subsubsection{Scalar breathing--longitudinal coherence}
\label{sec:bl-coherence}
If a single stochastic scalar excites both projections, the cross terms in Eq.~\eqref{eq:blphys-CRCI} contribute to the timing correlation. At equal distances $\Gamma^{LB}=(\Gamma^{BL})^*$ and the coherent contribution is $2C_R\operatorname{Re}\Gamma^{BL}-2C_I\operatorname{Im}\Gamma^{BL}$. Thus an imaginary ordered response can contribute to a real pair correlation. At strict alignment or antialignment $n_v^2=n_u^2$ and $F^{BL}=F^{LB}$, so the sensitivity to $C_I$ vanishes even for unequal distances. The finite-distance curves in Fig.~\ref{fig:bl-validation} use the common sky integral~\eqref{eq:orf-def}. At $\mu=1$ the closed form~\eqref{blone:result-compressed} provides an independent check.

At $\mu=1$, hold $0<\gamma<\pi$ and the positive distance ratio fixed as both distances grow. Write $\mathcal A_\gamma=\sqrt2(1+c_\gamma)/8$, $h_\gamma=-\sqrt2(1+4c_\gamma/3)/4$ and $\ell_i=\ln(2a_i)+\gamma_E$. The ordered pair obeys
\begin{equation}
\begin{aligned}
 \Gamma^{BL,(1)}&=\mathcal A_\gamma(\ell_v-\ii\pi/2)+h_\gamma+o(1),\\
 \Gamma^{LB,(1)}&=\mathcal A_\gamma(\ell_u+\ii\pi/2)+h_\gamma+o(1).
\end{aligned}\label{blgen:massless-large-a}
\end{equation}
The logarithm follows the pulsar carrying the longitudinal projection. In the bottom-right panel the two real asymptotes therefore differ by $\mathcal A_\gamma\ln 10$ for $a_v=10a_u$. At a right angle its coefficient is $\sqrt2/8$ for both orders, whereas the corresponding $LL$ coefficient $c_\gamma^2/[2(1-c_\gamma)]$ vanishes. Thus a widely separated pair can retain a logarithmic scalar cross response. At the strict endpoints the identity $\Gamma^{BL}=\Gamma^{LB}=\Gamma^V/(2\sqrt2)$ applies at every distance [Eq.~\eqref{eq:ordered-endpoint-scaling}]. At $\mu=1$ and equal distances, the aligned logarithmic coefficient is twice the forward limit of the fixed-angle expression, while the antialigned response tends to $1/(6\sqrt2)$.

\begin{widefigure}
\centering
\resizebox{0.375\textwidth}{!}{\includegraphics[trim=0 34.5bp 0 0,clip]{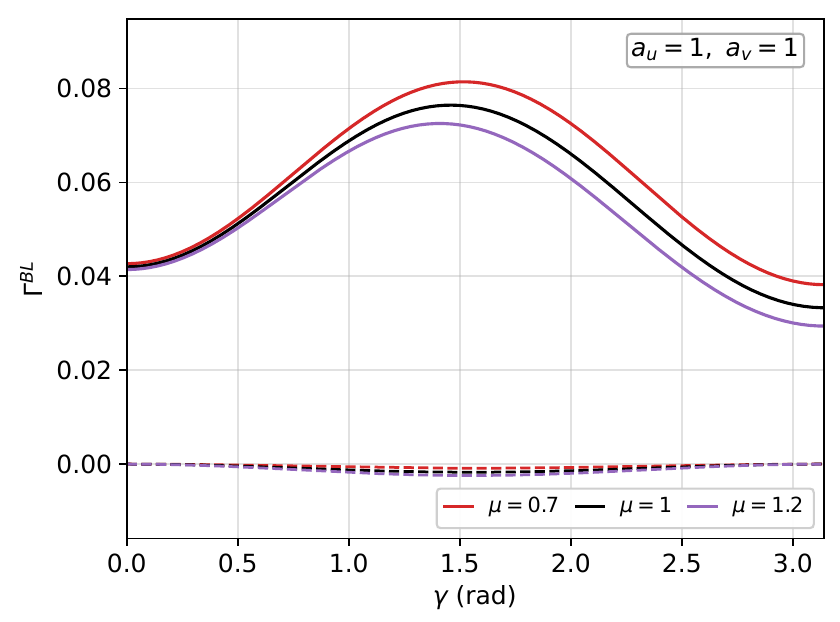}}\hspace{1.5em}\resizebox{0.375\textwidth}{!}{\includegraphics[trim=0 34.5bp 0 0,clip]{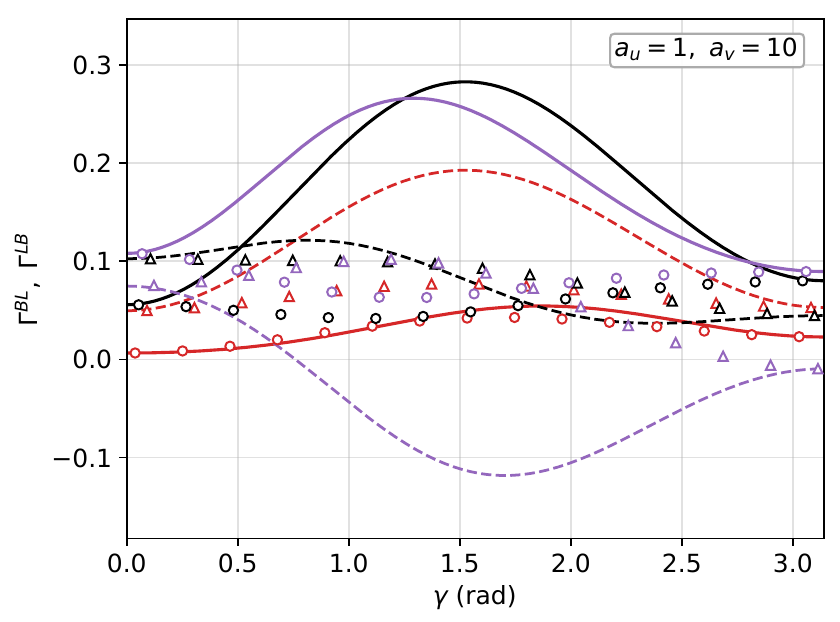}}\\[2pt]
\resizebox{0.375\textwidth}{!}{\includegraphics[trim=0 34.5bp 0 0,clip]{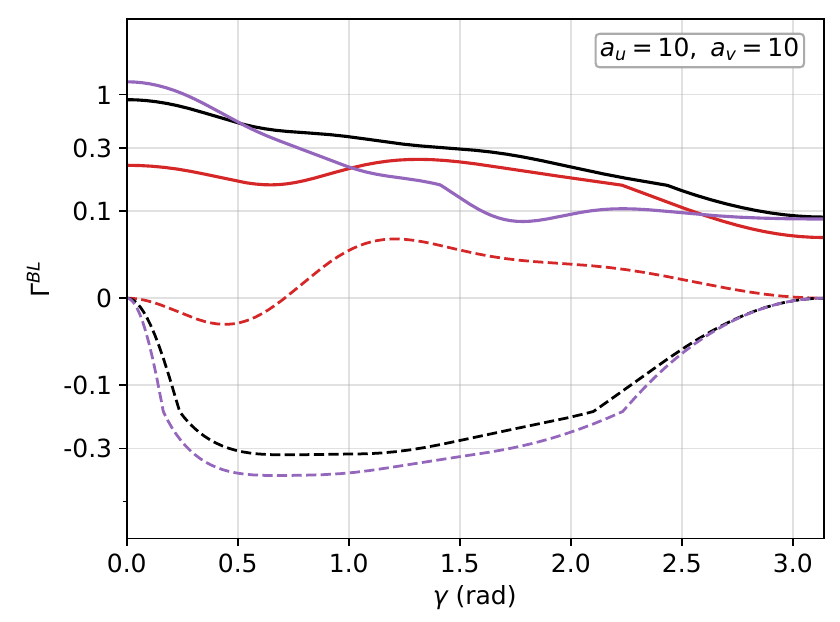}}\hspace{1.5em}\resizebox{0.375\textwidth}{!}{\includegraphics[trim=0 34.5bp 0 0,clip]{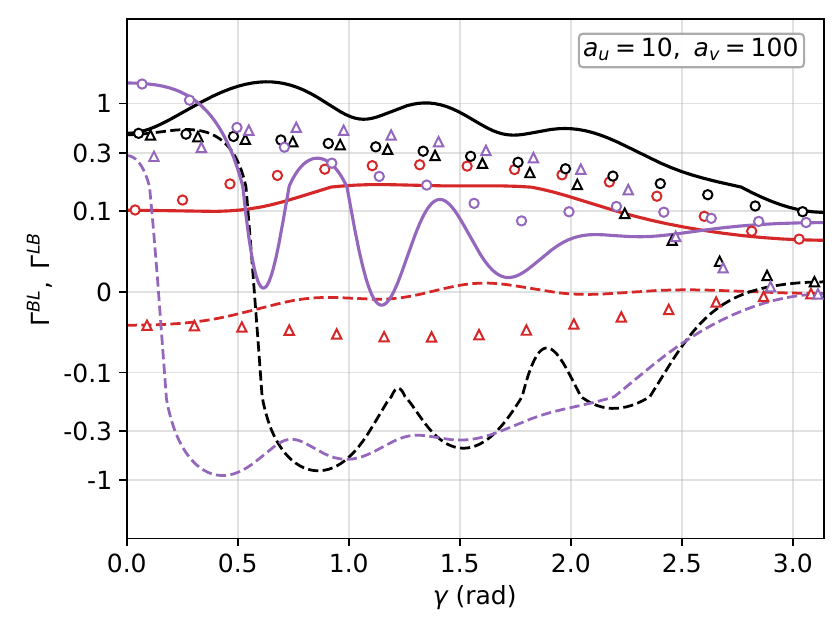}}\\[2pt]
\resizebox{0.375\textwidth}{!}{\includegraphics{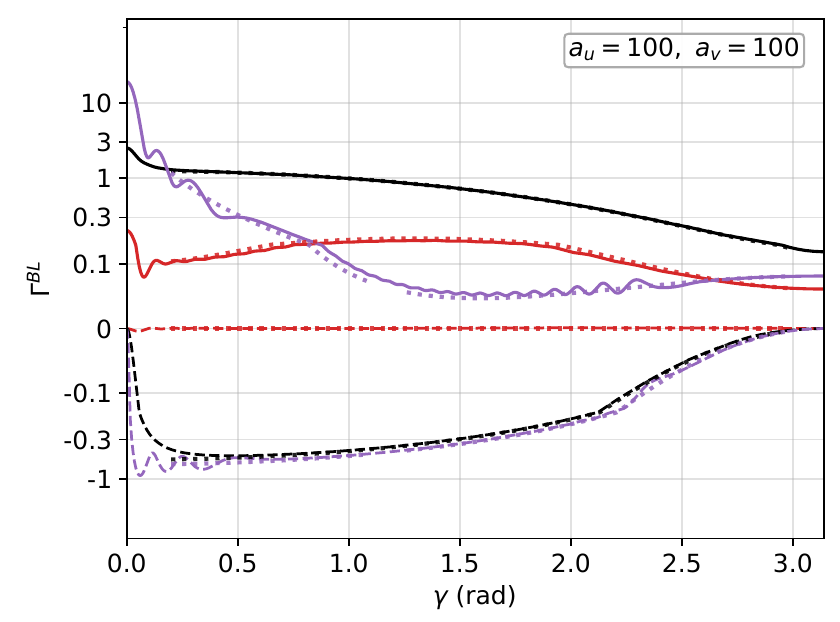}}\hspace{1.5em}\resizebox{0.375\textwidth}{!}{\includegraphics{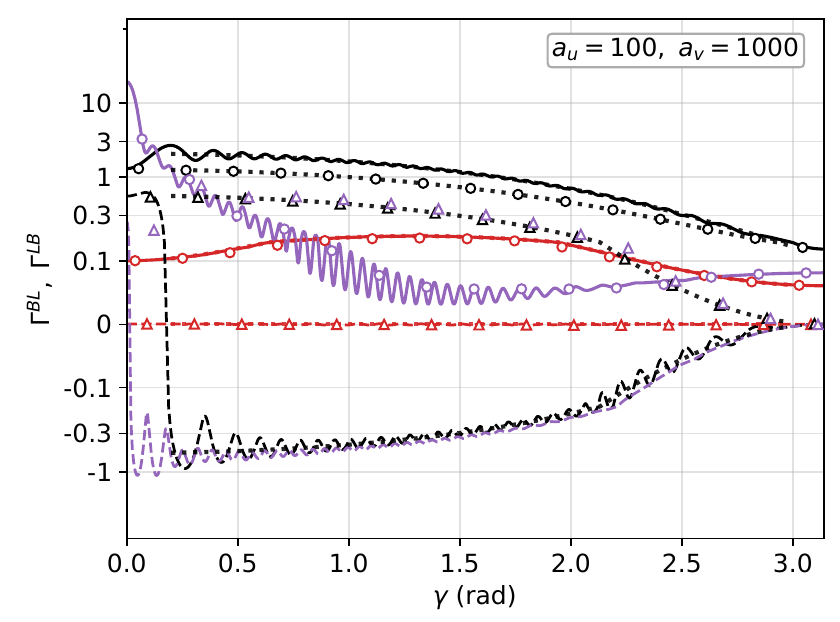}}
\caption{Ordered scalar kernels versus $\gamma$ on the distance grid of Figs.~\ref{fig:T}--\ref{fig:L}. For $BL$, solid and dashed lines give the real and imaginary parts. At equal distances $LB=BL^*$; at $a_v=10a_u$ open circles and triangles give the real and imaginary parts of $LB$. Dotted curves in the bottom row give fixed-angle large-distance references: the common real Earth term for $\mu=0.7$, the two ordered luminal asymptotes of Eq.~\eqref{blgen:massless-large-a}, and the equal-distance limit for $\mu=1.2$ away from cone tangency. At $\mu=1$ the upper dotted real curve on the right is $BL$ and the lower one is $LB$.}
\label{fig:bl-validation}
\end{widefigure}

For $a_u=a_v=a\to\infty$ at fixed $\mu\ne1$ and $0<\gamma<\pi$, excluding cone tangency $\mu\cos(\gamma/2)=1$, the same moment integrals give
\begin{equation}
\begin{aligned}
 \Gamma^{BL,(\mu)}_\infty&=R_\mu-\ii D_\mu,\qquad
 \Gamma^{LB,(\mu)}_\infty=R_\mu+\ii D_\mu,\\
 D_\mu&=\begin{cases}0,&0<\mu<1,\\
 \pi\mathcal A_\gamma/\mu^3,&\mu>1.
 \end{cases}
\end{aligned}\label{blgen:imaginary-limit}
\end{equation}
\begin{equation}
\begin{aligned}
 R_\mu={}&\frac{\sqrt2}{4\mu^4}\Big[\tfrac23c_\gamma\mu^2-1-2c_\gamma\\
 &+(1+c_\gamma)(2-\mu^2)H_\mu+(\mu^2-1)K_{\rm phys}\Big].
\end{aligned}\label{blgen:real-limit}
\end{equation}
Here $H_\mu=(2\mu)^{-1}\ln|(1+\mu)/(1-\mu)|$ and Eq.~\eqref{blgen:physical-master} gives $K_{\rm phys}(\mu,\gamma)$. The single-cone terms survive with opposite signs in the two orders. In Fig.~\ref{fig:distance-fixed} the displayed $BL$ imaginary part tends to zero for $\mu<1$ and to a negative plateau for $\mu>1$. The $LB$ plateau has the opposite sign. Exactly at $\mu=1$ their magnitudes approach $\pi\mathcal A_\gamma/2$. The finite-distance transition is given in Eqs.~\eqref{blgen:joint-limit} and~\eqref{eq:bl-transition-imag}.

Positive-semidefinite source spectra and the response Gram structure imply
\begin{equation}
\begin{aligned}
 |S_{z,uv}|^2&\le S_{z,uu}S_{z,vv},\\
 |\Gamma_{uv}^{BL}|^2&\le\Gamma_{uu}^{BB}\Gamma_{vv}^{LL}.
\end{aligned}\label{eq:blphys-gram-bound}
\end{equation}
The right-hand side of the second inequality contains auto responses, not cross responses that may change sign. Define the auto-response overlap $\eta_{BL}=\Gamma_{uu}^{BL}/\sqrt{\Gamma_{uu}^{BB}\Gamma_{uu}^{LL}}$. Then $0\le\eta_{BL}\le1$ and
\begin{equation}
 \frac{|2C_R\Gamma_{uu}^{BL}|}{S_h^{BB}\Gamma_{uu}^{BB}+S_h^{LL}\Gamma_{uu}^{LL}}\le\eta_{BL}.\label{eq:blphys-auto-bound}
\end{equation}
In the massless case, $\eta_{BL}\sim\sqrt{3/\pi}\ln(a)/\sqrt a\to0$, whereas $\eta_{BL}\to1$ for fixed $\mu>1$. The latter follows from the leading auto-response matrix on the interior resonance circle:
\begin{equation}
\begin{gathered}
 \frac1a\begin{pmatrix}\Gamma_{uu}^{BB}&\Gamma_{uu}^{BL}\\\Gamma_{uu}^{LB}&\Gamma_{uu}^{LL}\end{pmatrix}
 \longrightarrow\frac{\pi}{4\mu}vv^{\mathsf T},\\
 v=\begin{pmatrix}1-\mu^{-2}\\\sqrt2\,\mu^{-2}\end{pmatrix}.
\end{gathered}\label{eq:blphys-resonant-rankone}
\end{equation}
This is a rank-one structure of the leading detector response. It neither requires a rank-one source spectrum nor implies proportional responses over the entire sky.

The known conformal scalar combination provides a concrete example in which coherence cannot be omitted~\cite{qin2021}. If one scalar perturbation obeys $h_L=\beta h_B$ with $\beta=(1-\mu^2)/\sqrt2$, then at every sky direction and every finite distance,
\begin{align}
 R_u^{\rm eff}&=R_u^B+\beta R_u^L=\frac{1-\mu n_u}{2}[1-e^{-\ii a_u(1+\mu n_u)}],\nonumber\\
 \Gamma_{{\rm eff},uv}&=\Gamma_{uv}^{BB}+\beta(\Gamma_{uv}^{BL}+\Gamma_{uv}^{LB})+\beta^2\Gamma_{uv}^{LL}.\label{eq:blphys-exact-cancellation}
\end{align}
For this real $\beta$, $C_{BL}=\beta S_h^{BB}$ and $S_h^{LL}=\beta^2S_h^{BB}$: the nonzero scalar source matrix has rank one and $C_I=0$. The two cross terms exactly cancel the denominator enhancement; adding only $BB$ and $LL$ intensities cannot reproduce it. At fixed $\mu>0$,
\begin{equation}
\begin{aligned}
 \Gamma_{{\rm eff},uu}&\longrightarrow\frac12(1+\mu^2/3),\\
 \Gamma_{{\rm eff},uv}&\longrightarrow\frac14(1+\mu^2c_\gamma/3),\qquad 0<\gamma<\pi.
\end{aligned}\label{eq:blphys-eff-auto}
\end{equation}
The second limit holds as both distances grow at fixed nonzero angular separation: the three oscillatory terms then have spatial wave numbers $\mu a_u,\mu a_v,\mu a_w\to\infty$ and smooth amplitudes. The standard positive-mass-squared conformal model covers only $0<\mu\le1$. The same cancellation for $\mu>1$ is an algebraic statement whose physical realization requires another propagation model. When frequency is varied at fixed mass, the amplitude ratio that preserves this cancellation also varies with $\mu(f)$.
At fixed frequency, the nondegenerate cross-response limit in Eq.~\eqref{eq:blphys-eff-auto} contains only a monopole and a dipole~\cite{qin2021}. These angular templates coincide with a common clock monopole and the isotropic dipole template used for solar-system-ephemeris errors~\cite{antoniadis2022ipta,arzoumanian2021st}. Angular correlations in this limit alone therefore do not distinguish the contributions; frequency dependence, finite-distance effects, or independent clock and ephemeris information are needed to test that distinction.

Statistical homogeneity makes the Fourier covariance diagonal in wave vector. At fixed frequency a nonzero scalar cross spectrum requires common wave-vector support. Modes on disjoint wave-number shells therefore contribute only their diagonal spectra.

\begin{widefigure}
\centering
\resizebox{0.375\textwidth}{!}{\includegraphics[trim=0 34.5bp 0 0,clip]{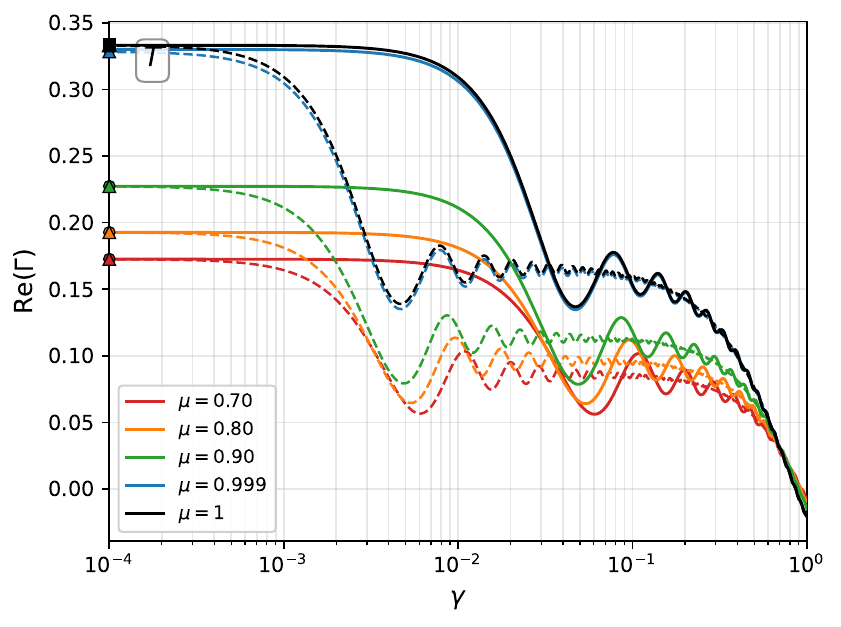}}\hspace{1.5em}
\resizebox{0.375\textwidth}{!}{\includegraphics[trim=0 34.5bp 0 0,clip]{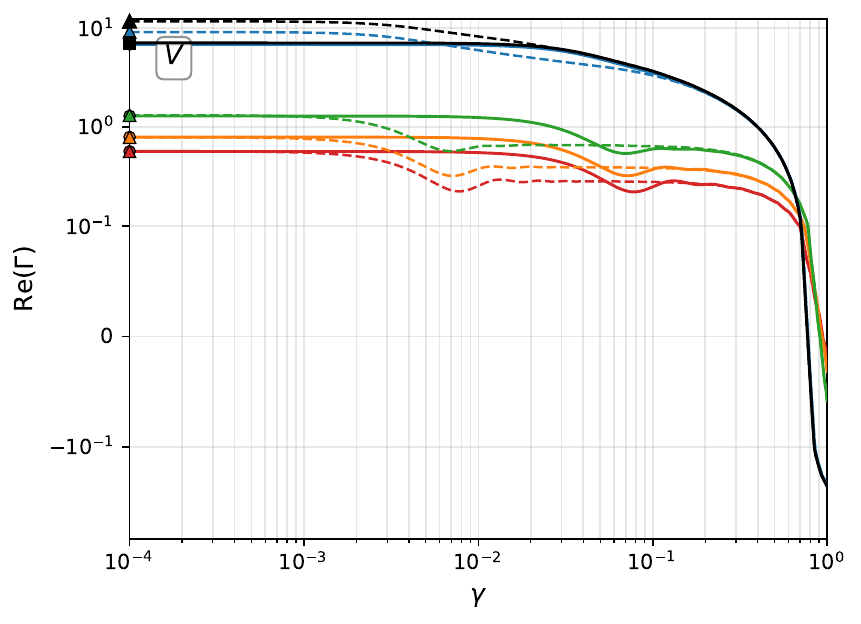}}\\[4pt]
\resizebox{0.375\textwidth}{!}{\includegraphics[trim=0 34.5bp 0 0,clip]{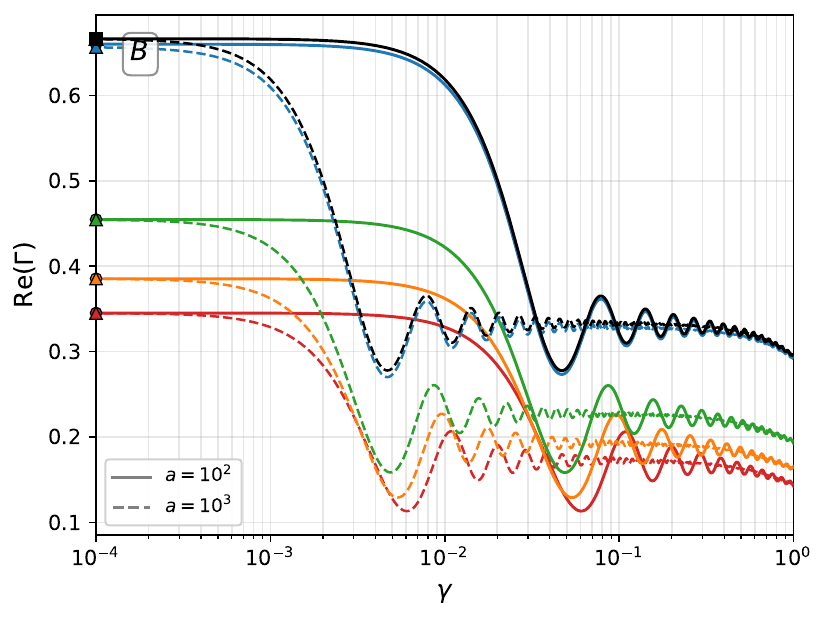}}\hspace{1.5em}
\resizebox{0.375\textwidth}{!}{\includegraphics[trim=0 34.5bp 0 0,clip]{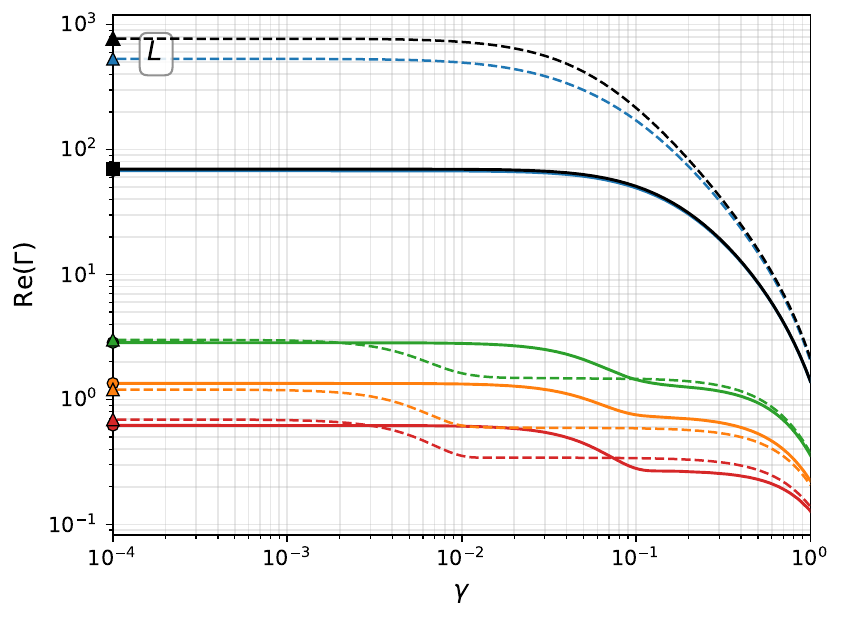}}\\[4pt]
\resizebox{0.375\textwidth}{!}{\includegraphics{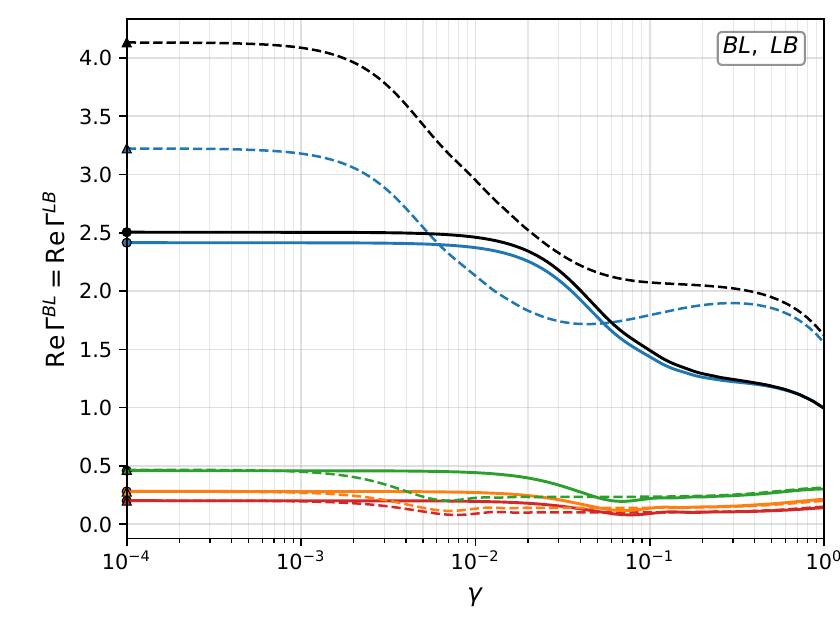}}\hspace{1.5em}
\resizebox{0.375\textwidth}{!}{\includegraphics{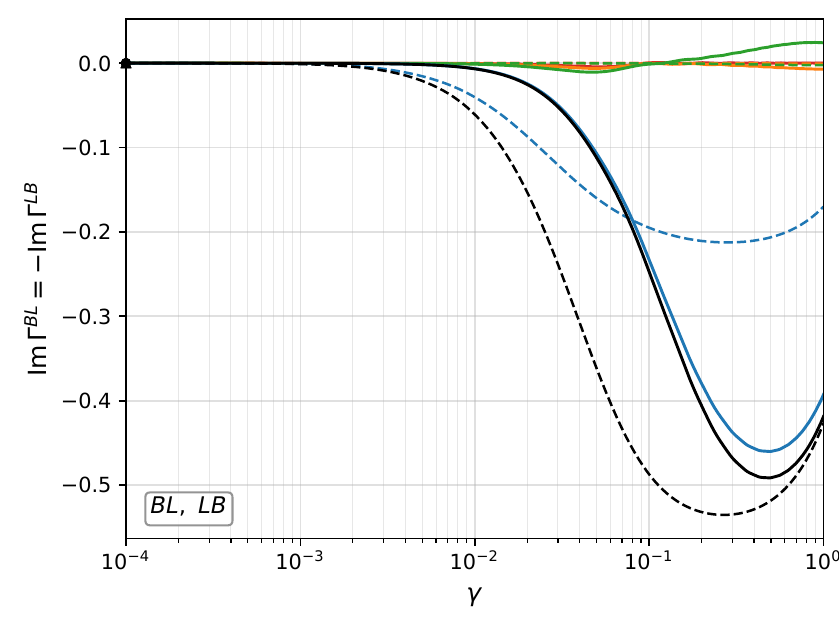}}
\caption{Equal-distance responses at $10^{-4}\le\gamma\le1$ rad. Solid curves and circles correspond to $a=10^2$, dashed curves and triangles to $10^3$. The markers at the left edge give the exact $\gamma=0$ values. Bottom panels show the common real part of $BL$ and $LB$ and the imaginary part of $BL$; $\operatorname{Im}LB=-\operatorname{Im}BL$.}
\label{fig:zoom}
\end{widefigure}

\subsubsection{Small-angle pairs and the aligned limit}
\label{ssec:small-angle-pairs}
At equal distances the two longitudinal single-pulsar responses differ only by a rotation of the sky. Their norms are equal, so the Cauchy--Schwarz inequality applied to Eq.~\eqref{eq:orf-def} gives
\[
 |\Gamma^{L,(\mu)}(a,a,\gamma)|\leq\Gamma^{L,(\mu)}(a,a,0).
\]
Thus the aligned value sets the peak in Fig.~\ref{fig:zoom}. Outside the coherent core the PP term oscillates with the separation phase $\mu a_w=2\mu a\sin(\gamma/2)$. At alignment, $a(1-\mu)\sim1$ sets the crossover to saturation for $0<\mu<1$.

At alignment and equal distances, the real parts of $BL$ and $LB$ coincide and their imaginary parts vanish at every finite $a$. At $\mu=1$, the forward imaginary limit of the fixed-angle asymptote~\eqref{blgen:massless-large-a} is nonzero when $a\to\infty$ is taken first.

\begin{figure*}[t]
\centering
\includegraphics[width=.313\textwidth]{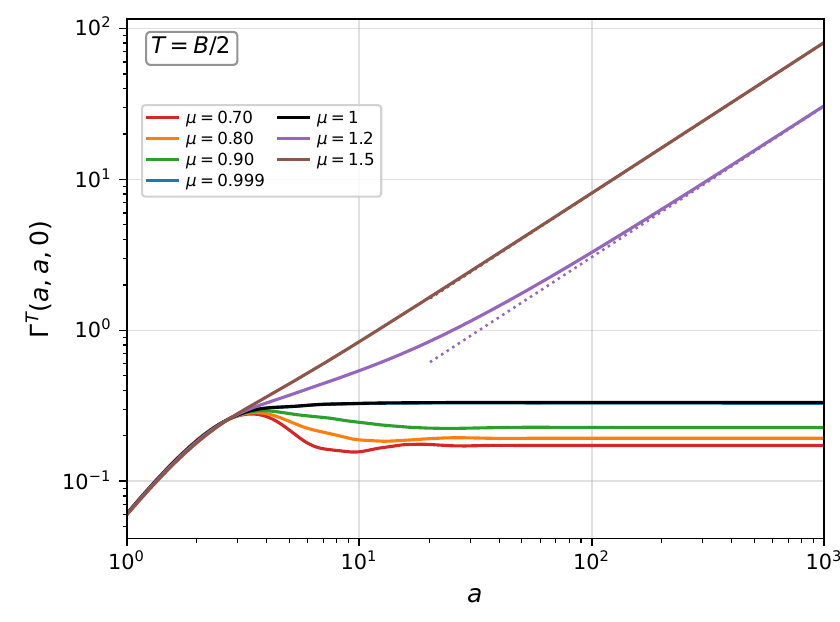}\hfill
\includegraphics[width=.313\textwidth]{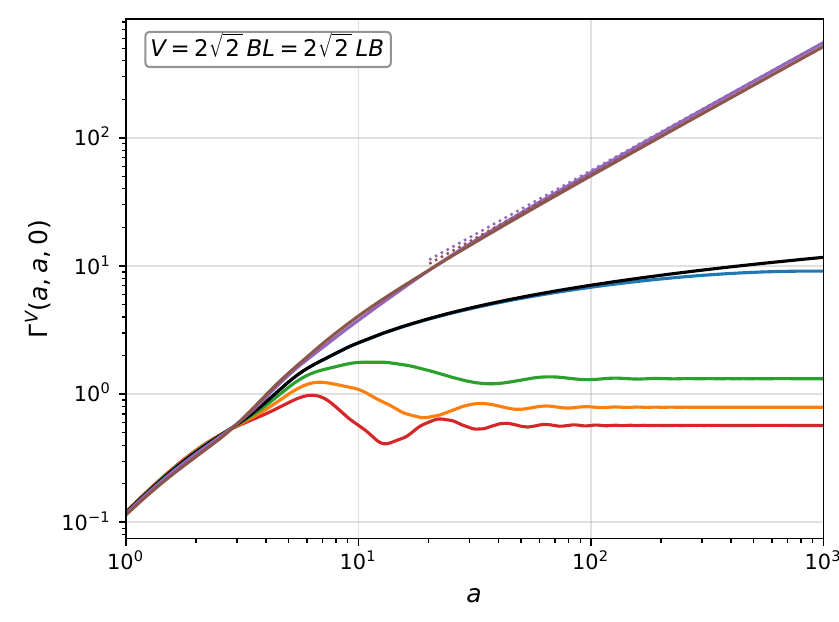}\hfill
\includegraphics[width=.313\textwidth]{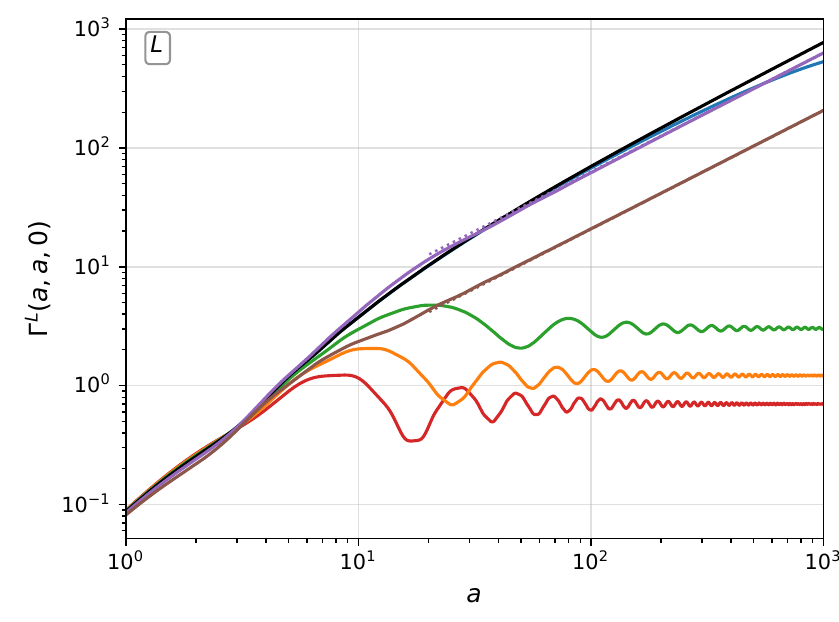}
\par\smallskip
{\small\begin{tabular}{@{}c@{\qquad\qquad}c@{\qquad\qquad}c@{}}\toprule
$0<\mu<1$ & $\mu=1$ & $\mu>1$ \\
\midrule
$2(\Gamma_{\rm EE}^{T},\Gamma_{\rm EE}^{V},\Gamma_{\rm EE}^{L})$ &
$(1/3,\,2\ln a,\,\pi a/4)$ &
$a(\alpha_T,\,\alpha_V,\,\pi/(2\mu^5))$ \\
\bottomrule\end{tabular}}\par
\caption{Aligned, equal-distance pulsars. Solid curves show the exact response at fixed $\mu$; dotted curves give Eq.~\eqref{eq:coll-mu-gt-1} for $\mu=1.2,1.5$. Each table entry gives the leading $(T,V,L)$ responses; $\Gamma_{\rm EE}^{A}=I_{EE}^A/(4\pi)$ at alignment. The other kernels follow from $B=2T$ and $BL=LB=V/(2\sqrt2)$ [Eq.~\eqref{eq:ordered-endpoint-scaling}].}
\label{fig:branches}
\end{figure*}

Figure~\ref{fig:branches} follows the strictly aligned pair as $a$ increases. For $0<\mu<1$ the zero lies outside the interval. The oscillatory term averages to zero, leaving twice the Earth term. At $\mu=1$ the zero is at $x=-1$. The orders of the numerator zeros then determine the polarization-dependent scalings in the table.

For fixed $\mu>1$ the zero is in the interior. Both sides of the peak contribute, giving Eq.~\eqref{eq:coll-mu-gt-1} and the longitudinal slope $\pi/(2\mu^5)$. As $\mu\to1^+$ this slope tends to $\pi/2$, twice the value at $\mu=1$. At the antiparallel endpoint the PP phase is $2a\mu x$: for fixed $0<\mu<1$ it averages away and leaves the single Earth term. Both endpoints obey $\Gamma^B=2\Gamma^T$ at every finite distance pair.

\subsection{Propagation threshold and the limit $\mu\to0$}
\label{ssec:cutoff}

For the standard massive dispersion relation, define
$f_g=m_gc^2/h$ and approach the propagating threshold from above,
$f\downarrow f_g$, so that $\mu\to0^+$.
The propagation cutoff and the absence of propagating modes below it were already discussed by Lee \textit{et al.}~\cite{lee2010}. The limit $\mu\to0^+$ is a small-wave-number limit, distinct from the small-$a_u,a_v$ limit:
$a_{u,v}$ approach the finite values $2\pi f_gL_{u,v}/c$.
The pulsar phases become independent of sky direction at $\mu=0$,
leaving the common factor
\begin{equation}
 \Phi_0=(1-e^{-\ii a_u})(1-e^{\ii a_v}).
 \label{eq:threshold-phase}
\end{equation}
Using the spherical moments of Table~\ref{tab:pol}, the complete
finite-distance threshold limits in our normalization are
\begin{equation}
 \Gamma^{A,(0)}=\frac{\Phi_0}{30}
 \begin{cases}
  3c_\gamma^2-1, & A=T,\\
  2(3c_\gamma^2-1), & A=V,\\
  3+c_\gamma^2, & A=B,\\
  1+2c_\gamma^2, & A=L,\\
  \sqrt2(2-c_\gamma^2), & A=BL,LB.
 \end{cases}
 \label{eq:threshold-orfs}
\end{equation}
The angular factors also occur in the small-distance expansion~\eqref{eq:small-a-mode-shapes}: both limits leave the same sky moment of the numerator. At threshold the multiplier is the full $\Phi_0$, even for large pulsar phases.

Thus the geometric ORF need not vanish at the propagation threshold.
For equal distances, $\Phi_0=4\sin^2(a/2)$, so the pulsar terms
remain coherent under angular averaging, even when $a\gg1$.
These surviving phases follow from the full response of Ref.~\cite{lee2010}; Liang and Trodden explicitly identified the equal-distance stationary-limit factor $2-2\cos(2\pi fL)$~\cite{liang2021}. Related finite-distance effects are also discussed by Choi \textit{et al.}~\cite{choi2026finite}.

At fixed finite $a_u,a_v$ the angular integral is even in $\mu$, with leading correction $O(\mu^2)$ [Appendix~\ref{app:threshold}]. The threshold approximation requires $\mu\ll1$ and $\mu a_u,\mu a_v\ll1$, which also implies $\mu a_w\ll1$. At fixed $0<\mu<1$, taking all three spatial phase scales $\mu a_u,\mu a_v,\mu a_w$ to infinity suffices to suppress all three oscillatory terms under sky averaging.
For $\delta=(f-f_g)/f_g\ll1$, one has $\mu\simeq\sqrt{2\delta}$,
so the fully coherent threshold region is parametrically
$\delta\ll[2\max(a_{u,g},a_{v,g})^2]^{-1}$, where
$a_{u,g}=2\pi f_gL_u/c$ and similarly for $v$.

For this dispersion relation, the propagating contribution has no support at $f<f_g$; any
vanishing or enhancement of the strain spectrum as $f\downarrow f_g$
requires a source and propagation model. Analytic continuation to imaginary $\mu$ does not by itself define the
subthreshold background: evanescent fields require separate boundary
conditions and are outside the isotropic propagating SGWB assumed above.

\subsection{Analytic continuation to subluminal phase velocity ($\mu>1$)}
\label{ssec:mu-gt-1}

For $\mu>1$ the phase velocity is subluminal. The dispersion relation determines the group velocity on each branch, and the field equations specify which polarizations propagate~\cite{yagi2014}. The complete pulsar terms regulate the resonance at finite distance. Individual EE, PE, EP, and PP terms are evaluated with the common boundary value $\mu+\ii0^+$ (Appendix~\ref{app:mu-gt-1}). For $0<\gamma<\pi$, the discriminant is negative in the interior and vanishes at the endpoints of the band
\begin{equation}
\mathcal{B}_\mu=\Bigl[-\frac{c_\gamma}{\mu}-\frac{s_\gamma}{\mu}\sqrt{\mu^2-1},\;-\frac{c_\gamma}{\mu}+\frac{s_\gamma}{\mu}\sqrt{\mu^2-1}\,\Bigr]\subset[-1,1].
\label{eq:surf-band}
\end{equation}
In the original double integral, $\mathcal{B}_\mu$ is the range of $x$ in which the $\phi$-integration circle crosses the resonance cone $n_v=\nn\cdot\vv=-1/\mu=-v_{\mathrm{ph}}/c$, associated with the surfing or \v{C}erenkov response. The cone is not a node of the complete transfer response. Writing $s=1+\mu n$ gives
\[
 \begin{aligned}
 g_a(s)&=\frac{1-e^{-\ii as}}s\longrightarrow\ii a,\\
 h_a(s)&=\frac{1-e^{\ii as}}s\longrightarrow-\ii a
 \quad(s\to0).
 \end{aligned}
\]
The full transfer factor thus has a removable pole and a finite resonant value. The poles of the separated terms cancel in the complete response when a common prescription is used.

At alignment the resonance peak has height proportional to $a^2$ and width proportional to $1/a$ in $x$. Its integrated area gives the leading term (Appendix~\ref{app:mu-gt-1-large-a}),
\begin{equation}
  \Gamma^A(a,a,0)\;\simeq\;\frac{\pi a\,F^A(-1/\mu)}{2\mu}
  \qquad (\mu>1),
  \label{eq:coll-mu-gt-1}
\end{equation}
where $F^A(-1/\mu)$ denotes the collinear numerator evaluated at $x=-1/\mu$. 

For distinct pulsar directions the resonance cones can intersect transversely. Equation~\eqref{eq:appf-gt1-closed} gives the correction to the real part of the continued Earth term. For related finite-distance resonance analyses see Refs.~\cite{cordes2025,domenech2024}.

The distinction between auto enhancement and correlation between different pulsars is explicit after normalization. For each separate diagonal sector $A\in\{T,V,B,L\}$, define
\begin{align}
 \rho_{uv}^A&\equiv\frac{\Gamma_{uv}^{A,(\mu)}}{\sqrt{\Gamma_{uu}^{A,(\mu)}\Gamma_{vv}^{A,(\mu)}}},\nonumber\\
 \alpha_A(\mu)&\equiv\frac{\pi F^A(-1/\mu)}{2\mu}>0\qquad(\mu>1).
 \label{eq:normalized-correlation-definition}
\end{align}
For equal distances, fixed $0<\gamma<\pi$, fixed $\mu>1$, and $\mu\cos(\gamma/2)\ne1$, Eq.~\eqref{eq:appf-large-a} and Eq.~\eqref{eq:coll-mu-gt-1} give
\begin{equation}
 \rho_{uv}^A(a)=\frac{\Gamma_\infty^A(\gamma,\mu)}{\alpha_A(\mu)\,a}+o(a^{-1}).
 \label{eq:normalized-correlation-large-a}
\end{equation}
Thus the auto responses grow linearly while the normalized correlation at a fixed nondegenerate angle tends to zero. This statement concerns the four independent geometric groups. Coherent scalar combinations can cancel the leading resonance [Eq.~\eqref{eq:blphys-exact-cancellation}] and need not obey this $a^{-1}$ law.

\begin{figure*}[t]
\centering
\includegraphics[width=.323\textwidth]{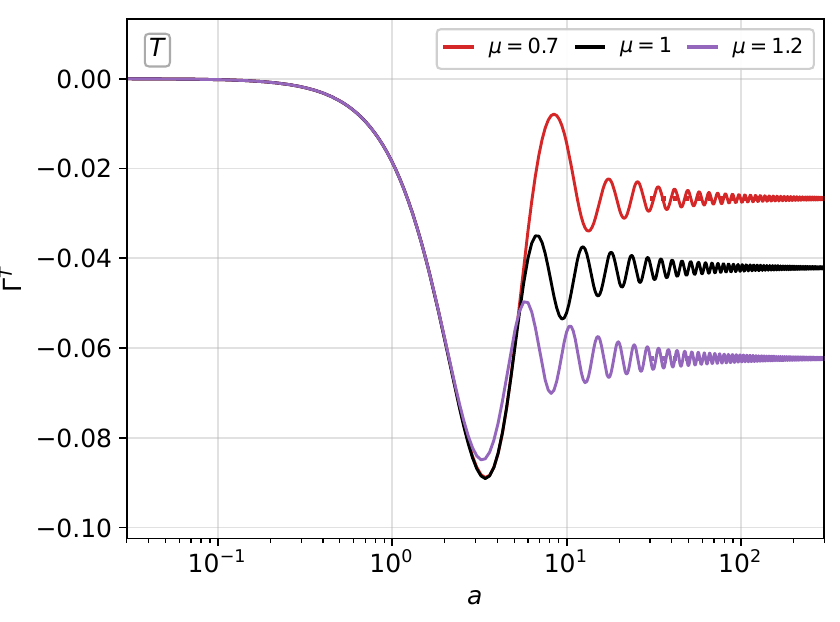}\hfill\includegraphics[width=.323\textwidth]{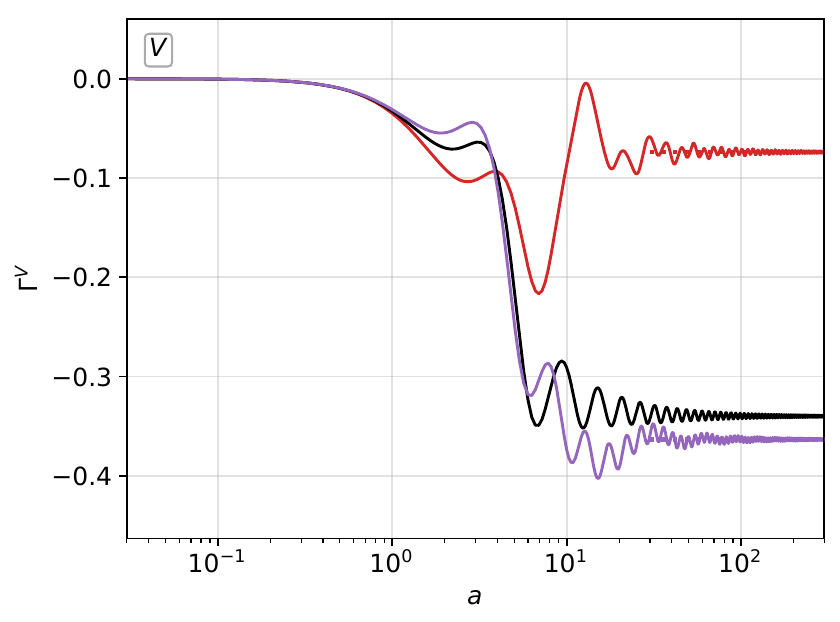}\hfill\includegraphics[width=.323\textwidth]{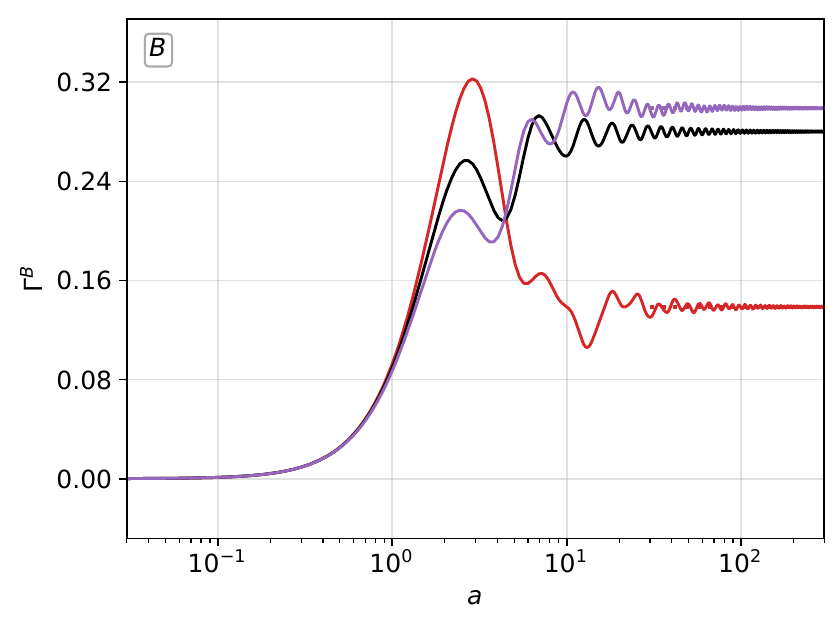}\\[2pt]
\includegraphics[width=.323\textwidth]{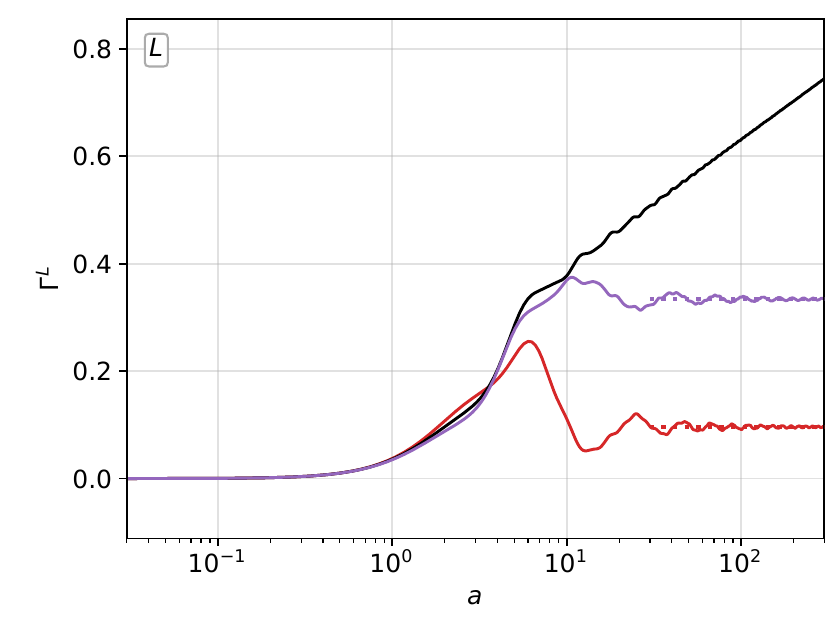}\hfill\includegraphics[width=.323\textwidth]{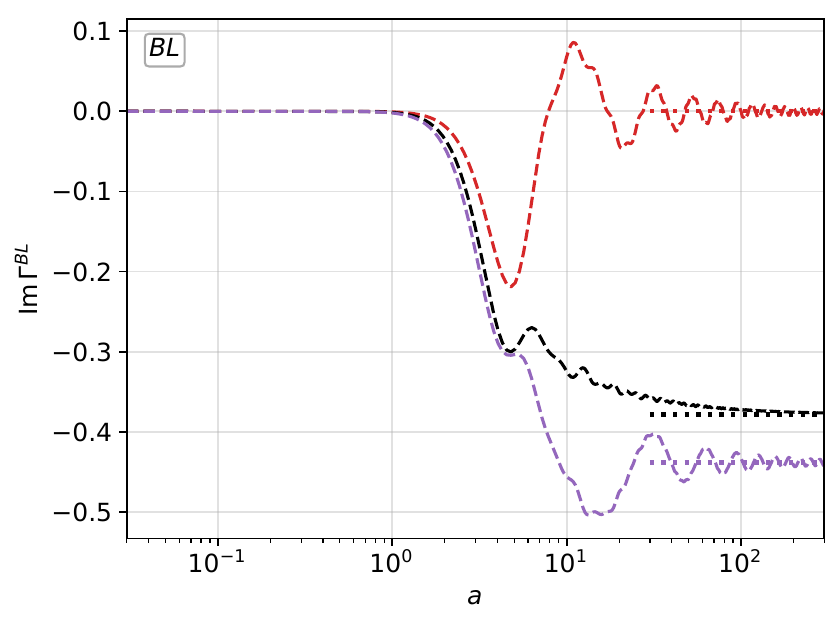}\hfill\includegraphics[width=.323\textwidth]{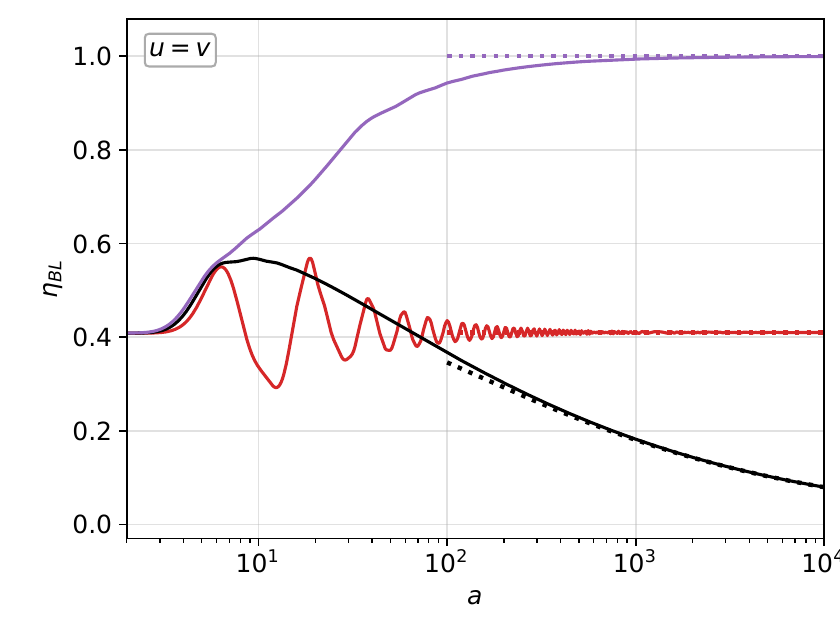}
\caption{Distance dependence at fixed $\mu$ and equal pulsar distances $a_u=a_v=a$. The four diagonal responses and $\operatorname{Im}\Gamma^{BL}=-\operatorname{Im}\Gamma^{LB}$ use $\gamma=1.2$ rad. The last panel shows the same-pulsar overlap $\eta_{BL}$ at $\gamma=0$. Colors label $\mu$ in all panels. Dotted lines give the $\mu=0.7,1.2$ plateaus of the diagonal kernels and the corresponding large-distance references for all three $\mu$ in the two scalar-coherence panels.}
\label{fig:distance-fixed}
\end{figure*}

At the fixed separation $\gamma=1.2$ rad (Fig.~\ref{fig:distance-fixed}), all four diagonal correlations approach finite limits for $\mu=0.7$ and $1.2$. At $\mu=1$, the longitudinal correlation grows logarithmically at this angle [Eq.~\eqref{eq:luminal-L-scaling}] and linearly at exact alignment (Fig.~\ref{fig:branches}).

GW170817/GRB~170817A constrains propagation in its observed band and model~\cite{abbott2017gw170817}; applying it to nanohertz $\mu>1$ requires a dispersion relation connecting the bands. For mode-dependent propagation, the response can be evaluated separately with $\mu_A=ck_A/\omega$, with mode content and amplitudes supplied by the theory~\cite{yagi2014}.

\subsection{Frequency dependence and phase averaging}
\label{ssec:phase-averaging}

On the standard massive branch, a frequency scan at fixed graviton mass changes both $a_{u,v}=2\pi fL_{u,v}/c$ and $\mu(f)=\sqrt{1-(f_g/f)^2}$. At fixed distances and angular separation,
\begin{equation}
\begin{aligned}
\frac{\dd\Gamma^A}{\dd\ln f}
={}&a_u\frac{\partial\Gamma^A}{\partial a_u}
+a_v\frac{\partial\Gamma^A}{\partial a_v}\\
&+\frac{1-\mu^2}{\mu}\frac{\partial\Gamma^A}{\partial\mu}.
\end{aligned}
\label{eq:fixed-mass-frequency-derivative}
\end{equation}
Evenness at fixed finite distances gives $\partial_\mu\Gamma^A=O(\mu)$, so the explicit $1/\mu$ does not produce a geometric threshold divergence. Saturation in $a$ at fixed $\mu$ consequently need not give a frequency-independent plateau at fixed mass. Near the massless limit, the longitudinal crossover $a(1-\mu)\sim1$ of Appendix~\ref{app:nearmassless} becomes $a(1-\mu)\simeq\pi Lf_g^2/(cf)$ for an arm of length $L$. Translating this response scale into a mass sensitivity requires an explicit signal, noise, and pulsar-distance model.

Angular coherence must also be distinguished from averaging over uncertain distances and finite frequency windows. At fixed $f$ and sky direction, set $s_u=1+\mu n_u$ and $\kappa=2\pi f/c$. A Gaussian approximation $L_u\sim\mathcal N(\bar L_u,\sigma_{L_u}^2)$ to a positive-distance prior with $\sigma_{L_u}\ll\bar L_u$ gives
\begin{equation}
 \left\langle e^{-\ii\kappa L_us_u}\right\rangle_L
 =e^{-\ii\kappa\bar L_us_u}
  e^{-\kappa^2\sigma_{L_u}^2s_u^2/2}.
 \label{eq:distance-phase-average}
\end{equation}
Thus the threshold phases can be attenuated by distance uncertainty even when sky averaging preserves them. The PP term requires the joint distance prior; for the same pulsar its phase product is exactly unity and must not be averaged as two independent factors. Conversely, the resonant region $s_u\simeq0$ at $\mu>1$ cannot be discarded by a uniform random-phase assumption.
For $\varphi_u=2\pi fL_u(1+\mu n_u)/c$, on a differentiable, locally invertible dispersion branch with $v_g\ne0$,
\begin{equation}
 \frac{\partial\varphi_u}{\partial f}
 =\frac{2\pi L_u}{c}\left(1+\frac{c n_u}{v_g}\right).
 \label{eq:frequency-phase-gradient}
\end{equation}
The local phase-coherence condition is $\Delta f\,|\partial_f\varphi_u|\ll1$; for PP it applies to $\varphi_v-\varphi_u$. Near threshold, $v_g=c\mu$ makes this condition restrictive, and a window crossing the threshold or appreciable phase curvature requires the full frequency integral. The observation window acts on the complete residual spectrum, including the source weights and $(2\pi f)^{-2}$, rather than on the geometric ORF alone~\cite{qin2021,bernardo2026window}.

\section{Computational efficiency and accuracy}
\label{ssec:speed}

Figure~\ref{fig:speed} compares three evaluations of the six complex kernels at $1-\mu=10^{-6}$, $a_v=1.2a_u$, and $\gamma=1$ rad.

\begin{columnfigure}
\centering
\includegraphics[width=0.94\columnwidth]{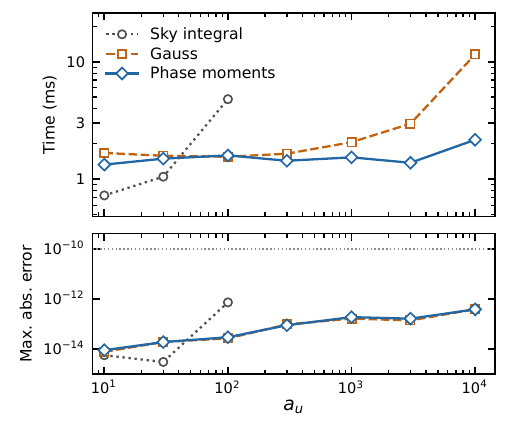}
\caption{Median single-core time for all six kernels (11 runs, top) and maximum absolute error over the six complex values (bottom). The dotted horizontal line marks $10^{-10}$. Binary128 references use direct sky integration for $a_u\le100$ and independently implemented, phase-resolved one-dimensional quadrature for larger $a_u$. Sky timings extend to $a_u=100$.}
\label{fig:speed}
\end{columnfigure}

For each one-dimensional integral we use 18 nodes per panel. Gaussian quadrature resolves the oscillations by subdivision. Alternatively, we interpolate the smooth amplitude on each panel and integrate each Legendre polynomial against the phase analytically. At $a_u=10^4$ the median single-core times in this benchmark were 11.53 and 2.16 ms, respectively. Direct sky integration is fastest at the two smallest distances tested.

Table~\ref{tab:accuracy} compares the original sky integral and $30$--$40$-digit mpmath evaluations. Converged direct integration supplies an independent check; a high-precision transcription of the semi-analytic formulas tests numerical stability. These sample errors are not uniform bounds.

\begin{columntable}
\centering
\caption{Accuracy on the tested samples. For the 128-case sweep, entries are maximal relative deviations from direct integration, covering four modes at $\mu=0.3,0.7,0.9,0.999$ and several distance pairs. The near-luminal longitudinal tests use high-precision mpmath evaluations. The $\mu>1$ rows use direct sky quadrature as the reference, with an absolute residual for the equal-distance imaginary part, which is zero analytically. Appendix~\ref{app:mu-gt-1-num} describes the continuation tests.}
\label{tab:accuracy}
\footnotesize
\setlength{\tabcolsep}{1.5pt}
\renewcommand{\arraystretch}{1.25}
\begin{tabular}{@{}l l r@{}}
\toprule
Test & Sample & Semi-analytic \\
\midrule
$\mu<1$ & 128 cases & $<10^{-13}$ \\
$L,\ \mu=0.999$ & $\gamma=0.2$ & $3\times10^{-11}$ \\
                & $\gamma=0.05$ & $5\times10^{-9}$ \\
$L,\ \mu=0.9999$ & $\gamma=0.05$ & $1\times10^{-7}$ \\
mpmath & same extremes & $10^{-20}$--$10^{-26}$ \\
$\mu>1$  equal & 32 diagonal sets & $10^{-12}$--$10^{-14}$ \\
$\mu>1$  unequal & $a_v/a_u=10$ & $10^{-9}$--$10^{-13}$ \\
$L,\ \mu=1.2$ & $\gamma\simeq\gamma_c$ grid & $6.6\times10^{-10}$ \\
\bottomrule
\end{tabular}
\end{columntable}

Narrow peaks and cancellation reduce float64 accuracy near collinearity, the luminal endpoint, and cone tangency. Such regions require explicit branch and quadrature-convergence checks, and ORF zeros require absolute as well as relative errors.

Appendix~\ref{app:bl-validation} compares the ordered-kernel implementations. At $a=10^3$ and $\mu=1.2,1.5$, the leading collinear approximation~\eqref{eq:coll-mu-gt-1} agrees with the direct integral within $1\%$ for each diagonal polarization.

\section{Conclusion}
\label{sec:conclusion}

For an isotropic stochastic background we obtain finite-distance timing correlations for the tensor, vector, breathing, and longitudinal projections. All six geometric kernels retain the pulsar terms and share the same finite-angle reduction. At both collinear endpoints the full response is analytic, and $\Gamma^B=2\Gamma^T$ holds for unequal as well as equal distances.

The large-distance and aligned limits need not commute. At fixed $0<\mu<1$ and $0<\gamma<\pi$, the pulsar terms decay as both distances increase. For parallel pulsars at equal distances, the coherent pulsar--pulsar term instead doubles the Earth-term plateau. For this aligned, equal-distance configuration, the luminal vector and longitudinal responses grow as $2\ln a$ and $\pi a/4$, respectively. For the same configuration at fixed $\mu>1$, the resonance lies inside the angular integral and all four diagonal responses grow linearly. At fixed nonzero angle away from cone tangency, the equal-distance diagonal cross responses instead have finite limits. At the opposite end of the standard massive branch, $\mu\to0^+$ gives a finite geometric kernel with a common pulsar phase factor. Propagating power below the mass threshold is absent for this dispersion relation.

At luminal propagation, the ordered $BL$ kernel retains a leading logarithm at a right angle, where the $LL$ logarithmic coefficient vanishes. The off-diagonal entries of the scalar spectral matrix therefore carry a distinct angular dependence in the timing correlation. For the conformal scalar on the standard massive branch the two projections cancel the propagation denominator. The same amplitude relation would also remove the interior resonance on a $\mu>1$ branch if realized by a model admitting that branch.

The longitudinal crossover $a(1-\mu)\sim1$ specifies where a finite-distance response departs from luminal growth. At fixed graviton mass both $a$ and $\mu(f)$ change across the observing band. Whether the resulting differences survive the array's angular sampling, distance uncertainties, and timing noise is a separate observational question~\cite{gree2026,zhao2026meerkat}.

\begin{acknowledgments}
This work was supported by the National Natural Science Foundation of China (Grant Nos. 12575072, 12547101 and 125B2102), the Fundamental Research Funds for the Central Universities Project (Grant No. 2024IAIS-ZD009), and the National Key Research and Development Program of China (Grant No. 2021YFC2203004).
\end{acknowledgments}

\section*{Data Availability}
The data that support the findings of this article are not publicly available. The data are available from the authors upon reasonable request.

\appendix
\numberwithin{equation}{section}
\addtolength{\abovedisplayskip}{-3pt}
\addtolength{\belowdisplayskip}{-3pt}
\section{Ordered axial inner integrals and common coefficient tables}
\label{app:ee}

The same reduction applies to the four diagonal numerators of Table~\ref{tab:pol} and to
$F^{BL}(n_u,n_v)=(1-n_u^2)n_v^2/\sqrt2$ and $F^{LB}(n_u,n_v)=F^{BL}(n_v,n_u)$.
Here $A\in\{T,V,B,L,BL,LB\}$ indexes a numerator, not an independent source power.
Keep the factor $1/2$ in the inner integral~\eqref{eq:inner-def}; the ordered scalar rows use $\mathcal N_{BL}=\pi/\sqrt2$.
For axis $i=u,v$, write $x$ for its direction cosine and $y=xc_\gamma+ws_\gamma\cos\phi$, where $w=\sqrt{1-x^2}$, $c_\gamma=\cos\gamma$, and $s_\gamma=\sin\gamma$.
The ordered axial numerators are $F_u^A(x,y)=F^A(x,y)$ and $F_v^A(x,y)=F^A(y,x)$, so
\begin{equation}
\begin{aligned}
J_{EE}^A&=J_{PE}^A=J_u^A,\qquad J_{EP}^A=J_v^A,\\
J_v^A&=J_u^{\bar A},\qquad \overline{BL}=LB,\\
\bar A&=A\qquad(A=T,V,B,L).
\end{aligned}
\label{eq:ordered-inner-axes}
\end{equation}
The EE integral may use either axis, but the ordered PE and EP kernels must not be identified.
The split integrals below are initially evaluated for $0<\mu<1$; Appendix~\ref{app:mu-gt-1} specifies their common continuation.

\begin{lemma}[The standard integral $\mathcal{I}_0$]
\label{thm:app-I0}
For $p>|q|$,
\begin{equation}
\mathcal{I}_0(x)\equiv\int_0^{2\pi}\frac{\dd\phi}{p+q\cos\phi}
=\frac{2\pi}{\sqrt{p^2-q^2}}=\frac{2\pi}{\sqrt{\Delta_\mu(x)}},
\label{eq:app-I0}
\end{equation}
where $p=1+\mu xc_\gamma$, $q=\mu ws_\gamma$, and the discriminant is
\begin{equation}
\Delta_\mu(x)=p^2-q^2=(1+\mu x c_\gamma)^2-\mu^2(1-x^2)s_\gamma^2.
\label{eq:delta-mu}
\end{equation}
\end{lemma}
\begin{proof}
The substitution $z=e^{\ii\phi}$ gives $\mathcal I_0=(2/\ii)\oint\dd z/(qz^2+2pz+q)$. For $q\ne0$, the reciprocal roots have the unique interior pole $z_{\mathrm{in}}=(-p+\sqrt{p^2-q^2})/q$, whose residue gives $\mathcal I_0=4\pi/(2qz_{\mathrm{in}}+2p)$ and hence Eq.~\eqref{eq:app-I0}. The case $q=0$ follows directly or by continuity.
\end{proof}

Each axial numerator is quadratic in $y$,
$F_i^A(x,y)=f_0^{(A,i)}(x)+f_1^{(A,i)}(x)y+f_2^{(A,i)}(x)y^2$.
The common algebraic reductions are
\begin{align}
\frac{n_v}{1+\mu n_v}&=\frac{1}{\mu}\left(1-\frac{1}{1+\mu n_v}\right),\label{eq:app-id-av}\\
\frac{n_v^2}{1+\mu n_v}&=\frac{1}{\mu^2}\left(\mu n_v-1+\frac{1}{1+\mu n_v}\right),\label{eq:app-id-av2}\\
\frac{1-n_v^2}{1+\mu n_v}&=\frac{1}{\mu^2}\left(-\mu n_v+1+\frac{\mu^2-1}{1+\mu n_v}\right).\label{eq:app-id-1mav2}
\end{align}

\begin{proposition}[Unified decomposition of the ordered axial integrals]
\label{thm:appd-decomp}
The decomposition~\eqref{eq:appd-decomp} holds for each axial kernel, with
\begin{equation}
P_{A,i}(x)=\sum_{k=0}^2c_k^{(A,i)}x^k+\frac{c_{-1}^{(A,i)}}{1+\mu x}.
\label{eq:appd-pa}
\end{equation}
Before this partial-fraction expansion, one common quadratic-numerator rule gives
\begin{equation}
\begin{aligned}
P_{A,i}(x)&=\frac{\pi}{1+\mu x}
 \left[\frac{f_1^{(A,i)}}\mu+
       \frac{f_2^{(A,i)}(\mu xc_\gamma-1)}{\mu^2}\right],\\
Q_{A,i}(x)&=\pi\left[f_0^{(A,i)}-\frac{f_1^{(A,i)}}\mu+
                         \frac{f_2^{(A,i)}}{\mu^2}\right].
\end{aligned}
\label{eq:quadratic-inner-rule}
\end{equation}
Table~\ref{tab:PA} lists the rational coefficients. The diagonal kernels have identical $u,v$ rows, for which the axis index is suppressed; the radical numerators are
\begin{align}
Q_{T}(x)&=\frac{\pi}{4\mu^2}\Big[(\mu^2+1)x^2+4\mu x\cos\gamma\nonumber\\
&\qquad\quad+\mu^2(2\cos^2\gamma-1)+1\Big],\label{eq:appd-q-t}\\
Q_{V}(x)&=-\frac{2\pi x(\mu\cos\gamma+x)}{\mu^2},\label{eq:appd-q-v}\\
Q_{B}(x)&=\frac{\pi(1-x^2)(\mu^2-1)}{2\mu^2},\label{eq:appd-q-b}\\
Q_{L}(x)&=\frac{\pi x^2}{\mu^2},\label{eq:appd-q-l}\\
Q_{BL,u}(x)&=\frac{\mathcal N_{BL}(1-x^2)}{\mu^2},\nonumber\\
Q_{BL,v}(x)&=\frac{\mathcal N_{BL}(\mu^2-1)x^2}{\mu^2}.\label{eq:appd-q-bl}
\end{align}
\end{proposition}
\begin{proof}
Factor $1+\mu x$ out of the azimuthal integral and apply
Eqs.~\eqref{eq:app-id-av}--\eqref{eq:app-id-1mav2}, with
$\int_0^{2\pi}y\,\dd\phi=2\pi xc_\gamma$ and Eq.~\eqref{eq:app-I0}.
This gives Eq.~\eqref{eq:quadratic-inner-rule}; polynomial division gives the table.
No polarization-specific contour calculation is required.
\end{proof}
The same set of operations also applies to the PP inner integral of Appendix~\ref{app:pp}. For fixed $-1<x<1$ the breathing kernel tends to $\pi(1-x)(1-xc_\gamma)/2$ as $\mu\to1^-$. This convergence need not be uniform at the integration endpoints.

\begin{table*}[htbp]
\centering
\caption{Coefficients of $P_{A,i}$ in Eq.~\eqref{eq:appd-pa}. The first four rows apply to both axes. The ordered scalar rows use $\mathcal N_{BL}=\pi/\sqrt2$; $LB_u=BL_v$ and $LB_v=BL_u$.}
\label{tab:PA}
\small
\begin{ruledtabular}
\begin{tabular}{ccccc}
Kernel/axis & $c_2$ & $c_1$ & $c_0$ & $c_{-1}$ \\
\colrule
$T$ & $\dfrac{\pi\cos\gamma}{4\mu^2}$ & $-\dfrac{\pi(1+\cos\gamma)}{4\mu^3}$ & $\dfrac{\pi[1+\cos\gamma(1-3\mu^2)]}{4\mu^4}$ & $\dfrac{\pi[(3\mu^2-1)\cos\gamma-1-\mu^2]}{4\mu^4}$ \\[10pt]
$V$ & $-\dfrac{2\pi\cos\gamma}{\mu^2}$ & $\dfrac{2\pi(1+\cos\gamma)}{\mu^3}$ & $-\dfrac{2\pi[1+\cos\gamma(1-\mu^2)]}{\mu^4}$ & $-\dfrac{2\pi[\cos\gamma(\mu^2-1)-1]}{\mu^4}$ \\[10pt]
$B$ & $\dfrac{\pi\cos\gamma}{2\mu^2}$ & $-\dfrac{\pi(1+\cos\gamma)}{2\mu^3}$ & $\dfrac{\pi[1+\cos\gamma(1-\mu^2)]}{2\mu^4}$ & $\dfrac{\pi(1+\cos\gamma)(\mu^2-1)}{2\mu^4}$ \\[10pt]
$L$ & $\dfrac{\pi\cos\gamma}{\mu^2}$ & $-\dfrac{\pi(1+\cos\gamma)}{\mu^3}$ & $\dfrac{\pi(1+\cos\gamma)}{\mu^4}$ & $-\dfrac{\pi(1+\cos\gamma)}{\mu^4}$ \\[10pt]
$BL_u$ & $-\dfrac{\mathcal N_{BL}c_\gamma}{\mu^2}$ & $\dfrac{\mathcal N_{BL}(1+c_\gamma)}{\mu^3}$ & $\dfrac{\mathcal N_{BL}[\mu^2c_\gamma-1-c_\gamma]}{\mu^4}$ & $\dfrac{\mathcal N_{BL}(1+c_\gamma)(1-\mu^2)}{\mu^4}$ \\[10pt]
$BL_v$ & $-\dfrac{\mathcal N_{BL}c_\gamma}{\mu^2}$ & $\dfrac{\mathcal N_{BL}(1+c_\gamma)}{\mu^3}$ & $-\dfrac{\mathcal N_{BL}(1+c_\gamma)}{\mu^4}$ & $\dfrac{\mathcal N_{BL}(1+c_\gamma)}{\mu^4}$ \\
\end{tabular}
\end{ruledtabular}
\end{table*}

The $LB$ radical rows likewise follow by $u\leftrightarrow v$. The equal EE values do not imply pointwise equality of the two ordered axial kernels.

\section{Results for the PP inner integral in the general case}
\label{app:pp}

Choose the $x$--$z$ plane to contain both pulsar directions, with $s_u=\sin\delta_u$, $c_u=\cos\delta_u$ ($s_v,c_v$ analogously) and $\cos\gamma=s_us_v+c_uc_v$. For the full ORF, use the $\ww$ frame. Projecting $\uu,\vv$ along the axis $\ww$ defined in Eq.~\eqref{eq:w-def} gives
\begin{gather}
s_u^{(w)}=\frac{a_v\sin\gamma}{a_w},\quad c_u^{(w)}=\frac{a_u-a_v\cos\gamma}{a_w};\nonumber\\
s_v^{(w)}=\frac{a_u\sin\gamma}{a_w},\quad c_v^{(w)}=\frac{a_u\cos\gamma-a_v}{a_w}.
\label{eq:w-params}
\end{gather}

\begin{proposition}[Unified decomposition of the PP inner integral]
\label{thm:appc-decomp}
For every numerator listed in Appendix~\ref{app:ee}, the PP inner integral admits the unified decomposition
\begin{equation}
\tilde{J}_{PP}^A(x)=P_{\mathrm{PP}}^A(x)+\frac{R_u^A(x)}{\sqrt{\Delta_u(x)}}+\frac{R_v^A(x)}{\sqrt{\Delta_v(x)}},
\label{eq:appc-decomp}
\end{equation}
Here $P_{\mathrm{PP}}^A(x)=\pi\,\Res^A(z=0)$ is the quadratic polynomial in Table~\ref{tab:PPP}. Evaluating the chosen numerator $F^A$ at the two simple poles gives the radical coefficients without an exchange-symmetry assumption:
\begin{equation}
\begin{aligned}
R_u^A(x)&=\frac{\pi s_u}{\mathcal D_x}
 F^A\!\left(-\mu^{-1},n_v(z_u)\right),\\
R_v^A(x)&=-\frac{\pi s_v}{\mathcal D_x}
 F^A\!\left(n_u(z_v),-\mu^{-1}\right).
\end{aligned}
\label{eq:appc-t}
\end{equation}
The two arguments of $F^A$ denote $(n_u,n_v)$, with $\gamma$ held fixed; the pole projections and $\mathcal D_x$ are given in Definition~\ref{def:appb-aux}.
\end{proposition}
\begin{proof}
As in Appendix~\ref{app:ee}, set $z=e^{\ii\phi}$. For generic $ws_us_v\ne0$ and distinct poles, the interior poles are the origin (third order, unless geometric cancellation lowers it) and $z_u,z_v$. At $z_u$, $n_u=-1/\mu$; at $z_v$, $n_v=-1/\mu$. Their simple-pole residues give Eq.~\eqref{eq:appc-t}, while the origin gives Table~\ref{tab:PPP}.
\end{proof}

\begin{table*}[htbp]
\centering
\caption{Polynomial coefficients of $P_{\mathrm{PP}}^A(x)=\sum_k d_k^{(A)}x^k$, with the $\ww$-frame direction parameters. The $LB$ row is obtained from $BL$ by exchanging $u,v$; $\mathcal N_{BL}=\pi/\sqrt2$.}
\label{tab:PPP}
\footnotesize
\begin{ruledtabular}
\begin{tabular}{cccc}
Mode & $d_2$ & $d_1$ & $d_0$ \\
\colrule
$T$ & $\pi\Bigl(\dfrac{c_uc_v}{4\mu^2}-\dfrac{s_us_v}{8\mu^2}\Bigr)$ & $-\dfrac{\pi(c_u+c_v)}{4\mu^3}$ & $\pi\Bigl[\dfrac{s_us_v}{8\mu^2}-\dfrac{\cos\gamma}{\mu^2}+\dfrac{1}{4\mu^4}\Bigl(\dfrac{s_u}{s_v}+1+\dfrac{s_v}{s_u}\Bigr)+\dfrac{1}{4\mu^2}\Bigl(\dfrac{s_u}{s_v}+\dfrac{s_v}{s_u}\Bigr)\Bigr]$ \\[12pt]
$V$ & $-\dfrac{\pi(2c_uc_v-s_us_v)}{\mu^2}$ & $\dfrac{2\pi(c_u+c_v)}{\mu^3}$ & $-\pi\Bigl[\dfrac{s_us_v}{\mu^2}-\dfrac{2\cos\gamma}{\mu^2}+\dfrac{2}{\mu^4}\Bigl(\dfrac{s_u}{s_v}+1+\dfrac{s_v}{s_u}\Bigr)\Bigr]$ \\[12pt]
$B$ & $\pi\Bigl(\dfrac{c_uc_v}{2\mu^2}-\dfrac{s_us_v}{4\mu^2}\Bigr)$ & $-\dfrac{\pi(c_u+c_v)}{2\mu^3}$ & $\pi\Bigl[\dfrac{s_us_v}{4\mu^2}-\dfrac{1}{2\mu^2}\Bigl(\dfrac{s_u}{s_v}+\dfrac{s_v}{s_u}\Bigr)+\dfrac{1}{2\mu^4}\Bigl(\dfrac{s_u}{s_v}+1+\dfrac{s_v}{s_u}\Bigr)\Bigr]$ \\[12pt]
$L$ & $\pi\Bigl(\dfrac{c_uc_v}{\mu^2}-\dfrac{s_us_v}{2\mu^2}\Bigr)$ & $-\dfrac{\pi(c_u+c_v)}{\mu^3}$ & $\pi\Bigl[\dfrac{s_us_v}{2\mu^2}+\dfrac{1}{\mu^4}\Bigl(\dfrac{s_u}{s_v}+1+\dfrac{s_v}{s_u}\Bigr)\Bigr]$ \\[12pt]
$BL$ & $-\dfrac{\mathcal N_{BL}}{\mu^2}\Bigl(c_uc_v-\dfrac{s_us_v}{2}\Bigr)$ & $\dfrac{\mathcal N_{BL}(c_u+c_v)}{\mu^3}$ & $\mathcal N_{BL}\Bigl[\dfrac{s_v}{\mu^2s_u}-\dfrac{s_us_v}{2\mu^2}-\dfrac{1}{\mu^4}\Bigl(\dfrac{s_u}{s_v}+1+\dfrac{s_v}{s_u}\Bigr)\Bigr]$ \\
\end{tabular}
\end{ruledtabular}
\end{table*}

\begin{definition}[Poles and auxiliary quantities]
\label{def:appb-aux}
Set $B_i=1+\mu xc_i$ for $i=u,v$ and $w=\sqrt{1-x^2}$. For $ws_us_v\ne0$ and distinct poles, the two simple poles are
\begin{equation}
z_u=\frac{-B_u+\sqrt{\Delta_u(x)}}{\mu ws_u},\qquad
z_v=\frac{-B_v+\sqrt{\Delta_v(x)}}{\mu ws_v},
\label{eq:appb-poles}
\end{equation}
with the discriminants
\begin{gather}
\Delta_u(x)=(1+\mu xc_u)^2-\mu^2(1-x^2)s_u^2,\nonumber\\
\Delta_v(x)=(1+\mu xc_v)^2-\mu^2(1-x^2)s_v^2,
\label{eq:appb-deltas}
\end{gather}
the direction projections at the poles are
\begin{equation}
n_v(z_u)=-\frac{s_v B_u}{\mu s_u}+xc_v,\qquad
n_u(z_v)=-\frac{s_u B_v}{\mu s_v}+xc_u,
\label{eq:appb-cross}
\end{equation}
and the auxiliary quantity
\begin{equation}
\mathcal{D}_x=s_uB_v-s_vB_u=s_u(1+\mu xc_v)-s_v(1+\mu xc_u).
\label{eq:appb-dx}
\end{equation}
\end{definition}
The pole contributions associated with $R_u^A(x)$ and $R_v^A(x)$ coalesce at $\mathcal D_x=0$, possibly at isolated $x$ even for noncollinear pulsars; in the equal-distance $\ww$ frame, $\mathcal D_x=-\mu x\sin\gamma$. For $0<\mu<1$, their combined radical contribution in Eq.~\eqref{eq:appc-decomp} is smooth: combine the two radical terms before taking the limit or performing outer quadrature, or evaluate the confluent residue directly. Treat $s_u=0$ or $s_v=0$ by continuity or before residue decomposition; Sec.~\ref{ssec:limits} gives the collinear formulas.

For an explicit confluent evaluation, set $t=\cos\phi$ and $C_i=\mu ws_i$, and divide the same numerator as
\[
\begin{aligned}
F^A(t)&=(B_u+C_ut)(B_v+C_vt)(p_2t^2+p_1t+p_0)\\
&\quad+\ell_1t+\ell_0.
\end{aligned}
\]
When $(B_v,C_v)=\lambda(B_u,C_u)$, direct azimuthal integration gives
\begin{equation}
J_{PP}^A(x)=\pi\left[p_0+\frac{p_2}{2}
 +\frac{B_u\ell_0-C_u\ell_1}{\lambda\,\Delta_u^{3/2}}\right].
\label{eq:appc-confluent}
\end{equation}
The branch of $\Delta_u^{3/2}$ is inherited from $1/\sqrt{\Delta_u}$.
Here $t$ is an algebraic variable, distinct from the contour variable $z=e^{\ii\phi}$.
If $s_u=0$ or $s_v=0$, use the reduced polynomial division or continuous endpoint formulas.
If $a_w=0$, $I_{PP}^A=I_{EE}^A$ without defining $\ww$.
The ordered scalar table row also follows directly from
$F^{BL}=(n_v^2-F^L)/\sqrt2$: the $n_v^2$ term contributes only
$\pi s_v/(\mu^2s_u)$ to the PP polynomial, while Eq.~\eqref{eq:appc-t} supplies both residues.

\section{Common outer operators, closed EE terms, and single-layer remainders}
\label{app:elem}

\subsection{Closed-form formulas}

\begin{lemma}[Elementary integrals of the polynomial part]
\label{thm:appd-ek}
For an arbitrary complex parameter $\alpha\in\mathbb{C}$,
\begin{align}
\mathcal{E}_0(\alpha)&\equiv\int_{-1}^{1}e^{\alpha x}\,\dd x=2\,i_0(\alpha),\label{eq:appd-e0}\\
\mathcal{E}_1(\alpha)&\equiv\int_{-1}^{1}x\,e^{\alpha x}\,\dd x=2\,i_1(\alpha),\label{eq:appd-e1}\\
\mathcal{E}_2(\alpha)&\equiv\int_{-1}^{1}x^2e^{\alpha x}\,\dd x=\frac{2}{3}\bigl[i_0(\alpha)+2i_2(\alpha)\bigr],\label{eq:appd-e2}
\end{align}
where $i_n(z)=\sqrt{\pi/(2z)}\,I_{n+1/2}(z)$ are the modified spherical Bessel functions of the first kind ($i_0(z)=\sinh z/z$, $i_1(z)=(z\cosh z-\sinh z)/z^2$, $i_2(z)=[(z^2+3)\sinh z-3z\cosh z]/z^3$).
\end{lemma}
\begin{proof}
Term-by-term direct integration.
\end{proof}

\begin{lemma}[The $\mathcal{S}_1$ and $\mathcal{S}_2$ integrals]
\label{thm:appd-s12}
The $1/(1+\mu x)$-type integral is given by the exponential-integral function $\Ei$:
\begin{equation}
\begin{aligned}
\int_{-1}^{1}\frac{e^{\alpha x}}{1+\mu x}\,\dd x
=\frac{e^{-\alpha/\mu}}{\mu}\biggl[&\Ei\Bigl(\frac{\alpha(1+\mu)}{\mu}\Bigr)\\
&-\Ei\Bigl(\frac{\alpha(1-\mu)}{\mu}\Bigr)\biggr].
\end{aligned}
\label{eq:appd-lem2}
\end{equation}
Denoting the left-hand side by $\mathcal{S}_1(\alpha)$, the $(1+\mu x)^{-2}$-type integral needed in the collinear limit is
\begin{equation}
\begin{aligned}
\mathcal{S}_2(\alpha)&\equiv\int_{-1}^{1}\frac{e^{\alpha x}}{(1+\mu x)^2}\,\dd x\\
&=\frac{1}{\mu}\Bigl[\alpha\,\mathcal{S}_1(\alpha)-\frac{e^{\alpha}}{1+\mu}+\frac{e^{-\alpha}}{1-\mu}\Bigr].
\end{aligned}
\label{eq:appd-s2}
\end{equation}
with $\mathcal{S}_2\to2/(1-\mu^2)$ as $\alpha\to0$.
\end{lemma}
\begin{proof}
Equation~\eqref{eq:appd-lem2} follows from the substitution $u=1+\mu x$, which reduces it to the defining integral of $\Ei$; Eq.~\eqref{eq:appd-s2} follows from integration by parts of $\dd\bigl[e^{\alpha x}/(1+\mu x)\bigr]$.
\end{proof}

The same primitives serve every numerator and axis. Their zero-phase values are
$(\mathcal E_0,\mathcal E_1,\mathcal E_2)(0)=(2,0,2/3)$ and
$\mathcal S_1(0)=\zeta/\mu$, where $\zeta=\Log(1+\mu)-\Log(1-\mu)$.
To keep the two $\Ei$ values on one continuation path, the equivalent entire-function form is
\begin{equation}
\begin{aligned}
\mathcal S_1(\alpha)=\frac{e^{-\alpha/\mu}}\mu
 \biggl[&\zeta+E\!\left(\frac{\alpha(1+\mu)}\mu\right)\\
 &-E\!\left(\frac{\alpha(1-\mu)}\mu\right)\biggr],
\end{aligned}
\label{eq:appd-s1-entire}
\end{equation}
where $E(z)=\sum_{k\ge1}z^k/(k\,k!)$; all branch dependence is carried by $\zeta$.

\begin{proposition}[Closed forms of the analytically tractable parts]
\label{thm:appd-elem}
Set $i_{EE}=i_{PE}=u$ and $i_{EP}=v$. The rational parts are
\begin{align}
I_{EE}^{A,\mathrm{elem}}&=\frac23c_2^{(A,u)}+2c_0^{(A,u)}
 +c_{-1}^{(A,u)}\frac\zeta\mu,\label{eq:appd-i1}\\
I_\chi^{A,\mathrm{elem}}&=\sum_{k=0}^2c_k^{(A,i_\chi)}\mathcal E_k(\alpha_\chi)
 +c_{-1}^{(A,i_\chi)}\mathcal S_1(\alpha_\chi),\nonumber\\
&\hspace{4em}\chi=PE,EP,\label{eq:appd-i2}\\
I_{PP}^{A,\mathrm{elem}}&=\sum_{k=0}^{2}d_k^{(A)}\mathcal E_k(\alpha_{PP}).\label{eq:appd-i4}
\end{align}
The phases are defined in Eq.~\eqref{eq:I-chi}; the coefficients come from Tables~\ref{tab:PA} and~\ref{tab:PPP}.
For diagonal numerators the axis index is redundant. For $BL$ and $LB$, the ordered PE/EP rows are kept distinct.
\end{proposition}
\begin{proof}
Integrate each row's polynomial and simple-pole terms with the same
$\mathcal E_k$ and $\mathcal S_1$. The PP polynomial contains no $\Ei$ term.
Equation~\eqref{eq:epb-sym} uses the transposed numerator for ordered kernels; it is a same-channel shortcut only for exchange-symmetric $F^A$.
\end{proof}

\subsection{Single-layer integral remainders}

The full outer integrals consist of the analytic parts plus one-dimensional numerical remainders:
\begin{align}
I_\chi^{A,\mathrm{int}}&=\int_{-1}^{1}\frac{Q_{A,i_\chi}(x)}{(1+\mu x)\sqrt{\Delta_\mu(x)}}\,e^{\alpha_\chi x}\,\dd x,\nonumber\\
&\qquad \chi=EE,\,PE,\,EP,\quad \alpha_{EE}=0,\label{eq:appd-i1int}\\
I_{PP}^{A,\mathrm{int}}&=\int_{-1}^{1}\Biggl[\frac{R_u^A(x)}{\sqrt{\Delta_u(x)}}+\frac{R_v^A(x)}{\sqrt{\Delta_v(x)}}\Biggr]e^{-\ii\mu a_w x}\,\dd x,\label{eq:appd-i4int}
\end{align}
The appropriate $Q_{A,i_\chi}$ is given by Eqs.~\eqref{eq:appd-q-t}--\eqref{eq:appd-q-bl}; the two $R_i^A$ follow from the single residue rule~\eqref{eq:appc-t}.
Combining the four terms with their Earth/pulsar phase factors gives Eq.~\eqref{eq:orf-int}, with only one outer integration variable. The closed EE evaluation below removes its nonoscillatory radical contribution as well.
For $\mu>1$ we use the continuation in Appendix~\ref{app:mu-gt-1}.

\subsection{Full closed form of the EE remainder}
\label{app:ee-full}

For $0<\mu<1$ and $0<\gamma<\pi$, the EE sub-integral ($\alpha_{EE}=0$) remainder in Eq.~\eqref{eq:appd-i1int} is in fact fully elementary. Use the $u$-axis row and write $Q=Q_{A,u}$. The division $Q(x)/(1+\mu x)=q_1x+q_0+r_{-1}/(1+\mu x)$ decomposes the integral into three elementary families whose definite values on $[-1,1]$ are
\begin{align}
\int_{-1}^{1}\frac{\dd x}{\sqrt{\Delta_\mu}}&=\frac{\zeta}{\mu},\nonumber\\
\int_{-1}^{1}\frac{x\,\dd x}{\sqrt{\Delta_\mu}}&=\frac{c_\gamma}{\mu^2}(2\mu-\zeta),\label{eq:eef-f12}\\
\int_{-1}^{1}\frac{\dd x}{(1+\mu x)\sqrt{\Delta_\mu}}&=-\frac{1}{\mu\sqrt{D_*}}\ln G,
\label{eq:eef-f3}
\end{align}
where $D_*\equiv\Delta_\mu(-1/\mu)=2(1-c_\gamma)-\mu^2s_\gamma^2$,
and $G=g(1)/g(-1)$ with
\begin{equation}
g(x)=\frac{2\sqrt{\Delta_\mu(x)D_*}+2\mu(c_\gamma-1)(x+1/\mu)+2D_*}{x+1/\mu},
\label{eq:eef-g}
\end{equation}
The first integral is independent of $c_\gamma$ because its logarithmic primitive has endpoint factors $\sqrt{\Delta_\mu(\pm1)}\pm\mu+c_\gamma=(1\pm\mu)(1+c_\gamma)$. The EE remainder is thereby given in strict closed form:
\begin{equation}
\boxed{\;
I_{EE}^{A,\mathrm{int}}
=\frac{2q_1c_\gamma}{\mu}
+\Bigl(q_0-\frac{q_1c_\gamma}{\mu}\Bigr)\frac{\zeta}{\mu}
-\frac{r_{-1}}{\mu\sqrt{D_*}}\ln G\;}
\label{eq:ee-full}
\end{equation}
For every diagonal or ordered row, the coefficients follow directly from its quadratic polynomial $Q$:
\begin{equation}
\begin{aligned}
q_1&=\frac{Q''}{2\mu},\qquad
q_0=\frac{Q'(0)}{\mu}-\frac{Q''}{2\mu^2},\\
r_{-1}&=Q(-1/\mu).
\end{aligned}
\label{eq:eef-division-coefficients}
\end{equation}
Here primes are $x$ derivatives, so $Q^{\prime\prime}$ is constant. The $v$-axis row gives the same complete EE integral, although its rational and radical pieces differ.
For the four diagonal modes, Eq.~\eqref{eq:ee-full} agrees with direct angular integration to absolute differences below $3\times10^{-12}$ at four nondegenerate $(\mu,\gamma)$ pairs; this is a sample check. As $\gamma\to0$ it recovers Appendix~\ref{app:coll}. Only PE/EP and PP retain numerical remainders.

The third family can equivalently be written as $2\mathcal K_\mu$, where
\begin{equation}
\begin{aligned}
\mathcal K_\mu&=\frac1{2\sqrt{\mathfrak A_\gamma}\sqrt{\mathfrak B_\gamma}}
 \Log\!\frac{\sqrt{\mathfrak A_\gamma}+\sqrt{\mathfrak B_\gamma}}
               {\sqrt{\mathfrak A_\gamma}-\sqrt{\mathfrak B_\gamma}},\\
\mathfrak A_\gamma&=1-\mu^2\cos^2(\gamma/2),\qquad
\mathfrak B_\gamma=\mu^2\sin^2(\gamma/2).
\end{aligned}
\label{eq:ee-master-continued}
\end{equation}
For the ordered scalar rows, the common coefficient substitution gives
\begin{equation}
\begin{aligned}
I_{EE}^{BL}=I_{EE}^{LB}
 =\frac{\sqrt2\pi}{\mu^4}\biggl[&\frac{2c_\gamma\mu^2}{3}-1-2c_\gamma\\
 &+(1+c_\gamma)(2-\mu^2)\frac\zeta{2\mu}\\
 &+(\mu^2-1)\mathcal K_\mu\biggr].
\end{aligned}
\label{eq:ee-bl-closed}
\end{equation}
For any numerator, collecting all closed contributions gives
\[
\begin{aligned}
C_{EE}^A&=I_{EE}^{A,\mathrm{elem}}+I_{EE}^{A,\mathrm{int}},\\
C_\chi^A&=I_\chi^{A,\mathrm{elem}},\qquad\chi=PE,EP,PP.
\end{aligned}
\]
Only the three PE/EP/PP radical remainders need outer quadrature.

For $\mu>1$, continue all terms with $\mu\to\mu+\ii\epsilon$ and combine them before $\epsilon\downarrow0$.
The second leg is the holomorphic continuation of $[1-e^{\ii a_v(1+\mu n_v)}]/(1+\mu n_v)$; do not replace its $\mu$ by $\mu^*$.
Use the common factorized square-root branches of Appendix~\ref{app:mu-gt-1}, with
$\zeta=\ln[(1+\mu)/(\mu-1)]+\ii\pi$.
The continued EE function $\mathcal K_\mu$ alone is not the complete large-distance response; the latter also requires the distributional terms in Appendix~\ref{app:mu-gt-1-large-a}.
At $\mathfrak A_\gamma=0$, individual EE pieces may diverge although the finite-distance response remains entire; only the combined boundary value is meaningful.
Small $\mu$, near-collinearity, $\mu$ near unity, and large phases require removable limits, stable series, or higher precision when cancellation is severe.

For the additional ordered scalar rows, 60 fixed-seed real or complex $\mu$ samples give maximum absolute differences
$(8.29\times10^{-14},9.71\times10^{-14},1.67\times10^{-12})$
from direct azimuthal integration for the $u$, $v$, and PP kernels.
Six EE sky-integral checks give $8.13\times10^{-13}$; the twelve full-response checks in Appendix~\ref{app:bl-validation} have a two-grid remainder difference of $6.82\times10^{-12}$.
The samples cover $\mu<1$, $\mu=0$, zero phases, and both $\mu>1$ resonance geometries at fixed nonzero complex offsets.
Those complex samples test holomorphic continuation, not zero-offset extrapolation; the errors are sample checks, not global bounds.

\subsection{Symmetry, moments, and spectral consistency}
\label{app:blphys-derivation}
The common sky integral gives
$(\Gamma_{uv}^{PQ})^*=\Gamma_{vu}^{QP}$.
For an isotropic sky and equal distances, exchanging the two lines of sight therefore gives
$\Gamma^{LB}=(\Gamma^{BL})^*$; an individual ordered kernel need not be real.
At $\gamma=0,\pi$, the numerator difference
$\xi_B(x)\xi_L(y)-\xi_L(x)\xi_B(y)=\sqrt2(y^2-x^2)$ vanishes.
Thus, for a common $\mu$, the ordered kernels coincide at arbitrary distances and the $C_I$ contribution cancels.
This result uses the common wave vector required for scalar cross power in a homogeneous background.

For arbitrary fixed $\mu$ and $a_u,a_v=O(\epsilon)$, the quadratic and cubic terms equal those of Eq.~\eqref{blone:small-leading}: the terms linear in either sky projection vanish by parity. The error at this order is $O(\epsilon^4)$.
At equal distances, the cubic imaginary term is odd under $\hat n\to-\hat n$.
The fifth-order contribution to the imaginary part of the transfer product has even part
$a^5\mu^2(x^2-y^2)/24$; inserting
$\langle(1-x^2)y^2(x^2-y^2)\rangle_{S^2}=-2(1-c_\gamma^2)/15$
and the response factor $\sqrt2/4$ gives
$\operatorname{Im}\Gamma^{BL,(\mu)}=-\sqrt2\mu^2a^5(1-c_\gamma^2)/720+O(a^7)$.
Reversing both phases conjugates the kernel, so the imaginary part contains only odd powers.

For the spectral conventions of Sec.~\ref{ssec:crosscorr}, positivity can be checked without a separate integration algorithm.
For $S_h^{BB}>0$, define
$\mathcal R_u=R_u^B+(C_{BL}^*/S_h^{BB})R_u^L$ and
$S_{h,\eta}=S_h^{LL}-|C_{BL}|^2/S_h^{BB}\ge0$.
The Schur decomposition is
\begin{equation}
 S_{z,uv}^{\rm scalar}=\frac1{4\pi}\int
 \left[S_h^{BB}\mathcal R_u\mathcal R_v^*
       +S_{h,\eta}R_u^LR_v^{L*}\right]d\Omega .
 \label{eq:blphys-schur}
\end{equation}
The scalar autospectrum of any linear combination of pulsars is a sum of nonnegative squared norms. Adding the independent tensor and vector covariances preserves positive semidefiniteness.
If $S_h^{BB}=0$, positivity forces $C_{BL}=0$.
The same sky inner product gives the response Cauchy--Schwarz bound.
For one pulsar, $\Gamma_{uu}^{BL}\ge0$ because $\xi_B(x)\xi_L(x)|g_{a_u}(1+\mu x)|^2\ge0$.
Combining this bound with $2\sqrt{XY}\le X+Y$ proves the autospectral interference bound in the main text.
It can be saturated for complete real coherence and equal diagonal spectral contributions; it does not give the same ratio bound for distinct-pulsar cross spectra.

\subsection{Finite-distance checks of the ordered scalar kernels}
\label{app:bl-validation}
Benchmarks against direct sky integration give maximum absolute differences of $4.78\times10^{-13}$ for 112 points of the $\mu=1$ closed form (endpoints, unequal distances, and phases up to 300); $3.22\times10^{-11}$ for 28 points of the general one-dimensional representation; $5.10\times10^{-11}$ for four separate $\mu>1$ real-axis extrapolations; and $3.06\times10^{-12}$ for 12 end-to-end checks of Eq.~\eqref{eq:orf-split}. The last set tests the closed-plus-radical implementation only at fixed nonzero complex offsets when $\mu>1$. The four real-axis extrapolations test the original one-dimensional representation and do not establish zero-offset convergence of the closed-plus-radical implementation. These sample errors are neither global bounds nor PTA data-inference results. At eight finite-parameter configurations including degenerate limits, the master-integral and compressed forms agree to $8.4\times10^{-60}$ at 70-digit working precision; their maximum difference from independent sky integration is $1.48\times10^{-16}$. Coefficient and physical-identity checks appear in Appendices~\ref{app:ee}--\ref{app:elem} and~\ref{app:blphys-derivation}.

\section{Finite-distance closed forms, endpoints, and propagation threshold}
\label{app:coll}

This appendix collects the common endpoint masters, the additional finite-distance closure at $\mu=1$, and uniform moment expansions. In the endpoint formulas, $\sigma=+1$ and $-1$ denote collinear and anti-collinear directions, and $\zeta\equiv\ln[(1+\mu)/(1-\mu)]$. The split expressions are initially understood for $0<\mu<1$; the complete response has the continuation of Appendix~\ref{app:mu-gt-1}.

\subsection{Common endpoint master functions}

\begin{proposition}[Closed forms of the collinear and anti-collinear limits]
\label{thm:coll-closed}
The kernel integral $I_\sigma^A$ [Eq.~\eqref{eq:Isig-def}] can be evaluated in strict closed form. For the EE limit values $I_{EE}^A=I_\sigma^A(0)$: in the collinear case ($\sigma=+1$) the $T$ mode is given in the main text [Eq.~\eqref{eq:I1-coll-t}], and the $V,L$ modes are
\begin{align}
I_{EE}^{V}&=\frac{4\pi\left[2\mu^3-12\mu+3(2-\mu^2)\,\zeta\right]}{3\mu^5},\label{eq:I1-coll-v}\\
I_{EE}^{L}&=\frac{2\pi\left[\mu^5+8\mu^3-12\mu+6(1-\mu^2)\,\zeta\right]}{3\mu^5(\mu^2-1)},\label{eq:I1-coll-l}
\end{align}
and in the anti-collinear case ($\sigma=-1$),
\begin{align}
I_{EE}^{T}&=\frac{\pi\left[10\mu^3-6\mu+3(1-\mu^2)^2\,\zeta\right]}{12\mu^5},\label{eq:I1-anti-t}\\
I_{EE}^{V}&=\frac{2\pi\left[-4\mu^3+6\mu-3(1-\mu^2)\,\zeta\right]}{3\mu^5},\label{eq:I1-anti-v}\\
I_{EE}^{L}&=\frac{\pi\left[-2\mu^3-6\mu+3\zeta\right]}{3\mu^5}.\label{eq:I1-anti-l}
\end{align}
The $B$ mode at both endpoints is fixed by
\begin{equation}
I_{EE}^{B}=2I_{EE}^{T}\qquad(\sigma=\pm1).
\label{eq:I1-coll-bt}
\end{equation}
The ordered scalar kernels obey an analogous proportionality at both strict endpoints,
\begin{equation}
\begin{gathered}
 F^{BL}(x^2)=F^{LB}(x^2)=\frac{x^2(1-x^2)}{\sqrt2}
 =\frac{F^V(x^2)}{2\sqrt2},\\
 \Gamma^{BL,(\mu)}=\Gamma^{LB,(\mu)}
 =\frac{\Gamma^{V,(\mu)}}{2\sqrt2},\qquad \gamma=0,\pi .
\end{gathered}
\label{eq:ordered-endpoint-scaling}
\end{equation}
This holds for arbitrary arm phases and every real $\mu$, with continuous complete-response limits at removable poles. Hence their endpoint sub-integrals and coefficients are those of $V$ divided by $2\sqrt2$.
\end{proposition}
\begin{proof}
Polynomial division of $\pi F^A/D_\sigma$ leaves two simple poles for $\sigma=-1$, and one double pole for $\sigma=+1$. Their integrals are $\mathcal S_1(\alpha)$ and $\mathcal S_2(\alpha)$ from Appendix~\ref{app:elem}; evaluating at $\alpha=0$ gives the displayed values. The numerator identities fix $B$, $BL$, and $LB$.
\end{proof}

\begin{proposition}[Unification of the collinear master function and sub-integrals]
\label{thm:coll-k}
Define the collinear master function $K^A(b)\equiv e^{-\ii b}I_+^A(-\ii b\mu)$. From the polynomial division
\begin{equation}
\frac{\pi F^A(x^2)}{(1+\mu x)^2}=q_2^{(A)}x^2+q_1^{(A)}x+q_0^{(A)}+\frac{u^{(A)}}{1+\mu x}+\frac{w^{(A)}}{(1+\mu x)^2},
\label{eq:coll-div}
\end{equation}
(the coefficients are listed in Table~\ref{tab:coll}; the $B$-mode coefficients are exactly twice the $T$-mode ones, reflecting $F^B=2F^T$ in the collinear direction) one obtains the explicit expansion ($\alpha=-\ii b\mu$)
\begin{align}
K^A(b)=e^{-\ii b}\Bigl[&q_2^{(A)}\mathcal{E}_2(\alpha)+q_1^{(A)}\mathcal{E}_1(\alpha)+q_0^{(A)}\mathcal{E}_0(\alpha)\nonumber\\
&+u^{(A)}\mathcal{S}_1(\alpha)+w^{(A)}\mathcal{S}_2(\alpha)\Bigr],
\label{eq:coll-k}
\end{align}
where $\mathcal{E}_k$ and $\mathcal{S}_{1,2}$ are the closed forms of Lemmas~\ref{thm:appd-ek} and~\ref{thm:appd-s12}. Their phase-weighted combination gives the master formula~\eqref{eq:coll-master}.
\end{proposition}
\begin{proof}
Integrating Eq.~\eqref{eq:coll-div} gives Eq.~\eqref{eq:coll-k}. At $\gamma=0$, $a_w=|a_u-a_v|$ and $\ww=\mathrm{sgn}(a_u-a_v)\uu$; reversing $x$ when needed gives the PP argument $a_u-a_v$ in Eq.~\eqref{eq:coll-master}. Its continuous equal-arm limit is $I_{PP}^A=K^A(0)=I_{EE}^A$.
\end{proof}

\begin{table*}[t]
\centering
\caption{Coefficients of the collinear polynomial division~\eqref{eq:coll-div} (the $B$-mode coefficients are twice the $T$-mode ones).}
\label{tab:coll}
\small
\begin{ruledtabular}
\begin{tabular}{cccccc}
Mode & $q_2$ & $q_1$ & $q_0$ & $u$ & $w$ \\
$T$ & $\dfrac{\pi}{4\mu^2}$ & $-\dfrac{\pi}{2\mu^3}$ & $\dfrac{\pi(3-2\mu^2)}{4\mu^4}$ & $-\dfrac{\pi(1-\mu^2)}{\mu^4}$ & $\dfrac{\pi(1-\mu^2)^2}{4\mu^4}$ \\[10pt]
$V$ & $-\dfrac{2\pi}{\mu^2}$ & $\dfrac{4\pi}{\mu^3}$ & $-\dfrac{2\pi(3-\mu^2)}{\mu^4}$ & $\dfrac{4\pi(2-\mu^2)}{\mu^4}$ & $-\dfrac{2\pi(1-\mu^2)}{\mu^4}$ \\[10pt]
$L$ & $\dfrac{\pi}{\mu^2}$ & $-\dfrac{2\pi}{\mu^3}$ & $\dfrac{3\pi}{\mu^4}$ & $-\dfrac{4\pi}{\mu^4}$ & $\dfrac{\pi}{\mu^4}$ \\[10pt]
$BL,LB$ & $-\dfrac{\pi}{\sqrt2\mu^2}$ & $\dfrac{\sqrt2\pi}{\mu^3}$ & $-\dfrac{\pi(3-\mu^2)}{\sqrt2\mu^4}$ & $\dfrac{\sqrt2\pi(2-\mu^2)}{\mu^4}$ & $-\dfrac{\pi(1-\mu^2)}{\sqrt2\mu^4}$ \\
\end{tabular}
\end{ruledtabular}
\end{table*}

\paragraph*{Near-equal-arm expansion.}Set $a_u=a+\delta/2$, $a_v=a-\delta/2$. Exchange symmetry $a_u\leftrightarrow a_v$ makes the endpoint real and imaginary parts even and odd in $\delta$, respectively. For $\sigma=+1$,
\begin{align}
\mathrm{Re}\,\Gamma^A&=\Gamma_{\mathrm{eq}}^A(a)+\frac{\delta^2}{16\pi}\bigl[2E^{\prime\prime A}(0)-E^{\prime\prime A}(a)\bigr]+O(\delta^4),\label{eq:coll-expand-re}\\
\mathrm{Im}\,\Gamma^A&=\frac{\delta}{4\pi}\bigl[O^{\prime A}(0)-O^{\prime A}(a)\bigr]+O(\delta^3),\label{eq:coll-expand-im}
\end{align}
At $\delta=0$, $E^{\prime\prime A}(0)=-\pi\int_{-1}^{1}F^A(x^2)\,\dd x$ is independent of $\mu$ ($-4\pi/15$, $-8\pi/15$, $-8\pi/15$, $-2\pi/5$ for the four modes), and $O^{\prime A}(0)=-M^A$. The $BL,LB$ values follow by the same $1/(2\sqrt2)$ scaling of $V$. Equation~\eqref{eq:coll-mcoef} expresses $M^A$ through rational functions of $\mu$ and $\zeta$, with $M^B=2M^T$ and $M^T(\mu\to1)=\pi/3$. For $\sigma=-1$,
\begin{align}
\left.\frac{\partial\,\mathrm{Im}\,\Gamma^A}{\partial\delta}\right|_{\delta=0}&=\frac{1}{4\pi}\Bigl[\cos a\;C^A(a)-\mu\sin a\;S^A(a)\nonumber\\
&\quad-D^A(a)\Bigr],\qquad S^A(b)\equiv-\ii\,I_-^{A\prime}(\ii b\mu),
\label{eq:slope-anti}
\end{align}
where $I_-^{A\prime}$ denotes the derivative of $I_-^A$ with respect to its argument; $S^A$ is real and $S^A(0)=0$. The small-$a$ slopes of the imaginary part at the two endpoints are identical,
\begin{equation}
\mathrm{Im}\,\Gamma^A\simeq-\frac{a^2\delta}{8}\int_{-1}^{1}F^A(x^2)\,\dd x,
\label{eq:im-small-a}
\end{equation}
with a $\mu$-independent leading coefficient at fixed $\mu$. For large $a$ and fixed $0<\mu<1$, the $\sigma=+1$ slope tends to $-M^A/(4\pi)$ because $O^{\prime A}(a)\to0$; the $\sigma=-1$ slope decays with oscillations. From $M^A=\pi\int_{-1}^1 F^A(x^2)/(1+\mu x)\,\dd x$, the vector numerator gives $M^V\to2\pi\int_{-1}^1 x^2(1-x)\,\dd x=4\pi/3$. The longitudinal numerator tends to unity at $x=-1$, so $M^L$ grows as $\pi\ln[1/(1-\mu)]+O(1)$. At finite $a$, $O^{\prime A}(0)-O^{\prime A}(a)$ remains finite as $\mu\to1$.

\begin{proposition}[The imaginary-part linear coefficient]
\label{thm:coll-mcoef}
The coefficient $O^{\prime A}(0)=-M^A$ in Eqs.~\eqref{eq:coll-expand-re}--\eqref{eq:coll-expand-im} is
\begin{align}
M^A=I_{EE}^A+\mu\Bigl[&\frac{2}{3}q_1^{(A)}+u^{(A)}\Bigl(\frac{2}{\mu}-\frac{\zeta}{\mu^2}\Bigr)\nonumber\\
&+w^{(A)}\Bigl(\frac{\zeta}{\mu^2}-\frac{2}{\mu(1-\mu^2)}\Bigr)\Bigr],
\label{eq:coll-mcoef}
\end{align}
where $I_{EE}^A$ takes the collinear-limit values [Eqs.~\eqref{eq:I1-coll-t} and~\eqref{eq:I1-coll-v}--\eqref{eq:I1-coll-l}] and $q_1^{(A)}$, $u^{(A)}$, $w^{(A)}$ are taken from Table~\ref{tab:coll}.
\end{proposition}
\begin{proof}
Differentiate Eq.~\eqref{eq:coll-k} with respect to $b$ and set $b=0$, using the closed forms of the derivatives of $\mathcal{E}_k$ and $\mathcal{S}_{1,2}$ at the origin.
\end{proof}

For $0<\mu<1$, $K^A(-b)=K^{A*}(b)$ and the evenness of $I_-^A$ establish the reality properties used above. Expanding the complete phase factors cancels $D_\sigma$ at leading small $a$, both for the equal-arm response and for Eq.~\eqref{eq:im-small-a}; this proves their $\mu$-independent leading coefficients.

\subsection{Luminal finite-distance closure}
\label{sec:blone-derivation}
At $\mu=1$ and $0<\gamma<\pi$, put $w_1=a_v-a_uc_\gamma$, $h=e^{-\ii a_u(1-c_\gamma)}$, and use the separation $a_w$ of Eq.~\eqref{eq:w-def}. The finite-distance result involves the entire combination $E(z)=\Ei(z)-\gamma_E-\Log z$,
\begin{equation}
 E(z)=\sum_{k=1}^{\infty}\frac{z^k}{k\,k!},\qquad E(0)=0.
 \label{blone:result-entire}
\end{equation}
The ordered response is
\begin{equation}
 \boxed{\Gamma^{BL,(1)}=\frac{S+2R}{4\sqrt2}},\label{blone:result-compressed}
\end{equation}
with $R$ in Eq.~\eqref{blone:elementary} and
\begin{equation}
\begin{aligned}
 S=(1+c_\gamma)\Bigl\{&h\bigl[E(\ii(w_1+a_w))\\
 &+E(\ii(w_1-a_w))\\
 &-E(\ii a_u(1-c_\gamma))\\
 &-E(-\ii a_u(1+c_\gamma))\bigr]\\
 &-E(2\ii a_v)\Bigr\}.
\end{aligned}
\label{blone:result-five-e}
\end{equation}

The ordered scalar numerator uses the same division and plane-wave moments as the diagonal kernels. At $\mu=1$, the cancellation of one denominator gives
\begin{equation}
 \frac{F^{BL}}{(1+n_u)(1+n_v)}
 =\frac{1-n_u}{\sqrt2}\left(n_v-1+\frac1{1+n_v}\right).
\end{equation}
Only the remaining single-pole primitive is needed. With $\langle f\rangle=(4\pi)^{-1}\int f\,\dd\Omega$ and the entire function $E$ of Eq.~\eqref{blone:result-entire}, it is
\begin{equation}
\begin{aligned}
 H(w,R)&=E(\mathrm{i}(w+R))+E(\mathrm{i}(w-R)),\\
 M(\boldsymbol q,a_v)&=\left\langle e^{\mathrm{i}\boldsymbol q\cdot\hat{\boldsymbol n}}
 \frac{1-e^{\mathrm{i}a_v(1+n_v)}}{1+n_v}\right\rangle\\
 &=-\frac12e^{-\mathrm{i}z}\bigl[H(z+a_v,|\boldsymbol q+a_v\hat{\boldsymbol v}|)\\
 &\hspace{25mm}-H(z,|\boldsymbol q|)\bigr],\qquad z=\boldsymbol q\cdot\hat{\boldsymbol v}.
\end{aligned}
\label{blone:master}
\end{equation}
Indeed, $(1-e^{\mathrm{i}a_vs})/s=-\mathrm{i}\int_0^{a_v}e^{\mathrm{i}ts}\dd t$ reduces the sky average to $j_0$. The needed exponential integrals have arguments $\mathrm{i}(w\pm\sqrt{w^2+\rho^2})$, where $\rho^2=|\boldsymbol q|^2-z^2$. The antiderivative contains one half of their sum multiplied by $1/\mathrm{i}$. Their logarithmic terms cancel between endpoints because $(w+\sqrt{w^2+\rho^2})(w-\sqrt{w^2+\rho^2})=-\rho^2$, yielding Eq.~\eqref{blone:master}. At $\rho=0$, $H(w,|w|)=E(2\mathrm{i}w)$ by entire continuation.

Polynomial factors follow by differentiating $j_0(|\boldsymbol q|)$; the single-pole numerator $1-n_u$ is generated by $(1+\mathrm{i}\hat{\boldsymbol u}\cdot\nabla_{\boldsymbol q})M$. Combining the four phases gives Eqs.~\eqref{blone:result-compressed}--\eqref{blone:result-five-e}. To state the elementary remainder compactly, define
\begin{equation}
 \begin{aligned}
 \mathscr J_j(r)&=\frac{j_j(r)}{r^j},\qquad j=0,1,2,\\
 &=\sum_{k=0}^{\infty}\frac{(-1)^k r^{2k}}{2^k k!(2j+2k+1)!!}.
\end{aligned}
 \label{blone:radial-series}
\end{equation}
Thus $\mathscr J_0(0)=1$, $\mathscr J_1(0)=1/3$, and $\mathscr J_2(0)=1/15$. With $w_0=-a_uc_\gamma$, $w_1=a_v-a_uc_\gamma$, and $a_w$ as in Eq.~\eqref{eq:w-def}, the full remainder is
\begin{equation}
\begin{aligned}
 R={}&-\left(1+\frac{4c_\gamma}{3}\right)\\
 &+e^{-\mathrm{i}a_u}\Bigl[\left(1+c_\gamma+\frac{\mathrm{i}}{a_u}\right)\mathscr J_0(a_u)\\
 &\hspace{15mm}+c_\gamma(\mathrm{i}a_u-2)\mathscr J_1(a_u)\Bigr]\\
 &+e^{\mathrm{i}a_v}\Bigl[(1+2c_\gamma)\mathscr J_0(a_v)\\
 &\hspace{15mm}+\{-2c_\gamma-\mathrm{i}a_v(1+c_\gamma)\}\mathscr J_1(a_v)\Bigr]\\
 &+e^{\mathrm{i}(a_v-a_u)}\Biggl[-\left(1+\frac{a_v}{a_u}+\frac{\mathrm{i}}{a_u}\right)\mathscr J_0(a_w)\\
 &\hspace{15mm}+\left\{\frac{\mathrm{i}(a_u+a_v)w_1}{a_u}-c_\gamma\right\}\mathscr J_1(a_w)\\
 &\hspace{15mm}+(a_vc_\gamma-a_u)w_1\mathscr J_2(a_w)\Biggr].
\end{aligned}
\label{blone:elementary}
\end{equation}
No quadrature remains. At $a_u=0$ or $a_v=0$ the response is exactly zero; near a zero phase use the common moment series below instead of subtracting the $1/a_u$ terms. For nonzero phases, $a_w=0$ means $a_u=a_v$, $c_\gamma=1$; Eq.~\eqref{blone:radial-series} and $H(0,0)=0$ remove this degeneracy directly.

For fixed $0<\gamma<\pi$ and a fixed positive distance ratio, $E(\ii s)=-\gamma_E-\ln|s|+\ii\pi\operatorname{sgn}(s)/2+o(1)$ as $|s|\to\infty$. In Eq.~\eqref{blone:master} the two logarithms in each $H$ sum to the logarithm of the same absolute product. Their difference tends to zero. Inserting the remaining terms of Eqs.~\eqref{blone:result-five-e} and~\eqref{blone:elementary} gives Eq.~\eqref{blgen:massless-large-a}.

For strict parallel directions the common endpoint master has the following entire form, which avoids cancellation of separate divergent $\mu\to1$ terms:
\begin{equation}
\begin{aligned}
 &G_+(z)=2E(z)\\
 &\quad+\frac{16+16z+10z^2-e^z(16+2z^2)}{z^3},\\
 &G_+(0)=-\frac{14}{3},\\
 &\Gamma^{BL,(1)}(a_u,a_v,0)\\
 &\quad=\frac1{4\sqrt2}\bigl[G_+(0)-G_+(-2\mathrm{i}a_u)\\
 &\qquad-G_+(2\mathrm{i}a_v)+G_+(2\mathrm{i}(a_v-a_u))\bigr].
\end{aligned}
\label{eq:bl-parallel-entire}
\end{equation}
Near $z=0$ use
\begin{equation}
\begin{aligned}
 G_+(z)={}&-\frac{14}{3}\\
 &+\sum_{k=1}^{\infty}\left[\frac2k-\frac{10}{k+1}+\frac{16}{k+2}-\frac8{k+3}\right]
 \frac{z^k}{k!}.
\end{aligned}
\end{equation}
For equal distances, the large-$a$ expansion of Eq.~\eqref{eq:bl-parallel-entire} gives
\begin{equation}
 \begin{aligned}
 \Gamma^{BL,(1)}(a_u,a_u,0)
 &=\frac1{\sqrt2}\left[\ln(2a_u)+\gamma_E-\frac73\right]\\
 &\quad+o(1),
 \end{aligned}
 \label{blone:coherent-large}
\end{equation}
whose logarithmic coefficient is twice the $c_\gamma\to1$ value of the fixed-angle result. For $c_\gamma=1$ with $a_u,a_v,|a_v-a_u|\to\infty$ and a positive limiting ratio different from one,
\begin{equation}
\begin{aligned}
 \Gamma^{BL,(1)}=\frac1{2\sqrt2}\Biggl[&\ln\frac{2a_ua_v}{|a_v-a_u|}+\gamma_E-\frac73\\
 &+\frac{\ii\pi}{2}\operatorname{sgn}(a_v-a_u)\Biggr]+o(1).
\end{aligned}
\end{equation}

At the antiparallel endpoint the master reduces to
\begin{equation}
\begin{aligned}
 \Gamma^{BL,(1)}(a_u,a_v,\pi)=\frac1{2\sqrt2}\Bigl[&\frac13-e^{-\ii a_u}K(a_u)\\
 &-e^{\ii a_v}K(a_v)\\
 &+e^{\ii(a_v-a_u)}K(a_u+a_v)\Bigr].
\end{aligned}
 \label{blone:result-antiparallel}
\end{equation}
Here $K(t)=\mathscr J_0(t)-2\mathscr J_1(t)$ and $K(0)=1/3$. Exchange gives $LB$ by Eq.~\eqref{blgen:hermitian}.

\subsection{Common moments and finite-parameter limits}

Writing $\phi_1(z)=(e^z-1)/z$, $\phi_1(0)=1$, cancels both denominators in the complete response. For every polynomial numerator $A\in\{T,V,B,L,BL,LB\}$,
\begin{equation}
\begin{aligned}
 \Gamma^{A,(\mu)}=\frac{a_ua_v}{2}
 \sum_{m,n\ge0}&\frac{(-\mathrm{i}a_u)^m(\mathrm{i}a_v)^n}{(m+1)!(n+1)!}\\
 &\times\left\langle F^A(1+\mu n_u)^m(1+\mu n_v)^n\right\rangle .
\end{aligned}
\label{blone:joint-series}
\end{equation}
All coefficients are finite sums of common spherical moments. They vanish for odd $p+q$; for $p+q=2N$,
\begin{equation}
\begin{aligned}
 \langle n_u^p n_v^q\rangle={}&\frac1{(2N+1)!!}
 \sum_{\substack{0\le k\le\min(p,q)\\p-k,\,q-k\ {\mathrm{even}}}}
 \binom pk\binom qk k!\\
 &\times(p-k-1)!!(q-k-1)!!c_\gamma^k,
\end{aligned}
\label{blone:spherical-moments}
\end{equation}
with $(-1)!!=1$. This follows by pairing indices in the isotropic rank-$2N$ sphere tensor. Equation~\eqref{blone:joint-series} converges absolutely and uniformly for bounded $a_u,a_v,\mu$ and $c_\gamma\in[-1,1]$. For real $\mu$, nonnegative $a_u,a_v$, and the rectangular truncation $m\le M,n\le N$, the bound $|\phi_1(\mathrm{i}t)|\le1$ for real $t$ gives
\begin{equation}
\begin{aligned}
 |\Delta\Gamma^{A,(\mu)}|&\le\frac{a_ua_v B_A}{2}
 \bigl[\mathcal R_M(ka_u)+e^{ka_u}\mathcal R_N(ka_v)\bigr],\\
 \mathcal R_M(t)&=\frac{t^{M+1}e^t}{(M+2)!},\qquad k=1+|\mu|.
\end{aligned}
\end{equation}
where $B_A=\max_{S^2}|F^A|$. This establishes joint finite-parameter continuity and small-phase control, rather than a high-phase numerical prescription. For example,
\begin{equation}
\begin{aligned}
 \Gamma^{BL,(1)}={}&\frac{a_ua_v(2-c_\gamma^2)}{15\sqrt2}
 \left[1+\frac{\mathrm{i}(a_v-a_u)}2\right]\\
 &+O\!\left(a_ua_v(a_u+a_v)^2\right).
\end{aligned}
\label{blone:small-leading}
\end{equation}
If only $a_u$ is small, its series may instead retain the exact dependence on finite $a_v$. Define
\begin{equation}
\begin{aligned}
 A_j^{\mathrm{int}}(z)&=\sum_{k=0}^{\infty}\frac{z^k}{(k+1)!(j+k+1)},\\
 A_0^{\mathrm{int}}(z)&=\frac{E(z)}{z},\\
 A_j^{\mathrm{int}}(z)&=\frac{\phi_1^{(j-1)}(z)-1/j}{z}\quad(j\ge1),\\
 \Gamma^{BL,(1)}&=\frac{a_ua_v}{2\sqrt2}
 \sum_{j=0}^4g_j(c_\gamma)A_j^{\mathrm{int}}(2\mathrm{i}a_v)+O(a_u^2a_v),
\end{aligned}
\end{equation}
where $A_j^{\mathrm{int}}(0)=1/(j+1)$ and $g_j(c_\gamma)$ is the coefficient of $t^j$ in
$[(1+c_\gamma^2)(2t-1)^2+(1-3c_\gamma^2)(2t-1)^4]/2$.
The remainder is uniform for bounded $a_v$ and all $c_\gamma$. For small $a_v$, expand the other factor in Eq.~\eqref{blone:joint-series}; an arm-exchange symmetry of ordered $BL$ itself is not assumed.

\subsection{Expansion at the propagation threshold}
\label{app:threshold}

Let $g_a(s)=(1-e^{-\ii as})/s$, extended continuously at $s=0$,
and write $g_u=g_{a_u}(1)$, $g_v=g_{a_v}(1)$, with primes denoting
$s$ derivatives at $s=1$. The entire continuation of the complete response is given in Eq.~\eqref{eq:appf-entire-full}. Under $\nn\mapsto-\nn$, both $n_u$ and $n_v$
change sign while every $F^A$ remains invariant, proving evenness in
$\mu$. Define the real angular moments
\begin{align}
 C_A&=\frac1{8\pi}\int F^A\,\dd\Omega,\nonumber\\
 M_{A,u}&=\frac1{8\pi}\int F^A n_u^2\,\dd\Omega,\quad
 M_{A,v}=\frac1{8\pi}\int F^A n_v^2\,\dd\Omega,\nonumber\\
 N_A&=\frac1{8\pi}\int F^A n_u n_v\,\dd\Omega.
\end{align}
For the exchange-symmetric diagonal kernels, $M_{A,u}=M_{A,v}=M_A$; the two ordered cross kernels instead exchange these moments. At fixed dimensionless distances $a_u,a_v$, every row has the expansion
\begin{align}
 \Gamma^{A,(\mu)}={}& C_Ag_ug_v^*\nonumber\\
 &+\mu^2\left[\frac{M_{A,u}}2 g_u''g_v^*
 +\frac{M_{A,v}}2g_u g_v''{}^*\right.\nonumber\\
 &\left.\hspace{13mm}+N_Ag_u'g_v'{}^*\right]+O(\mu^4).
 \label{eq:threshold-second-order}
\end{align}
On a frequency scan at fixed $m_g>0$ and physical distances $L_i$, $a_i=a_{i,g}/\sqrt{1-\mu^2}$. Expanding about $a_{i,g}$ therefore adds
$\tfrac12(a_{u,g}\partial_{a_u}+a_{v,g}\partial_{a_v})\Gamma^{A,(0)}|_{a_i=a_{i,g}}$
to the coefficient of $\mu^2$. The coefficients at fixed $a_i$ are listed in Table~\ref{tab:threshold-moments}.
\begin{table*}[t]
\centering
\caption{Angular moments in the common propagation-threshold expansion; $c_\gamma=\cos\gamma$.}
\label{tab:threshold-moments}
$\begin{array}{c|cccc}
 A&C_A&M_{A,u}&M_{A,v}&N_A\\\hline
 T&(3c_\gamma^2-1)/30&(3c_\gamma^2-1)/210&(3c_\gamma^2-1)/210&c_\gamma(5c_\gamma^2-3)/210\\
 V&(3c_\gamma^2-1)/15&(3c_\gamma^2-1)/35&(3c_\gamma^2-1)/35&2c_\gamma(4c_\gamma^2-1)/105\\
 B&(3+c_\gamma^2)/30&(5-c_\gamma^2)/210&(5-c_\gamma^2)/210&c_\gamma(3c_\gamma^2+1)/210\\
 L&(1+2c_\gamma^2)/30&(1+4c_\gamma^2)/70&(1+4c_\gamma^2)/70&c_\gamma(3+2c_\gamma^2)/70\\
 BL&(2-c_\gamma^2)/(15\sqrt2)&(2+c_\gamma^2)/(105\sqrt2)&(3-2c_\gamma^2)/(35\sqrt2)&c_\gamma(2-c_\gamma^2)/(35\sqrt2)\\
 LB&(2-c_\gamma^2)/(15\sqrt2)&(3-2c_\gamma^2)/(35\sqrt2)&(2+c_\gamma^2)/(105\sqrt2)&c_\gamma(2-c_\gamma^2)/(35\sqrt2)
\end{array}$
\end{table*}
The necessary derivatives are
\begin{align}
 g_a'(1)&=\ii a e^{-\ii a}-(1-e^{-\ii a}),\\
 g_a''(1)&=a^2e^{-\ii a}-2\ii a e^{-\ii a}
             +2(1-e^{-\ii a}).
\end{align}
These formulas give a stable expansion when separated closed-form
expressions exhibit cancellation through negative powers of $\mu$.
The error is an absolute error; no relative error bound is implied
near angular or pulsar-phase zeros.

For any fixed $0<\rho<1$, the quotient representation and its first
two derivatives are bounded for real $\mu$ with $|\mu|\le\rho$ by constants times
$1$, $1+a$, and $(1+a)^2$, respectively. Taylor's theorem and the
vanishing odd term therefore give an absolute estimate of the form
$|\Gamma^{A,(\mu)}-\Gamma^{A,(0)}|
\le K_{A,\rho}\mu^2(1+a_u+a_v)^2$, with a finite constant independent
of $a_u,a_v,\gamma$.
This explains the additional large-distance condition
$\mu\max(a_u,a_v)\ll1$.

\section{Near-luminal transition of the timing response}
\label{app:nearmassless}

\subsection{Logarithmic coefficients and transition scale}
Fix $0<\gamma<\pi$ and let $\varepsilon=1-\mu\to0^+$. The discriminant in Eq.~\eqref{eq:delta-mu} factors as
$\Delta_\mu=(\mu x+c_\gamma)^2+(1-\mu^2)\sin^2\gamma$.
The logarithmic coefficient is particularly simple in the original sky integral. Near $-\hat u$, set $\tau=1+n_u$. The first denominator is $\varepsilon+\mu\tau$, the second tends to $1-c_\gamma$ at the pole, and $\dd\Omega=\dd\tau\,\dd\phi$. Thus only the numerator at the pole contributes to the logarithm. The second cap, about $-\hat v$, gives the exchanged numerator. In the normalization of $I_{EE}^A$,
\begin{equation}
\begin{aligned}
 I_{EE}^A &= C^A\ln(1/\varepsilon)+O(1),\\
 C^A&=\frac{\pi}{1-c_\gamma}
 \bigl[F^A(-1,-c_\gamma)+F^A(-c_\gamma,-1)\bigr]\\
 &=\begin{cases}
 2\pi c_\gamma^2/(1-c_\gamma), & A=L,\\
 \pi(1+c_\gamma)/\sqrt2, & A=BL,LB,\\
 0,& A=T,V,B .
 \end{cases}
\end{aligned}
\label{eq:appe-logcoef}
\end{equation}
Here $F^A$ is evaluated at the two direction cosines in Table~\ref{tab:pol}. The complete finite-distance response stays finite because each pulsar factor $(1-e^{\mp\ii as})/s$ has a removable value at $s=0$.

For equal distances the real part of the endpoint integral contains
\begin{equation}
\begin{aligned}
 \mathcal J(a,\varepsilon)&=\int_\varepsilon^T\frac{1-\cos(at)}t\,\dd t\\
 &=\ln(T/\varepsilon)+\operatorname{Ci}(a\varepsilon)-\operatorname{Ci}(aT),
\end{aligned}
\label{eq:appe-master}
\end{equation}
where $T>0$ is fixed by the cap. For $aT\gg1$, this gives $\ln(T/\varepsilon)+o(1)$ when $a\varepsilon\gg1$ and $\ln(aT)+\gamma_E+o(1)$ when $a\varepsilon\ll1$. The transition occurs at $a(1-\mu)\sim1$. In the luminal limit at large $a$ the longitudinal response is therefore
\begin{equation}
 \Gamma^{L,(1)}(a,a,\gamma)=\frac{C^L}{4\pi}\ln(2a)+O(1).
 \label{eq:luminal-L-scaling}
\end{equation}
The black dotted longitudinal curves in Fig.~\ref{fig:L} also include the finite part. With $d=1-c_\gamma>0$ and $a_u,a_v\to\infty$ at a fixed positive ratio,
\begin{equation}
\begin{aligned}
 \operatorname{Re}\Gamma^{L,(1)}
 =\frac12\biggl[1+\frac{7c_\gamma}{3}
 +\frac{\ln(d/2)+c_\gamma^2\ell}{d}\biggr]+o(1),\\
 \ell=\ln(2\sqrt{a_u a_v})+\gamma_E .
\end{aligned}
\label{eq:luminal-L-real-reference}
\end{equation}
Indeed, $\Gamma_{\rm EE}^L=M_{22}/2$ for $\mu<1$. Expanding Eq.~\eqref{eq:appf-real-moments} at $\mu=1-\varepsilon$ gives the bracket in Eq.~\eqref{eq:luminal-L-real-reference} with $\ell=\ln(2/\varepsilon)$. At $\mu=1$ the two disjoint caps contribute equally to its logarithmic coefficient. Equation~\eqref{eq:appe-master} replaces the cutoff logarithm at cap $i$ by $\ln(2a_i)+\gamma_E$, giving their mean $\ell$ in the real part.
At a right angle the longitudinal logarithmic coefficient vanishes, whereas $C^{BL}/(4\pi)=C^{LB}/(4\pi)=\sqrt2/8$ at the same angle~[Eq.~\eqref{blgen:massless-large-a}].

\subsection{Ordered scalar response on the transition scale}
\label{app:bl-asymptotic}
Let $a_u=a_v=a$, $z=a(1-\mu)$, and $\mathcal Q(z)=-E(\ii z)$ with $E$ from Eq.~\eqref{blone:result-entire}. As $a\to\infty$, uniformly for bounded real $z$ and $\gamma$ in a compact subinterval of $(0,\pi)$,
\begin{equation}
\begin{aligned}
 \Gamma^{BL,(1-z/a)}(a,a,\gamma)
 &=\mathcal A_\gamma\bigl[\ln(2a)+\gamma_E-\ii\pi/2-\mathcal Q(z)\bigr]\\
 &\quad-\frac{\sqrt2}{4}(1+4c_\gamma/3)+o(1),
\end{aligned}
\label{blgen:joint-limit}
\end{equation}
where $\mathcal A_\gamma=\sqrt2(1+c_\gamma)/8$. In particular,
\begin{equation}
 \operatorname{Im}\Gamma^{BL,(1-z/a)}
 =-\mathcal A_\gamma[\pi/2-\operatorname{Si}(z)]+o(1).
 \label{eq:bl-transition-imag}
\end{equation}
Exchange gives the opposite imaginary part for $LB$. At $z=0$ the result agrees with the luminal value in Fig.~\ref{fig:distance-fixed}.

To obtain Eq.~\eqref{blgen:joint-limit}, set $\tau=1+n_v$ and $h_a(t)=(1-e^{\ii at})/t$. Division of the breathing numerator as in Eq.~\eqref{eq:app-id-1mav2} leaves a factor $1-n_u$ up to an integrated $O(a^{-1}\ln a)$ correction: the two endpoint caps are disjoint, and $|h_a(t)|\le\min(a,2/|t|)$. The term carrying $e^{-\ii a(1+\mu n_u)}$ is $o(1)$. Indeed, its azimuthal average near $-\hat v$ is bounded by $C\min(1,(a\sqrt\tau)^{-1/2})$ by the bounds on $J_0$ and $J_1$. Splitting the remaining integral at $\tau=C_0/a$, with $C_0>2|z|+2$, gives $O(a^{-1/4})$ there. Away from that cap $h_a$ is bounded and the angular average contributes $O(a^{-1/2})$ after integration.

The surviving azimuthal average gives $(\sqrt2/8)\int_0^2 P(\tau)h_a(z/a+\mu\tau)\,\dd\tau$, where $P(\tau)=[1-c_\gamma(\tau-1)](\tau-1)^2$. Its constant part integrates to $P(0)[\mathcal Q(a(1+\mu))-\mathcal Q(z)]/\mu$. The remaining integral tends to $\int_0^2[P(\tau)-P(0)]\,\dd\tau/\tau=-2-8c_\gamma/3$: writing $P-P(0)=\tau P_1$ leaves an oscillatory polynomial integral of order $a^{-1}$ and a term bounded by $O(a^{-1}\ln a)$. Together with $P(0)=1+c_\gamma$, these two contributions give the stated result.

\section{Analytic-continuation rules and verification for subluminal phase velocity ($\mu>1$)}
\label{app:mu-gt-1}

We give the continuation rules used in Sec.~\ref{ssec:mu-gt-1}, writing $s_\gamma=\sin\gamma$ and $c_\gamma=\cos\gamma$.

\subsection{Resonance band and pole structure}

For $\mu>1$, using $s_\gamma^2+c_\gamma^2=1$ the discriminant~\eqref{eq:delta-mu} can be rewritten as
\begin{equation}
\Delta_\mu(x)=s_\gamma^2(1-\mu^2)+\mu^2\Bigl(x+\frac{c_\gamma}{\mu}\Bigr)^{\!2},
\label{eq:appf-delta}
\end{equation}
which is negative for $x_-<x<x_+$ and zero at the endpoints of the resonance band $\mathcal B_\mu$ in Eq.~\eqref{eq:surf-band}. The reciprocal roots of $qz^2+2pz+q=0$ lie on the unit circle inside this band; the interior-pole rule of Appendix~\ref{app:ee} therefore requires continuation. The apparent singularity is introduced by splitting the response: the complete transfer factors remain entire, as shown next.

\subsection{Unified continuation rule}

For the split terms we choose $\mu\to\mu+\ii0^+$ as an analytic-continuation convention. Translating a retarded boundary condition in frequency into a prescription for $\mu$ depends on the Fourier convention and on $\dd\mu/\dd\omega$ for the chosen dispersion relation. The finite-distance response itself has a simpler analytic interpretation. Define two entire functions
\begin{equation}
\begin{aligned}
g_a(s)&=\ii\int_0^a e^{-\ii ts}\,\dd t,\\
h_b(s)&=-\ii\int_0^b e^{\ii ts}\,\dd t.
\end{aligned}
\label{eq:appf-entire-factors}
\end{equation}
For real $s$, $h_b(s)=\overline{g_b(s)}$; for complex $s$, $h_b$ is its holomorphic continuation, not literal complex conjugation after continuing $s$. Thus
\begin{equation}
\frac1{8\pi}\int_{S^2}F^A g_{a_u}(1+\mu n_u)
 h_{a_v}(1+\mu n_v)\,\dd\Omega
\label{eq:appf-entire-full}
\end{equation}
is entire in $\mu$ for the fixed geometric kernels used here. In particular, $g_a(0)=\ii a$ and $h_b(0)=-\ii b$.

Factorizing the discriminant as
\begin{equation}
\begin{aligned}
\Delta_\mu(x)&=\bigl(a(x)-b(x)\bigr)\bigl(a(x)+b(x)\bigr),\\
a&=1+\mu xc_\gamma,\qquad b=\mu\sqrt{1-x^2}\,s_\gamma,
\end{aligned}
\label{eq:appf-fac}
\end{equation}
the unified rule is: \textbf{take the principal square root of each factor separately}, i.e.,
\begin{equation}
\frac{1}{\sqrt{\Delta_\mu(x)}}\;\longrightarrow\;\frac{1}{\sqrt{a-b}\,\sqrt{a+b}},
\label{eq:appf-rule}
\end{equation}
where the factors are approached from the prescribed half-plane. The logarithms and $\Ei$ in the antiderivatives must be continued consistently from $0<\mu<1$ along the same path; resetting independent terms to unrelated branches can add spurious constants. In particular,
\begin{equation}
\begin{aligned}
\Log(1-\mu-\ii0)&=\ln(\mu-1)-\ii\pi,\\
\zeta_+(\mu)&\equiv\Log(1+\mu+\ii0)-\Log(1-\mu-\ii0)\\
&=\ln\frac{1+\mu}{\mu-1}+\ii\pi\qquad(\mu>1).
\end{aligned}
\label{eq:appf-zeta-branch}
\end{equation}
The convention gives the positive real root for $0<\mu<1$ and preserves the split formulas under continuation. In general, $\sqrt{a-b}\sqrt{a+b}$ is not the principal square root of $\Delta_\mu$ itself.

\begin{proposition}[Piecewise prescription]
\label{thm:appf-piece}
For $\mu>1$, the rule~\eqref{eq:appf-rule} is equivalent to the real-variable piecewise prescription
\begin{equation}
\frac{1}{\sqrt{\Delta_\mu(x)}}\longrightarrow
\begin{cases}
\dfrac{\operatorname{sgn}(1+\mu xc_\gamma)}{\sqrt{\Delta_\mu(x)}}, & x\notin\mathcal{B}_\mu\ \ (\Delta_\mu>0),\\[10pt]
+\dfrac{\ii}{\sqrt{|\Delta_\mu(x)|}}, & x\in\mathcal{B}_\mu\ \ (\Delta_\mu<0).
\end{cases}
\label{eq:appf-piece}
\end{equation}
The in-band sign of the imaginary part is \textbf{uniformly $+\ii$}, independent of $\gamma\in(0,\pi)$ and $\mu>1$.
\end{proposition}
\begin{proof}
Outside the band, the two real factors $a-b$ and $a+b$ have the same sign. If they are positive, their square roots have positive product. If they are negative, each approaches the negative axis from below, and their product is negative; this yields $\operatorname{sgn}(a)$. Inside the band, $a-b<0<a+b$. Writing $a-b=1+\mu h(x)$, its negative real value implies $h(x)<-1/\mu<0$, so $\operatorname{Im}(a-b)<0$ for $\operatorname{Im}\mu>0$. Hence $\sqrt{a-b}=-\ii\sqrt{|a-b|}$ at the boundary, and the reciprocal product has the uniform sign $+\ii$.
\end{proof}

\subsection{Outer integrals and prescription independence}

For the outer integrals at $\mu>1$, the same convention fixes both pole and logarithmic contributions:
\begin{enumerate}[label=(\roman*)]
\item Near $x_0=-1/\mu$, the upper-$\mu$ prescription approaches the denominator as $1+\mu x-\ii0$. Thus a simple pole contributes its Cauchy principal value plus $\ii\pi/\mu$ times the smooth remainder evaluated at $x_0$. This rule assumes the pole does not coincide with a band edge.
\item The logarithm in Eq.~\eqref{eq:appd-i1} is evaluated as $\zeta_+(\mu)$ in Eq.~\eqref{eq:appf-zeta-branch}, with imaginary part $+\pi$. An elementary normalization and sign check is
\begin{equation}
\lim_{\epsilon\downarrow0}\int_{-1}^{1}
\frac{\dd x}{1+(\mu+\ii\epsilon)x}
=\frac1\mu\left[\ln\frac{1+\mu}{\mu-1}+\ii\pi\right].
\label{eq:appf-basic-branch-check}
\end{equation}
Changing the sign of this logarithm while retaining the pole prescription in item~(i) is inconsistent.
\end{enumerate}
The substitution $x+c_\gamma/\mu=r\sin\theta$, with $r=(s_\gamma/\mu)\sqrt{\mu^2-1}$, gives the primitive $U_0^{\mathrm{in}}$ in Eq.~\eqref{eq:appf-u-in} and the full-band integral $\pi/\mu$. A tangent-half-angle substitution yields the pole primitive~\eqref{eq:appf-w-in}. Phase-weighted radical remainders remain one-dimensional integrals; $\mathcal S_{1,2}$ evaluate only the rational pieces. For PP, apply the factorwise rule to both $\Delta_u$ and $\Delta_v$, retaining the coefficients of Appendix~\ref{app:pp}.

\begin{proposition}[Prescription independence]
\label{thm:appf-indep}
Individual split terms can have different upper- and lower-half-plane boundary values, but their complete finite-distance combination $\Gamma$ in Eq.~\eqref{eq:four-term} is prescription independent when every term is continued consistently.
\end{proposition}
\begin{proof}
Equation~\eqref{eq:appf-entire-full} is entire in $\mu$, so its two boundary values on the real axis coincide. The four-term decomposition agrees with this integral before taking the boundary value; its branch-dependent contributions must therefore cancel in the complete sum. For the real, exchange-symmetric kernels of Table~\ref{tab:pol}, the equal-distance ORF is real by the transformation interchanging $\uu$ and $\vv$. This argument does not assert that the unequal-distance ORF is real, nor that the response vanishes on the resonance cone.
\end{proof}

\subsection{Numerical checks of the continuation prescription}
\label{app:mu-gt-1-num}

Direct quadrature checks use the unsplit definition~\eqref{eq:orf-def}. For all four modes, Eq.~\eqref{eq:appf-rule} agrees with direct $\phi$ integration at randomly sampled complex $\mu$ to better than $10^{-5}$ (quadrature limited). Full-ORF tests use $a_u=a_v=10$ and 32 sets: four modes $\times$ $\mu=1.2,\,1.5$ $\times$ $\gamma=0.3,\,0.5,\,1.0,\,2.0$, plus unequal-arm spot checks. Both sides of Eq.~\eqref{eq:appf-crit} are covered; Table~\ref{tab:accuracy} reports real-part deviations and residual imaginary parts, which vanish analytically at equal arms. For $L$ at $(\gamma,\mu)=(1.2,1.5)$, the large-$a$ limit is $0.1664551$, versus direct integration $0.1665175$ at $a=4000$.

At $\gamma_c=2\arccos(1/\mu)$ the resonance cones are tangent. At finite distances the product at their contact point is $g_{a_u}(0)h_{a_v}(0)=a_u a_v$ [Eq.~\eqref{eq:appf-entire-factors}], so the complete integrand is regular. For an independent evaluation we used the finite-interval representations~\eqref{eq:appf-entire-factors}, partitioned the integration rectangle along its diagonal, and evaluated the radial and sky integrals analytically. One numerical integral remains. Compared with direct sky integration in quadruple precision (binary128), the largest $|\Gamma^A-\Gamma^A_{\rm ref}|/(1+|\Gamma^A_{\rm ref}|)$ over all six kernels was below $1.01\times10^{-14}$ at 15 test points: five distance and propagation configurations, each at $\gamma_c$ and $\gamma_c\pm10^{-3}$ rad. For example, $(a_u,a_v,\mu)=(30,43,1.2)$ gives $\Gamma^{L,(\mu)}=0.350888-0.007016\ii$ at contact. The following large-distance formulas assume disjoint cones or transverse intersections.

\subsection{Equal-distance limit and the crossing contribution}
\label{app:mu-gt-1-large-a}

We derive Eq.~\eqref{eq:appf-large-a} and describe its relation to the analytically continued Earth term.

We first establish the result for a general smooth kernel $F$ on $S^2$;
exchange symmetry is imposed only at the last step. For real $s$,
\begin{equation}
\begin{aligned}
g_a(s)&=\ii\int_0^a e^{-\ii ts}\,\dd t
 \longrightarrow D(s)+\ii\pi\delta(s),\\
D(s)&\equiv\operatorname{PV}\frac1s.
\end{aligned}
 \label{eq:appf-ga}
\end{equation}
in the sense of distributions. Consequently, the candidate complete limit is
\begin{equation}
\begin{aligned}
\Gamma_\infty[F]&\equiv\lim_{a\to\infty}\frac1{8\pi}
\int_{S^2}F g_a(s_u)\overline{g_a(s_v)}\,\dd\Omega\\
&=\frac1{8\pi}\bigl\langle D_uD_v+\pi^2\delta_u\delta_v\\
&\hspace{22mm}+\ii\pi(\delta_uD_v-D_u\delta_v),F\bigr\rangle_{S^2}.
\end{aligned}
\label{eq:general-complex-large-a-limit}
\end{equation}
where $D_u=D(s_u)$ and $\delta_u=\delta(s_u)$, and similarly for $v$.
We now justify this expression on the whole sphere; convergence of the two
one-variable factors alone would not suffice.

For $0<\mu<1$, the oscillatory terms vanish by Eq.~\eqref{eq:rl-vanish}. In the equal-distance case considered here, stationary phase for the three nonzero phase vectors gives fixed-parameter errors $O(a^{-1})$.

For $\mu>1$, each zero set $s_u=0$ or $s_v=0$ is a smooth circle.
Their intersections, if present, are transverse because the tangency condition
$\mu\cos(\gamma/2)=1$ is excluded. Choose a finite smooth partition of
unity consisting of patches of the following three types.

\paragraph*{Patches avoiding both zero sets.}
Both denominators are bounded away from zero on each patch. The same
stationary-phase argument applies after multiplication by the smooth cutoff,
giving $O(a^{-1})$ oscillatory errors.

\paragraph*{Patches containing a transverse intersection.}
The map $\hat n\mapsto(s_u,s_v)$ is a local diffeomorphism. Absorbing the
kernel, cutoff, and area Jacobian into a compactly supported smooth function
$\psi(s,t)$, the local integral becomes
\begin{equation}
\begin{aligned}
&\int_{\mathbb R^2}\psi(s,t)g_a(s)\overline{g_a(t)}\,\dd s\,\dd t\\
&\qquad=\int_0^a\!\dd r\int_0^a\!\dd q\;
\widehat\psi(r,-q).
\end{aligned}
\label{eq:crossing-fourier-proof}
\end{equation}
where
$\widehat\psi(\xi,\eta)=\int\psi(s,t)e^{-\ii(\xi s+\eta t)}\,ds\,dt$.
The Fourier transform is rapidly decreasing. The right-hand side therefore
converges absolutely to the integral over the positive quadrant, which is
precisely the tensor-product distribution
$(D+\ii\pi\delta)\otimes(D-\ii\pi\delta)$ paired with $\psi$.
This also defines the products in
Eq.~\eqref{eq:general-complex-large-a-limit} at every intersection.

\paragraph*{Patches meeting only one zero set.}
Consider $s_u=0$, with $s_v$ bounded away from zero on the patch; the
other case follows by interchanging $u$ and $v$.
Use $s=s_u$ and the azimuth $\phi$ about $\hat u$ as coordinates in a
small strip around $s=0$. The area measure is $ds\,d\phi/\mu$, and
\begin{equation}
\begin{aligned}
s_v(s,\phi)&=1-\cos\gamma+s\cos\gamma\\
&\quad+\sin\gamma\sqrt{\mu^2-(s-1)^2}\cos\phi.
\end{aligned}
\label{eq:single-cone-phase}
\end{equation}
For a sufficiently small fixed strip, the coefficient of $\cos\phi$ is
bounded below by a positive constant. After extending the cutoff amplitude
smoothly by zero, the local integral has the form
\begin{equation}
\begin{aligned}
&\int g_a(s)B(s,\phi)\,\dd s\,\dd\phi\\
&\quad-\int g_a(s)B(s,\phi)e^{\ii a s_v(s,\phi)}\,\dd s\,\dd\phi,
\end{aligned}
\label{eq:single-cone-decomposition}
\end{equation}
where $B$ is smooth, compactly supported in $s$, and includes the factor $1/s_v$ and the area measure.
The first integral converges by the one-variable distributional limit
\eqref{eq:appf-ga}. For the second, the azimuthal phase has
only the nondegenerate stationary points $\phi=0,\pi$.
The usual one-dimensional stationary-phase estimate, uniform over the
fixed $s$ strip, gives
\begin{equation}
 \left|\int B(s,\phi)e^{\ii a s_v(s,\phi)}\,d\phi\right|
 \le C a^{-1/2}.
 \label{eq:single-cone-stationary-bound}
\end{equation}
Moreover,
\begin{equation}
\begin{aligned}
|g_a(s)|&\le\min\{a,2/|s|\},\\
\int_{-s_0}^{s_0}|g_a(s)|\,\dd s&=O(\log(2+a)).
\end{aligned}
\label{eq:g-l1-bound}
\end{equation}
The second integral in Eq.~\eqref{eq:single-cone-decomposition} is thus
$O(a^{-1/2}\log(2+a))=o(1)$.
This bound suffices for Eq.~\eqref{eq:large-a-o1}. Its constants may depend on the fixed geometry and on $\mu$.

The partition of unity proves
Eq.~\eqref{eq:general-complex-large-a-limit}. For the real, exchange-symmetric diagonal kernels in
Table~\ref{tab:pol}, an orthogonal transformation interchanging $\hat u$ and
$\hat v$ leaves both $F^A$ and the spherical measure invariant. It therefore
interchanges $\delta_uD_v$ and $D_u\delta_v$, so the mixed imaginary terms
cancel. Finally, at a transverse common zero,
\begin{equation}
 \left|\nabla_{S^2}s_u\times\nabla_{S^2}s_v\right|
 =\mu^2|\hat n\cdot(\hat u\times\hat v)|,
\end{equation}
and hence
\begin{equation}
 \int_{S^2}F^A\delta(s_u)\delta(s_v)\,d\Omega
 =\sum_{\hat n_*\in X}
  \frac{F^A(\hat n_*)}
       {\mu^2|\hat n_*\cdot(\hat u\times\hat v)|}.
\end{equation}
This proves Eq.~\eqref{eq:appf-large-a}.

\paragraph*{Polynomial numerator moments.}
No new distributional argument is needed for the ordered kernels. For all six numerator rows in Table~\ref{tab:pol}, define
\begin{equation}
\begin{aligned}
 M_{pq}&=\frac1{4\pi}\langle D_uD_v+\pi^2\delta_u\delta_v,n_u^pn_v^q\rangle_{S^2},\\
 N_{pq}&=\frac1{4\pi}\langle\pi(\delta_uD_v-D_u\delta_v),n_u^pn_v^q\rangle_{S^2}.
\end{aligned}
\label{eq:appf-polynomial-moments}
\end{equation}
Thus $F=\sum f_{pq}n_u^pn_v^q$ gives $\Gamma_\infty[F]=\tfrac12\sum f_{pq}(M_{pq}+\ii N_{pq})$ by Eq.~\eqref{eq:general-complex-large-a-limit}.
Set
\begin{equation}
\begin{aligned}
 H_\mu&=\frac1{2\mu}\ln\left|\frac{1+\mu}{1-\mu}\right|,\\
 \mathfrak A_\gamma&=1-\mu^2\cos^2(\gamma/2),\\
 \mathfrak B_\gamma&=\mu^2\sin^2(\gamma/2).
\end{aligned}
\end{equation}
The common real master is
\begin{equation}
 K_{\rm phys}=\begin{cases}
 \dfrac{\operatorname{artanh}\sqrt{\mathfrak B_\gamma/\mathfrak A_\gamma}}{\sqrt{\mathfrak A_\gamma\mathfrak B_\gamma}},&0<\mu<1,\\[6pt]
 \dfrac{\operatorname{artanh}\sqrt{\mathfrak A_\gamma/\mathfrak B_\gamma}}{\sqrt{\mathfrak A_\gamma\mathfrak B_\gamma}},&\mu>1,\ \mathfrak A_\gamma>0,\\[6pt]
 \dfrac{\arctan\sqrt{-\mathfrak A_\gamma/\mathfrak B_\gamma}}{\sqrt{-\mathfrak A_\gamma\mathfrak B_\gamma}},&\mu>1,\ \mathfrak A_\gamma<0.
 \end{cases}
 \label{blgen:physical-master}
\end{equation}
Polynomial division then gives the complete set of required real moments:
\begin{align}
 M_{00}&=K_{\rm phys},\qquad
 M_{11}=\frac{1-2H_\mu+K_{\rm phys}}{\mu^2},\nonumber\\
 M_{20}=M_{02}&=\frac{c_\gamma-(1+c_\gamma)H_\mu+K_{\rm phys}}{\mu^2},\nonumber\\
 M_{22}&=\frac{c_\gamma}{3\mu^2}+\frac{1+2c_\gamma+K_{\rm phys}}{\mu^4}\nonumber\\
 &\quad-\frac{2(1+c_\gamma)H_\mu}{\mu^4}.
 \label{eq:appf-real-moments}
\end{align}
Here $K_{\rm phys}$ includes the positive double-delta term. For $\mathfrak A_\gamma<0$, it exceeds the real continued EE master by $\pi/[2\sqrt{-\mathfrak A_\gamma\mathfrak B_\gamma}]$, consistently with Eq.~\eqref{eq:appf-cont-correction}. The tangency $\mathfrak A_\gamma=0$ remains excluded.

All $N_{pq}$ vanish for $0<\mu<1$. For $\mu>1$, exchange symmetry gives $N_{00}=N_{11}=N_{22}=0$, while
\begin{equation}
 N_{20}=-N_{02}=\frac{\pi(1+c_\gamma)}{2\mu^3}.
 \label{eq:appf-imaginary-moments}
\end{equation}
For example, the antisymmetric scalar numerator reduces on the single resonance to
\begin{equation}
\begin{aligned}
 &\int(1-n_u^2)n_v^2(\delta_uD_v-D_u\delta_v)\,\dd\Omega\\
 &\quad=\int\delta_v\frac{n_u^2-\mu^{-2}}{1+\mu n_u}\,\dd\Omega\\
 &\quad=\int\delta_v\left(\frac{n_u}{\mu}-\frac1{\mu^2}\right)\dd\Omega
 =-\frac{2\pi(1+c_\gamma)}{\mu^3}.
\end{aligned}
 \label{blgen:single-delta}
\end{equation}
The quotient is regular at the common zero. For $F^{BL}=(n_v^2-n_u^2n_v^2)/\sqrt2$, the same moment tables give $\Gamma_\infty^{BL}=(M_{02}-M_{22}+\ii N_{02})/(2\sqrt2)$. Substitution gives Eqs.~\eqref{blgen:imaginary-limit} and~\eqref{blgen:real-limit}. The response multiplying the imaginary scalar cross spectrum therefore obeys
\begin{equation}
 \begin{aligned}
 \Gamma_{I,\infty}^{(\mu)}&=-2\operatorname{Im}\Gamma_\infty^{BL,(\mu)}\\
 &=\frac{\sqrt2\pi(1+c_\gamma)}{4\mu^3},\qquad\mu>1.
 \end{aligned}
 \label{eq:blphys-muplus-imag}
\end{equation}
This single-resonance imaginary response survives whether or not the two resonance circles intersect; the real part retains the double-resonance contribution when present.

\paragraph*{Collinear exception.}
At $\gamma=0$ the resonance circles coincide, whereas Eq.~\eqref{eq:appf-large-a} assumes transverse or disjoint cones. Using the regular autocorrelation formula~\eqref{eq:autocorrelation-exact-corrected}, the normalized distributional limit
\begin{equation}
\frac{2[1-\cos(as)]}{a s^2}\longrightarrow2\pi\delta(s)
\end{equation}
gives the linear leading term~\eqref{eq:coll-mu-gt-1}.

For the scalar auto-response matrix, the same coefficient evaluated at $n_u=-1/\mu$ gives
$[\Gamma_{uu}^{PQ}]_{P,Q}/a\to\pi vv^{\mathsf T}/(4\mu)$, with $v$ from Eq.~\eqref{eq:blphys-resonant-rankone}. Both entries of $v$ are nonzero at fixed $\mu>1$, hence $\eta_{BL}\to1$. At $\mu=1$, the diagonal autoresponse limits and the endpoint formula~\eqref{blone:coherent-large} instead give
$\eta_{BL}=\sqrt{3/\pi}[\ln(2a)+\gamma_E-7/3]/\sqrt a+o(a^{-1/2})$.

\paragraph*{A numerator that cancels the resonance.}
For the conformal combination in Eq.~\eqref{eq:blphys-exact-cancellation},
$\xi_B(x)+\beta\xi_L(x)=(1-\mu x)(1+\mu x)$ with $\beta=(1-\mu^2)/\sqrt2$.
This direction-by-direction identity cancels the transfer denominator at every finite distance, giving
\begin{equation}
 \begin{aligned}
 \Gamma_{{\rm eff},uu}
 &=\frac14\int_{-1}^1(1-\mu x)^2\\
 &\qquad\times[1-\cos a(1+\mu x)]\,\dd x.
 \end{aligned}
\end{equation}
At fixed $\mu>0$ the cosine integral decays. For fixed $0<\gamma<\pi$ and a positive finite distance ratio, all three cross-response phase vectors also grow, so smooth-amplitude stationary phase removes their oscillatory terms. The remaining sky average is
$\tfrac14\langle(1-\mu n_u)(1-\mu n_v)\rangle_{S^2}=\tfrac14(1+\mu^2c_\gamma/3)$, proving both limits in Eq.~\eqref{eq:blphys-eff-auto}. This argument does not cover $\mu=0$, coherent collinear configurations, or joint transition paths.

\paragraph*{Prescription remark.}
In this paragraph $A\in\{T,V,B,L\}$, so the limiting response is real.
The continued Earth term has the same upper-$\mu$ prescription in both denominators. Since each real resonance is approached as $s-\ii0$, its real part has a negative double-delta term:
\begin{equation}
\begin{aligned}
\frac1{4\pi}\operatorname{Re}I_{EE,\mathrm{cont}}^A
=\frac1{8\pi}\bigl\langle
D_uD_v-\pi^2\delta_u\delta_v,F^A\bigr\rangle_{S^2}.
\end{aligned}
\label{eq:appf-cont-vs-pv}
\end{equation}
In contrast, the complete response contains conjugate real-axis factors and has the $+\pi^2\delta(s_u)\delta(s_v)$ term in Eq.~\eqref{eq:appf-large-a}. Thus
\begin{equation}
\Gamma_\infty^A
=\frac1{4\pi}\operatorname{Re}I_{EE,\mathrm{cont}}^A
+\frac{\pi}{4}\int_{S^2}F^A\delta(s_u)\delta(s_v)\,\dd\Omega.
\label{eq:appf-cont-correction}
\end{equation}
The continued Earth term therefore needs this correction when the cones cross; it vanishes for empty $\mathcal{X}$. Prescription independence of the complete finite-distance sum follows from Proposition~\ref{thm:appf-indep}.

\paragraph*{The boundary at $\mu=1$.}
At fixed $0<\gamma<\pi$, the quadratic zeros at $\mu=1$ require the separate analysis in Appendix~\ref{app:nearmassless}: $T,V,B$ have integrable Earth terms; $L$ grows as $[c_\gamma^2/(2(1-c_\gamma))]\ln(2a)+O(1)$ and has a finite limit at $\gamma=\pi/2$. The approach to these boundary values is nonuniform in $\mu$.

\subsection{Explicit closed form of the large-$a$ limit for $\mu>1$}
\label{app:gt1-closed}

Here $A\in\{T,V,B,L\}$; the ordered scalar kernels use the moments in Eqs.~\eqref{eq:appf-real-moments}--\eqref{eq:appf-imaginary-moments}.

Combining Eq.~\eqref{eq:appf-cont-correction} with the two transverse intersections in Eq.~\eqref{eq:appf-cross} gives
\begin{equation}
\begin{aligned}
\Gamma_\infty^{A}(\gamma,\mu)
={}&\frac{1}{4\pi}\operatorname{Re}I_{EE,\mathrm{cont}}^{A}\\
&+\frac{\pi}{4}\,
\frac{2F_*^{A}}{\mu^2\sqrt{1-x_0^2}\,s_\gamma|\sin\phi_*|},
\end{aligned}
\label{eq:appf-gt1-closed}
\end{equation}
for crossing geometries $\mu\cos(\gamma/2)>1$; the second term is absent otherwise. The tangency case is excluded. Here $F_*^A$ is the kernel at either intersection. The normalization follows from Eq.~\eqref{eq:appf-cont-vs-pv}; the continued Earth term is not itself the principal-value product when the cones cross.

Write
\begin{equation}
I_{EE,\mathrm{cont}}^{A}
=I_{EE}^{A,\mathrm{elem,c}}+I_{EE}^{A,\mathrm{int,c}},
\end{equation}
where the elementary part is Eq.~\eqref{eq:appd-i1} with the logarithm~\eqref{eq:appf-zeta-branch}. For the integral part, retain the division coefficients $(q_1,q_0,r_{-1})$ of Appendix~\ref{app:ee-full} and define
\begin{equation}
\begin{aligned}
x_0&=-1/\mu,\qquad D_0=\Delta_\mu(x_0),\\
N(x)&=\Delta_\mu'(x_0)(x-x_0)+2D_0,\\
r&=\frac{s_\gamma}{\mu}\sqrt{\mu^2-1}.
\end{aligned}
\end{equation}
Divide $[-1,1]$ at the band edges $x_-,x_+$, and let $\Delta U^{\mathrm{seg}}$ denote the upper minus lower endpoint value on each segment, using endpoint limits at a square-root zero. Then
\begin{equation}
\begin{aligned}
I_{EE}^{A,\mathrm{int,c}}
={}&\sum_{\mathrm{seg}}\sigma_{\mathrm{seg}}
\bigl[q_1\Delta U_1^{\mathrm{seg}}+q_0\Delta U_0^{\mathrm{seg}}\bigr]\\
&+\frac{r_{-1}}{\mu}\sum_{\mathrm{seg}}
\sigma_{\mathrm{seg}}\Delta W^{\mathrm{seg}}
+\frac{\ii\pi r_{-1}}{\mu}R(x_0),
\end{aligned}
\label{eq:appf-ee-int-c}
\end{equation}
where $\sigma_{\mathrm{seg}}=\operatorname{sgn}(1+\mu xc_\gamma)$ outside the band and $\sigma_{\mathrm{seg}}=+\ii$ inside. The pole value is
\begin{equation}
R(x_0)=
\begin{cases}
D_0^{-1/2},&D_0>0,\\[2pt]
\ii(-D_0)^{-1/2},&D_0<0.
\end{cases}
\label{eq:appf-pole-root}
\end{equation}
Indeed $1+\mu x_0c_\gamma=1-c_\gamma>0$. For $D_0<0$ the residue contribution in Eq.~\eqref{eq:appf-ee-int-c} is $-\pi r_{-1}/(\mu\sqrt{-D_0})$. Its sign depends on the numerator through $r_{-1}$, consistent with the minus sign multiplying the double-delta distribution in the continued Earth integral.

The real antiderivatives below obey $U_k'=x^k/\sqrt{|\Delta_\mu|}$ and $W'=1/[(x-x_0)\sqrt{|\Delta_\mu|}]$. Outside the band,
\begin{align}
U_0(x)&=\frac1\mu\ln\bigl|2\mu\sqrt{\Delta_\mu}
                    +2\mu^2x+2\mu c_\gamma\bigr|,\nonumber\\
U_1(x)&=\frac{\sqrt{\Delta_\mu}}{\mu^2}
          -\frac{c_\gamma}{\mu}U_0(x),
\label{eq:appf-u-out}\\
W_{\mathrm{out}}(x)&=
\begin{cases}
-\dfrac1{\sqrt{D_0}}
 \ln\left|\dfrac{2\sqrt{\Delta_\mu D_0}+N(x)}{x-x_0}\right|,
 &D_0>0,\\[10pt]
\dfrac1{\sqrt{-D_0}}
 \arctan\dfrac{N(x)}{2\sqrt{-D_0\Delta_\mu}},
 &D_0<0.
\end{cases}
\end{align}
The limits of the inverse tangent are taken continuously at the band endpoints. Inside the band, put
\begin{equation}
\begin{aligned}
\theta&=\arcsin\frac{x+c_\gamma/\mu}{r},\\
 y_0&=\frac{x_0+c_\gamma/\mu}{r},\qquad t=\tan\frac\theta2.
\end{aligned}
\end{equation}
Then
\begin{align}
U_0^{\mathrm{in}}(x)&=\frac{\theta}{\mu},\nonumber\\
U_1^{\mathrm{in}}(x)&=-\frac1\mu
\left[\sqrt{r^2-(x+c_\gamma/\mu)^2}
      +\frac{c_\gamma}{\mu}\theta\right].
\label{eq:appf-u-in}
\end{align}
For $|y_0|<1$, define $\tau_{1,2}=(1\mp\sqrt{1-y_0^2})/y_0$; $y_0<0$ for the present nonzero-angle geometry. The pole primitive is
\begin{equation}
W_{\mathrm{in}}(x)=\frac1{\mu r}
\begin{cases}
\dfrac1{\sqrt{1-y_0^2}}
 \ln\left|\dfrac{t-\tau_1}{t-\tau_2}\right|,
 &|y_0|<1,\\[10pt]
-\dfrac2{\sqrt{y_0^2-1}}
 \arctan\dfrac{y_0t-1}{\sqrt{y_0^2-1}},
 &|y_0|>1.
\end{cases}
\label{eq:appf-w-in}
\end{equation}
The first branch uses a Cauchy principal value if the segment crosses $x_0$; the logarithmic divergences cancel with a symmetric cutoff in $x-x_0$. The second branch has no in-band pole. The cases $D_0=0$ and $|y_0|=1$ are the excluded tangency condition. Thus the factor $1/\mu$ preceding the $W$ sum in Eq.~\eqref{eq:appf-ee-int-c} comes from $1+\mu x=\mu(x-x_0)$ and must not be absorbed a second time into $W$.

Finally, $n_u=n_v=-1/\mu$ at a crossing, but the pulsar directions remain distinct. Direct substitution in Table~\ref{tab:pol} yields
\begin{align}
F_*^T&=\frac14\left[2(c_\gamma-\mu^{-2})^2
                         -(1-\mu^{-2})^2\right],\nonumber\\
F_*^V&=2\mu^{-2}(c_\gamma-\mu^{-2}),\nonumber\\
F_*^B&=\frac12(1-\mu^{-2})^2,\qquad F_*^L=\mu^{-4}.
\label{eq:appf-crossing-kernels}
\end{align}
In particular, the collinear relation $F^B=2F^T$ must not be imposed at a general double-cone crossing. The primitives above can be verified by differentiation. Their recombination in Eq.~\eqref{eq:appf-ee-int-c}, including the pole residue and logarithm, agrees with an independent angular-moment evaluation of the continued Earth term at representative crossing and noncrossing points; the complete ORF uses the additional term in Eq.~\eqref{eq:appf-gt1-closed}.

\twocolumngrid
\bibliography{refs}

\end{document}